\documentclass[aps,prx,twocolumn,superscriptaddress,floatfix]{revtex4-2}
\usepackage[utf8]{inputenc}
\usepackage{tabularx}
\usepackage{amsmath}
\usepackage{mathtools}
\usepackage{feynmf}
\usepackage{xcolor}
\usepackage{soul}
\usepackage{graphicx}
\usepackage{amsfonts}
\usepackage{amssymb}
\usepackage{blindtext}
\usepackage{appendix}
\usepackage{enumitem} 
\usepackage[colorlinks = true,
linkcolor = blue,
urlcolor  = blue,
citecolor = blue,
anchorcolor = blue]{hyperref}
\usepackage{tikz}
\usepackage{siunitx}
\usepackage{bbold}
\usepackage{stmaryrd}
\usepackage{booktabs}
\usepackage[normalem]{ulem}

\usepackage{xcolor}
\begin{document}

\title{Optimizing Quantum Error Correction Codes for Biased Noise with Spatial Non-Uniformity and Correlations}

\author{Remmy Zen}
\email{remmy.zen@monash.edu}
\affiliation{School of Physics and Astronomy, Monash University, Clayton, VIC 3168, Australia}
\affiliation{School of Mathematical and Physical Sciences, Macquarie University, Sydney, NSW 2109, Australia}
\author{Giacomo Pantaleoni}
\affiliation{School of Physics and Astronomy, Monash University, Clayton, VIC 3168, Australia}
\affiliation{School of Mathematical and Physical Sciences, Macquarie University, Sydney, NSW 2109, Australia}
\author{Omprakash Chandra}
\affiliation{School of Mathematical and Physical Sciences, Macquarie University, Sydney, NSW 2109, Australia}
\author{John F. Kam}
\affiliation{School of Physics and Astronomy, Monash University, Clayton, VIC 3168, Australia}
\author{Fazeleh S. Kazemian}
\affiliation{School of Physics and Astronomy, Monash University, Clayton, VIC 3168, Australia}
\author{Thomas M. Stace}
\affiliation{School of Mathematics and Physics, The University of Queensland, Brisbane, QLD 4072, Australia}
\author{Gavin K. Brennen}
\affiliation{School of Mathematical and Physical Sciences, Macquarie University, Sydney, NSW 2109, Australia}
\author{Kavan Modi}
\affiliation{School of Physics and Astronomy, Monash University, Clayton, VIC 3168, Australia}
\affiliation{Science, Mathematics and Technology Cluster, Singapore University of Technology and Design, Singapore 487372}
\affiliation{Centre for Quantum Technologies, National University of Singapore, Singapore 117543}
\author{Angus Southwell}
\affiliation{School of Physics and Astronomy, Monash University, Clayton, VIC 3168, Australia}

\date{\today}

\begin{abstract}

Quantum error correction (QEC) codes are often designed and evaluated using independent and identically distributed noise. In physical devices, however, the noise is often biased toward one Pauli error, varies across the device, and can be correlated between qubits.  We introduce a framework that tailors QEC codes to such noise in both the code-capacity and circuit-level settings. It combines three approaches of increasing cost: patch Clifford deformation, which optimizes a small repeating unit of qubits; global Clifford deformation; and direct code search. We test our framework on the surface, color, and bivariate bicycle codes. First, we find that the optimization needs an accurate model of the target noise. Deformations optimized in the code-capacity setting transfer poorly to the circuit-level setting, the code size matters, and the bias strength need not be known exactly but should not be underestimated. Second, the more costly approaches can give larger gains, but the cheapest one still gives a large gain. Direct code search often finds the best small codes, while patch deformation comes close to global deformation with a search space that does not grow with the code size. The patch improves the logical performance of the largest codes we study by $30$--$90\times$ under strong bias. These results suggest that tailoring codes to a characterized device, at least with a patch, is a low-cost way to improve QEC experiments.

\end{abstract}

\maketitle

\section{Introduction}
\label{sec:intro}

Quantum computers promise to solve problems that are currently beyond the capabilities of classical computers~\cite{Shor1994, Lloyd1996}. However, they are highly sensitive to noise. Quantum error correction (QEC) addresses this problem by encoding logical information across multiple physical qubits and repeatedly detecting errors without measuring the encoded state directly~\cite{shor_scheme_1995,terhal_quantum_2015}. QEC is needed for practical and utility-scale applications of quantum computers~\cite{preskill_beyond_2025}. Several experimental breakthroughs have also shown that QEC works better than using bare physical qubits on different quantum computing platforms, e.g. Refs.~\cite{acharya_quantum_2024,bluvstein_fault-tolerant_2026,lavasani_quantum_2026}.

However, most QEC codes are designed and evaluated using idealized noise models that assume errors are unbiased, and independent and identically distributed (IID) across all qubits. This assumption often misestimates the actual performance of codes~\cite{iolius_performance_2022}. Real quantum hardware can instead exhibit a strong bias toward specific Pauli types~\cite{aliferis_fault-tolerant_2009,xue_quantum_2022,tanttu_assessment_2024,Huang2024}. Furthermore, these errors can be non-identical and vary across different locations~\cite{iolius_performance_2022,yun_computationally_2026}. They can also be non-independent and spatially correlated between neighboring qubits~\cite{mcewen_resolving_2022,wang_effect_2025}.

\begin{figure*}[!tb]
    \centering
    \includegraphics[width=1.0\linewidth]{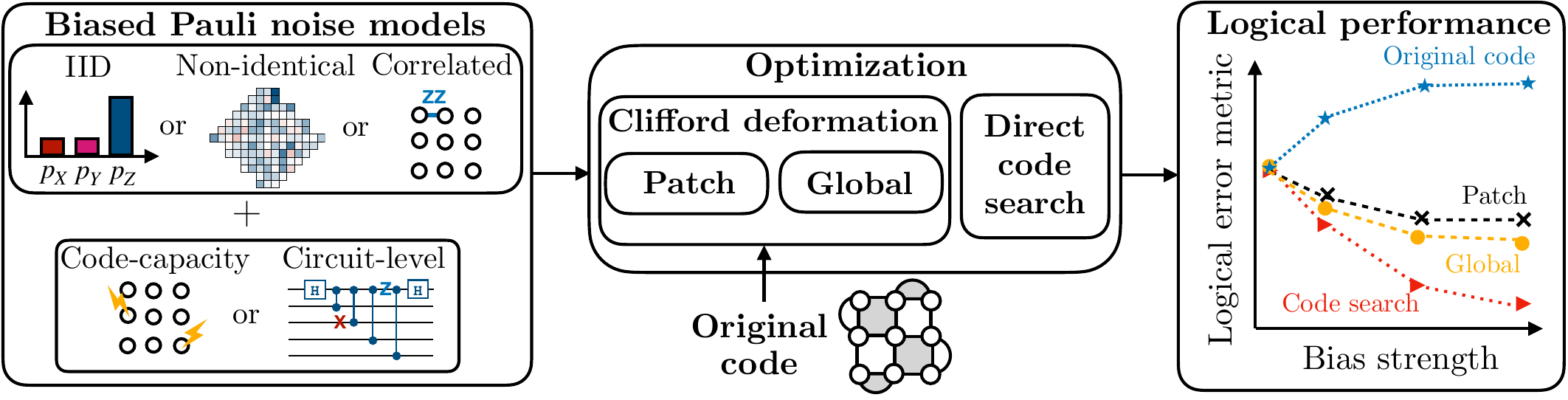}
    \caption{Overview of the code optimization framework. The input is a biased Pauli noise model, which can be independent and identically distributed (IID), non-identical across qubits, or spatially correlated, in either the code-capacity or circuit-level setting. The optimizer either deforms an original code, using a small repeating patch or a global assignment, or searches for a new code. From left to right, the three approaches search larger spaces and cost more to run. The right panel illustrates how optimization can lower the logical error metric relative to the original code as the bias increases, and how a larger search space can give further gains.}
\label{fig:overview}
\end{figure*}

Evaluating codes against more nuanced noise models brings the possibility of noise-aware code design, where QEC codes are tailored to specific noise models. One common approach applies local Clifford deformations, which apply a single-qubit Clifford gate to each physical qubit of a given original code. This has been studied mainly for specific QEC codes, for example in~\cite{tuckett_ultrahigh_2018,bonilla_ataides_xzzx_2021,tiurev_domain_2024,campos_clifford-deformed_2026, roffe_bias-tailored_2023}. Recent work has also started to optimize deformations~\cite{yun_computationally_2026,bonnelykke_decoder-_2026}. Other approaches rely on algorithms to search for new codes from scratch~\cite{webster_engineering_2025,chengyu_bayesian_2026}. Most of these works study one noise feature at a time and mostly work in the code-capacity setting, where errors occur on the physical qubits and everything else is perfect. We review these works in more detail in Sec.~\ref{sec:relatedwork}.

In this paper, we introduce a general framework for optimizing QEC codes under biased Pauli noise with spatial non-uniformity and correlations. We consider IID noise, independent but non-identical noise taken from Google Willow~\cite{acharya_quantum_2024} device calibration data, and spatially correlated noise. Each model is studied in two settings: code capacity, where only the data qubits are noisy, and circuit level, where errors can occur after every gate and operation. We tailor codes in two ways: Clifford deformation of a given code and \emph{direct code search}. To ensure our Clifford deformation approach scales to larger codes, we introduce what we call \emph{patch deformation}. This approach finds optimized deformations for a small repeating unit of qubits instead of globally optimizing the deformation across all qubits, which we call \emph{global deformation}. Our framework is illustrated in Fig.~\ref{fig:overview}. We benchmark this framework on three code families: the surface, color, and bivariate bicycle codes.

Our first finding is that the optimization needs an accurate model of the target noise. Deformations optimized in the code-capacity setting transfer poorly to the circuit-level setting. For the color code, for example, these deformations improve the logical performance of the original code by at most about $2\times$, compared with up to $3\times$ for deformations optimized directly at the circuit level. The bias strength does not need to be known exactly, but underestimating it is costly. When the errors are biased toward $Z$, a surface-code patch optimized for a strong bias stays close to the best patch at every bias strength we test, while one optimized for nearly unbiased noise performs up to $3\times$ worse when the bias is strong. The code size also matters: a patch optimized for one code size can lose up to $5\times$ at another. For the non-identical noise from Willow, where most qubits are only mildly biased, deformations optimized for the bias of each qubit still improve the logical performance, and the gain grows with the code size. For spatial correlations, we study a small example with one correlated pair of qubits. There, including the correlation in the optimization improves the color code by up to about $1.6\times$ and makes little difference for the surface and bivariate bicycle codes. Deformation also makes the codes less sensitive to where the correlated pair sits.

Our second finding is that the more costly optimization approaches can give larger gains, but the cheapest one still gives a large gain. Direct code search often finds the best codes at small size, but it is the most expensive. Its search space grows very quickly with the number of qubits, and each new code needs a new circuit. Global deformation is cheaper and keeps the layout and circuit of the original code. For the smallest codes under strong bias, it improves the logical performance by about $3$--$4.5\times$, but its search space still grows exponentially with the number of qubits. Patch deformation gives most of this gain at a much lower cost. Under $Z$-biased noise, it searches fewer than a thousand candidates, whatever the code size, so it can be re-optimized for each size, and it comes close to global deformation wherever both can be run. Its gain also grows with the code size. For the largest codes we study under strong bias, it improves the logical performance by about $30$--$90\times$. Even under the mildly biased Willow noise, it improves the largest surface code by about $1.75\times$.

Together, these results suggest that the noise of a device should be characterized as well as possible, and that the code should be optimized at the circuit level for that noise. Patch deformation makes this cheap enough to repeat for each device and code size. Since the framework only needs an estimate of the logical performance, the same search could also run on hardware instead of a simulator, at least for small codes, where each candidate needs fewer shots. The next section reviews the background needed for the rest of the paper.

\section{Background}

\subsection{Quantum error correction (QEC)} 

An $[[n,k,d]]$ stabilizer code encodes $k$ logical qubits into $n$ physical qubits~\cite{gottesman_stabilizer_1997}. It is defined by an abelian subgroup $\mathcal{S}$ of the $n$-qubit Pauli group with $-I \notin \mathcal{S}$, generated by $n-k$ independent commuting Pauli operators. The elements of $\mathcal{S}$ are called stabilizers, and the code space is the joint $+1$ eigenspace of all stabilizers. Calderbank--Shor--Steane (CSS) codes~\cite{calderbank_good_1996,steane_multiple-particle_1996} are stabilizer codes whose generators can be chosen so that each contains only Pauli $X$ or only Pauli $Z$ operators. Logical operators are Pauli operators that commute with every stabilizer but are not themselves stabilizers, i.e., elements of $N(\mathcal{S})\setminus\mathcal{S}$, where $N(\mathcal{S})$ is the normalizer of $\mathcal{S}$. The weight of a Pauli operator is the number of qubits on which it acts nontrivially, and the code distance $d$ is the minimum weight of a logical operator. 

Stabilizers are measured to detect errors. A Pauli error $E$ flips the outcome of every stabilizer it anticommutes with, and the list of outcomes is the syndrome $s(E)$. A decoder maps this syndrome to a recovery operator $R(s(E))$. Decoding succeeds if $R(s(E))E$ is a stabilizer, up to a phase, and fails otherwise. The decoders we use with this definition always return a recovery with the same syndrome as $E$, so $R(s(E))E$ commutes with every stabilizer and the corrected state is back in the code space. A failure is then a nontrivial logical operator. For a code $C$, noise model $\mathcal{N}$, and decoder $R$, the logical error rate (LER) is

\begin{equation}
p_L(C,\mathcal{N},R) = \Pr_{E\sim\mathcal{N}}
\left[R(s(E))\,E \notin \mathcal{S} \right].
\label{eq:ler}
\end{equation}

\subsection{Noise models}

Quantum hardware noise is typically modeled using stochastic Pauli noise. We first describe the \textit{independent and identically distributed (IID)} noise model. For a fixed total physical error probability $p_{\mathrm{err}}$, each qubit is subject to the quantum channel
\begin{equation}
    \mathcal{E}(\rho) = (1-p_{\mathrm{err}})\rho + p_XX\rho X+p_YY\rho Y+p_ZZ\rho Z,
    \label{eq:noise-iid}
\end{equation}
where $\rho$ is the density matrix of a single qubit and $p_X+ p_Y+p_Z = p_{\mathrm{err}}$. If $p_X = p_Y = p_Z$, this is the depolarizing channel. 

In this paper, we focus on the \textit{biased Pauli noise model} in particular, where $p_X, p_Y,$ and $p_Z$ differ. This is our \textit{general biased noise} model. A common special case is the $Z$-biased noise, because this asymmetry arises in many qubit platforms~\cite{vezvaee_surface_2026,aliferis_fault-tolerant_2009,tanttu_assessment_2024,seis_improving_2023,xue_quantum_2022, Huang2024} and can even be engineered~\cite{putterman_hardware-efficient_2025,reglade_quantum_2024,lescanne_exponential_2020}. To quantify $Z$-bias, we set $p_X = p_Y$ and define $\eta = \frac{p_Z}{p_X + p_Y}$. Thus, $\eta = 0.5$ is the unbiased depolarizing noise model and $\eta \rightarrow \infty$ is pure dephasing. This definition follows most earlier work~\cite {tuckett_ultrahigh_2018,tiurev_domain_2024, bonilla_ataides_xzzx_2021,dua_clifford-deformed_2024}, while some works instead use
$\eta = p_Z/p_X$ or $ p_Z/p_Y$~\cite{tiurev_correcting_2023, miguel_cellular_2023}. We vary $\eta$ at fixed $p_{\mathrm{err}}$, so a larger $\eta$ moves error probability from $X$ and $Y$ errors to $Z$ errors without changing the total. This separates the effect of the bias from that of the error rate. In hardware, changing the bias might also change the total error rate. 

The IID noise model assumes identical and independent Pauli probabilities for every qubit, but real devices break both assumptions. Error rates vary from qubit to qubit~\cite{iolius_performance_2022,acharya_quantum_2024}, and errors on different qubits can be correlated~\cite{mcewen_resolving_2022,harper_efficient_2020}. In the \textit{non-identical} noise model, each qubit has its own set of $p_X, p_Y,$ and $p_Z$. For simplicity, we keep the total $p_{\mathrm{err}}$ the same on every qubit, so only the bias varies. In a \textit{correlated} noise model, errors on different qubits are not independent. In this paper, we specifically refer to the spatially correlated noise model where correlated errors are present between a pair of qubits. It is known that spatial correlations can degrade the performance of QEC~\cite{chubb_statistical_2021,wang_effect_2025,wang_threshold_2026,tiurev_correcting_2023} by an amount that depends strongly on the code~\cite{pantaleoni_when_2026}. For a fixed total two-qubit error probability $p_{2\mathrm{q}}$, the joint state $\rho_{ij}$ of qubits $i$ and $j$ is subject to the channel

\begin{equation}
  \mathcal{E}_{ij}(\rho_{ij})
  =
  (1-p_{2\mathrm{q}})\rho_{ij}
  +
  \sum_{\substack{P,Q\in\{I,X,Y,Z\}\\(P,Q)\neq(I,I)}}
  p_{PQ}
  (P_i Q_j)\rho_{ij}(P_i Q_j),
  \label{eq:noise-correlated}
\end{equation}
where the probabilities $p_{PQ}$ sum to $p_{2\mathrm{q}}$. This is a general two-qubit Pauli channel.  We can again define the $Z$-biased correlated channel motivated by the noise model used in~\cite{martinez_leveraging_2025,benito_optimizing_2026}. To define an analogous quantity to the bias parameter $\eta$ for correlated errors, we divide the two-qubit Pauli operators into the biased set $\mathcal{B}_2=\{IZ,ZI,ZZ\}$ and the remaining set
  $\mathcal{U}_2
  =
  \{I,X,Y,Z\}^{2}
  \setminus
  \{II,IZ,ZI,ZZ\}.$
For a two-qubit bias parameter $\eta_{2\mathrm{q}}$, we assign
\begin{equation}
  p_{PQ}
  =
  \begin{cases}
    \displaystyle
    \frac{p_{2\mathrm{q}}\eta_{2\mathrm{q}}}
         {3(1+\eta_{2\mathrm{q}})},
      & PQ\in\mathcal{B}_2,\\[8pt]
    \displaystyle
    \frac{p_{2\mathrm{q}}}
         {12(1+\eta_{2\mathrm{q}})},
      & PQ\in\mathcal{U}_2.
  \end{cases}
  \label{eq:biased-2q}
\end{equation}
The total probabilities of the two sets are $p_{2\mathrm{q}}\eta_{2\mathrm{q}}/(1+\eta_{2\mathrm{q}})$ and $p_{2\mathrm{q}}/(1+\eta_{2\mathrm{q}})$, so $\eta_{2\mathrm{q}}$ is their ratio, as $\eta$ is for a single qubit. Thus, $\eta_{2\mathrm{q}} = 0.25$ is two-qubit depolarizing noise, and $\eta_{2\mathrm{q}} \rightarrow \infty$ leaves only $Z$-type errors on the pair. Two of the three operators in $\mathcal{B}_2$ act on only one qubit, so this channel raises the single-qubit $Z$ error rate of each qubit in the pair as well as adding the correlated $ZZ$ error.

These noise models follow the main features of noise in current hardware. Bias arises because, in many qubits, dephasing is faster than relaxation, so phase errors are more likely than bit flips~\cite{ruiz_biased-noise_2026}. In silicon spin qubits, for example, relaxation is much slower than dephasing~\cite{xue_quantum_2022,Huang2024}, and trapped-ion memories are limited mainly by dephasing~\cite{seis_improving_2023}. The bias also varies across a device, since each qubit has its own relaxation and dephasing times~\cite{acharya_quantum_2024,yun_computationally_2026}. Our non-identical model takes the bias of each qubit from such calibration data. Finally, errors can be correlated. Unwanted coupling between qubits, or crosstalk, causes correlated errors on pairs of qubits~\cite{harper_efficient_2020,thakur_threshold_2026}, and cosmic rays cause bursts of errors across many qubits~\cite{mcewen_resolving_2022}. Our correlated channel models the first kind. A code tailored to IID noise may therefore be far from optimal on a real device, and these models let us test how much each feature changes the best code.

We use these noise models in two settings. In the \textit{code-capacity} setting, errors occur only on the data qubits, and the syndrome is measured perfectly. In the \textit{circuit-level} setting, we simulate the full syndrome extraction circuit, so errors can occur at every gate, reset, and measurement. Errors may also propagate through the circuit. We explain the circuit construction in more detail in Appendix~\ref{app:syndrome-deforming-circuit}.  In the circuit-level setting, we focus on running memory experiments. A $Z$-memory experiment prepares $|0\dots0\rangle_L$, repeats syndrome extraction for several rounds, then measures the logical $Z$ operators. An $X$-memory experiment does the same with $|+\dots+\rangle_L$ and logical $X$. In each shot, the decoder uses the syndrome measurements to predict which logical measurement outcomes were flipped, and the shot fails if any prediction is wrong. We denote the logical error rates of the two experiments, i.e., their fractions of failed shots, by $p_0$ and $p_+$.

\subsection{Clifford deformation}
\label{sec:clifford-deformation-bg}
One approach to optimizing a given QEC code against biased Pauli noise is to apply a Clifford deformation. A Clifford deformation of an $n$-qubit stabilizer code applies a single-qubit Clifford operator $D_i$ to each qubit $i$. The product $\mathcal{D} = \bigotimes_{i=1}^{n} D_i$ maps the stabilizer group $\mathcal{S}$ to $\mathcal{D}\mathcal{S}\mathcal{D}^\dagger$.  Since $\mathcal{D}$ consists of local Clifford operators, it preserves the code parameters, the commutativity, and the weight of the stabilizers, while changing how its Pauli operators align with the noise. An error $E$ on the deformed code acts like the error $\mathcal{D}^\dagger E \mathcal{D}$ on the original code. Depolarizing noise is unchanged by this map, so in the code-capacity setting every deformation has the same LER as the original code, given a decoder that accounts for the deformation. Under biased noise, a good choice of $\mathcal{D}$ turns the dominant error into errors that the original code corrects well.

A single-qubit Clifford operator maps each Pauli operator to another Pauli operator, up to a sign. The sign does not change a Pauli channel, so only the permutation of $X$, $Y$, and $Z$ matters, and it is enough to consider $3! = 6$ choices of $D_i$. We list each choice by how it transforms Pauli operators under conjugation, $P \mapsto D_i P D_i^\dagger$, ignoring signs:
\begin{enumerate}[noitemsep]
    \item \tikz\draw[black, fill=white] (0,0) circle (0.12cm); $I$, 
    \item \tikz\draw[black, fill=red] (0,0) circle (0.12cm); $H = H_{XZ}$ that transforms $X \leftrightarrow Z$,
    \item \tikz\draw[black, fill=green] (0,0) circle (0.12cm); $H_{XY}$ that transforms $X \leftrightarrow Y$,
    \item \tikz\draw[black, fill=blue] (0,0) circle (0.12cm); $H_{YZ}$ that transforms $Y \leftrightarrow Z$,
    \item \tikz\draw[black, fill=magenta] (0,0) circle (0.12cm); $C_{XYZ}$ that transforms $X \rightarrow Y \rightarrow Z \rightarrow X$, and
    \item \tikz\draw[black, fill=yellow] (0,0) circle (0.12cm); $C_{ZYX}$ that transforms $Z \rightarrow Y \rightarrow X \rightarrow Z$.
\end{enumerate}

Here, $H_{PQ} = (P+Q)/\sqrt{2}$ for $P \neq Q$ swaps $P$ and $Q$ and flips the sign of the third Pauli operator. For example, $H_{XY} = (X+Y)/\sqrt{2}$ maps $X \mapsto Y$, $Y \mapsto X$, and $Z \mapsto -Z$. The operator $C_{XYZ} = (I - iX - iY - iZ)/2$ cycles the three Pauli operators, and $C_{ZYX} = C_{XYZ}^\dagger$ cycles them in the opposite direction. The colored circles mark each choice in the figures.

If the noise is $Z$-biased with $p_X = p_Y$, the channel is unchanged when $X$ and $Y$ are swapped. Only the Pauli operator that $D_i$ maps to $Z$ then matters, so it is enough to consider $D_i \in \{I, H_{XZ}, H_{YZ}\}$, which map $Z$, $X$, and $Y$ to $Z$, respectively~\cite{dua_clifford-deformed_2024}. The same restriction is exact for the circuit-level models we use, since each of their channels treats $X$ and $Y$ alike (Appendix~\ref{app:syndrome-deforming-circuit}). A deformed CSS code is usually no longer CSS, so decoders that treat $X$ and $Z$ errors separately may need to change. 

At the circuit level, a deformation also changes the syndrome extraction circuit~\cite{das_clifford-deformed_2026,bonnelykke_decoder-_2026}. We apply $D_i$ to data qubit $i$ after it is prepared and $D_i^\dagger$ before its final readout. Each two-qubit gate between an ancilla and a deformed data qubit becomes a different controlled-Pauli gate. We explain the process of deforming a syndrome extraction circuit in more detail in Appendix~\ref{app:syndrome-deforming-circuit}.

\section{Related Work}
\label{sec:relatedwork}

\begin{table*}[!htb]
\centering
\caption{Representative related QEC optimization works.
Entries show the settings in which each work reports numerical results, not
everything its method could support. CD: Clifford deformation;
CC: code-capacity; PH: phenomenological; CL: circuit-level; Dep.: Depolarizing; LER: logical error rate; ---: not studied.}
\label{tab:related-work}
\begin{tabular}{@{}cccccc@{}}
\toprule
\textbf{Work}                                       & \textbf{Optimization}                                                          & \textbf{Objective}                                          & \textbf{IID}                                                         & \textbf{Non-identical} & \textbf{Correlated} \\ \hline
~\cite{yun_computationally_2026}                                           & Global CD                                                                      & LER proxy                                                   & ---                                                                  & PH                                                                & ---                 \\ \hline
~\cite{bonnelykke_decoder-_2026}                                                & Global CD                                                                      & LER                                                         & Biased CL                                                            & ---                                                               & ---                 \\ \hline
~\cite{tiurev_correcting_2023}                                              & Global CD                                                                      & Rule-based                                                  & ---                                                                  & CC                                                                & CC                  \\ \hline
~\cite{kim_bias-tailored_2026} & Patch CD & LER proxy & Biased CC & --- & --- \\ \hline
~\cite{perlin_quantum_2026,cruz-benito_evolutionary_2026,he_discovering_2025,mauron_optimization_2024}   & Code search                                                                    & Distance, weight & ---                                                                  & ---                                                               & ---                 \\ \hline
~\cite{sella_designing_2026,qian_multi-agent_2026,liu_large-language-model_2026,chengyu_bayesian_2026}    & Code search                                                                    & LER                                                         & Dep. CC                                                              & ---                                                               & ---                 \\ \hline
~\cite{yan_omniqec_2026}                                             & Code search                                                                    & LER                                                         & Dep. CL                                                              & ---                                                               & ---                 \\ \hline
~\cite{webster_engineering_2025,su_discovery_2025,olle_simultaneous_2024}                        & Code search                                                                    & LER proxy                                                   & Dep. and Biased CC                                                   & ---                                                               & ---                 \\ \hline
~\cite{robertson_tailored_2017}                                   & Code search                                                                    & LER                                                         & Biased CC                                                            & ---                                                               & CC                  \\ \hline
This work                                        & Patch \& Global CD, Code search & LER, infidelity                                                     & Dep. and Biased  CC and CL & CC and CL              & CC and CL           \\ \bottomrule

\end{tabular}
\end{table*}

A code can be tailored to hardware noise at several levels:  the code itself, its Clifford deformation, the syndrome extraction circuit, or the decoder. Syndrome extraction circuits have been optimized for fixed codes~\cite{liu_alphasyndrome_2026,viszlai_prophunt_2026,ye_reinforcement_2026}. Decoders have also been adapted to biased, non-identical, and correlated errors~\cite{iolius_performance_2023,higgott_improved_2023,nayak_iterative_2026}. These approaches complement our approach in this paper, where we focus on the code and its deformation. Table~\ref{tab:related-work} summarizes the optimization works closest to ours.

Several Clifford-deformed codes have been developed for biased Pauli noise. Examples include the XY~\cite{tuckett_ultrahigh_2018, tuckett_tailoring_2019, tuckett_fault-tolerant_2020} and XZZX surface codes~\cite{bonilla_ataides_xzzx_2021}, as well as broader families of Clifford-deformed surface codes, including random and translation-invariant patterns~\cite{dua_clifford-deformed_2024}. Related constructions have been studied for other families of codes, e.g., color~\cite{miguel_cellular_2023,tiurev_domain_2024}, compass~\cite{campos_clifford-deformed_2026}, Floquet~\cite{setiawan_tailoring_2025}, and quantum low-density parity-check (qLDPC) codes~\cite{roffe_bias-tailored_2023,huang_tailoring_2023,das_clifford-deformed_2026}. Most of these works prescribe a handcrafted deformation for a particular code family and evaluate it under IID noise in the code-capacity setting. Other works study how non-identical and correlated noise affect these codes~\cite{chubb_statistical_2021,wang_effect_2025,wang_threshold_2026,koul_comparing_2026}, or tailor the deformation to such noise with local rules~\cite{tiurev_correcting_2023}. Fewer studies consider the circuit-level setting. They show that an advantage found under code-capacity noise can be reduced, or the ranking of code deformations can even flip, due to boundaries, circuit faults, and error propagation~\cite{higgott_improved_2023,martinez_leveraging_2025,benito_optimizing_2026,das_clifford-deformed_2026}. They therefore motivate optimizing the deformation directly in the circuit-level setting rather than assuming that a code-capacity solution will remain optimal.

The works closest to our Clifford deformation approaches are  Chameleon~\cite{yun_computationally_2026} and the EBBI framework~\cite{bonnelykke_decoder-_2026}. Chameleon optimizes the Clifford choice on each qubit under an independent, spatially non-identical noise model. It uses a scalable proxy objective and focuses primarily on a phenomenological noise model (data qubits and measurement can fail between rounds, but the circuit is not modeled) with a limited circuit-level evaluation. EBBI instead treats the circuit, noise model, and decoder as a black box and searches for deformations using circuit-level estimates of the logical error rate. It is demonstrated for the rotated surface code under strongly $Z$-biased circuit-level noise. Both works optimize the deformation globally, choosing a Clifford for each qubit independently. Periodic deformations, such as the XZZX and XY codes and the translation-invariant deformations of Refs.~\cite{dua_clifford-deformed_2024,das_clifford-deformed_2026}, were each studied within one code family. Independently of our work, Ref.~\cite{kim_bias-tailored_2026} builds larger surface codes from a small repeating deformation unit, selected from the logical operators of the $d = 5$ code under $Z$-biased code-capacity noise. We instead optimize the patch for its decoded logical performance, for three code families, and at the circuit level.

A separate line of work searches directly for new codes. Many automated searches optimize structural quantities such as distance or stabilizer weight~\cite{perlin_quantum_2026,cruz-benito_evolutionary_2026,he_discovering_2025,mauron_optimization_2024}, or decoded performance under depolarizing IID noise~\cite{yan_omniqec_2026,sella_designing_2026,liu_large-language-model_2026,chengyu_bayesian_2026,qian_multi-agent_2026}. These objectives are useful for discovering codes with desirable general properties, but they do not target the noise of a specific device. Noise-aware searches instead discover codes for a specified noise model~\cite{robertson_tailored_2017,freire_optimizing_2025,webster_engineering_2025,dalfavero_satisfying_2026,su_discovery_2025,olle_simultaneous_2024,cao_quantum_2022,shao_variational_2026,nautrup_optimizing_2019}. Most of these works consider codes in a code-capacity setting or a single application of the noise channel, without repeated syndrome measurement. 

Our work differs from these works in three ways. First, we optimize the deformation as a small repeating patch, so it is found by search rather than designed by hand, and its search space does not grow with the code size. Second, we compare patch deformation, global deformation, and direct code search under the same noise models, decoders, and cost function. Third, we run these comparisons in both the code-capacity and circuit-level settings, test whether solutions transfer between them, and include non-identical and correlated noise. To our knowledge, no earlier work combines these.

\section{Optimization framework}
\label{sec:framework}

In this section, we describe our framework for tailoring codes to a fixed noise model $\mathcal{N}$ and decoder. We begin by defining the common cost function $J$ (Sec.~\ref{sec:cost-function}), which all approaches minimize with the same $\mathcal{N}$ and decoder. We then describe the approaches, patch and global Clifford deformation (Sec.~\ref{sec:clifford-deformation}) and direct code search (Sec.~\ref{sec:code-search}), and finally the algorithms that search their solution spaces (Sec.~\ref{sec:opt-algo}).

\subsection{Cost function}

\label{sec:cost-function}

All three approaches minimize the same cost function $J$. We compute $J$ from the decoded logical error rates, rather than from a proxy, of each candidate code: $p_L$ in Eq.~\eqref{eq:ler} in the code-capacity setting, and $p_0$ and $p_+$ of the two memory experiments in the circuit-level setting. This choice aligns the cost function directly with the quantity used for the performance comparison. It includes the complete error distribution and the response of the chosen decoder. The practical performance of a code cannot be separated from the decoder used to operate it. This also eliminates a solution that performs well under an efficient proxy cost function but poorly under the target noise model and decoder. This choice comes with a higher computational cost. Each candidate requires a decoded estimate of its logical error rate, by Monte Carlo sampling or, for small codes, by enumerating errors. We accept this cost to obtain a direct comparison at the finite code sizes and physical error rates considered here.  Our framework is not restricted to this objective. We discuss alternatives in Appendix~\ref{app:cost-function}. Other objectives and constraints can also be added. We do this in some code searches, which also require a minimum code distance (Sec.~\ref{sec:cl-result}) or a maximum check weight (Appendix~\ref{app:code-search-constraint}).

In the code-capacity setting, the cost is the logical error rate $p_L$ in Eq.~\eqref{eq:ler}.  Since $p_L$ counts any nontrivial logical error, it already covers $X$-, $Y$-, and $Z$-type logical errors, and a single number is enough. In the circuit-level setting, we evaluate both the $X$- and $Z$-memory experiments. Under biased noise, $p_+$ and $p_0$ can differ significantly. Optimizing only one memory can therefore improve one logical component at the expense of the other. To combine the two values as our cost function, following~\cite{benito_optimizing_2026,vezvaee_surface_2026}, we define
\begin{equation}
F_{E}^{<} := (1-p_0)(1-p_+). \label{eq:fidelity_score}
\end{equation}
We minimize the \textit{two-basis infidelity},
\begin{equation}
J = 1-F_{E}^{<} = p_0 + p_+ - p_0 p_+ . \label{eq:cost}
\end{equation}

This is the probability that at least one of the two memory experiments fails when they are run independently. Since $J \geq \max(p_0, p_+)$, a code cannot lower $J$ by improving one memory experiment while the other stays poor, so $J$ favors codes that do well in both. For codes with $k>1$, we replace $p_0$ and $p_+$ with the block failure probabilities $p_{00\ldots0}$ and $p_{++\cdots+}$. The cost $J$ is not exactly the entanglement infidelity $1-F_{E}$. Under the approximation discussed in Appendix~\ref{app:entanglement-fidelity}, the two differ by at most about a factor of two. We use $J$ only to rank codes with the same $k$ under the same experimental and decoding conditions.

\subsection{Clifford deformation}
\label{sec:clifford-deformation}

Given an \textit{original code} $C_0$, we search for the Clifford deformation $\mathcal{D}$ that gives the best deformed code $\mathcal{D}C_0\mathcal{D}^\dagger$:
\begin{equation}
    \label{eq:cost-clifford}
    \mathcal{D^*} = \operatorname*{arg\,min}_{\mathcal{D}} J(\mathcal{D}C_0\mathcal{D^{\dagger}} ; \mathcal{N} ),
\end{equation}
where the cost $J$ is $p_L$ in Eq.~\eqref{eq:ler} in the code-capacity setting and the two-basis infidelity in Eq.~\eqref{eq:cost} in the circuit-level setting. The optimized code is $\mathcal{D}^* C_0 \mathcal{D}^{*\dagger}$.

In \textit{global deformation}, we choose $D_i$ independently for each of the $n$ qubits. For general biased noise, each qubit has six choices (Sec.~\ref{sec:clifford-deformation-bg}), so the search space has $6^n$ elements. For $Z$-biased noise with $p_X = p_Y$, only three choices, $I$, $H_{XZ}$, and $H_{YZ}$, give different performance, so the search space shrinks to $3^n$. Either way, it is feasible only for small codes.

However, many codes have a periodic layout, which we use to reduce the search space. In \textit{patch deformation}, we choose the gates of a small repeating unit cell, the patch, with $m \ll n$ qubits, and a fixed translation rule repeats it across the code. The search space then has only $6^m$ or $3^m$ elements, whatever the code size. The cost of evaluating each candidate, however, still grows with the code size.

\begin{figure}[!tb]
    \centering
    \includegraphics[width=1.0\linewidth]{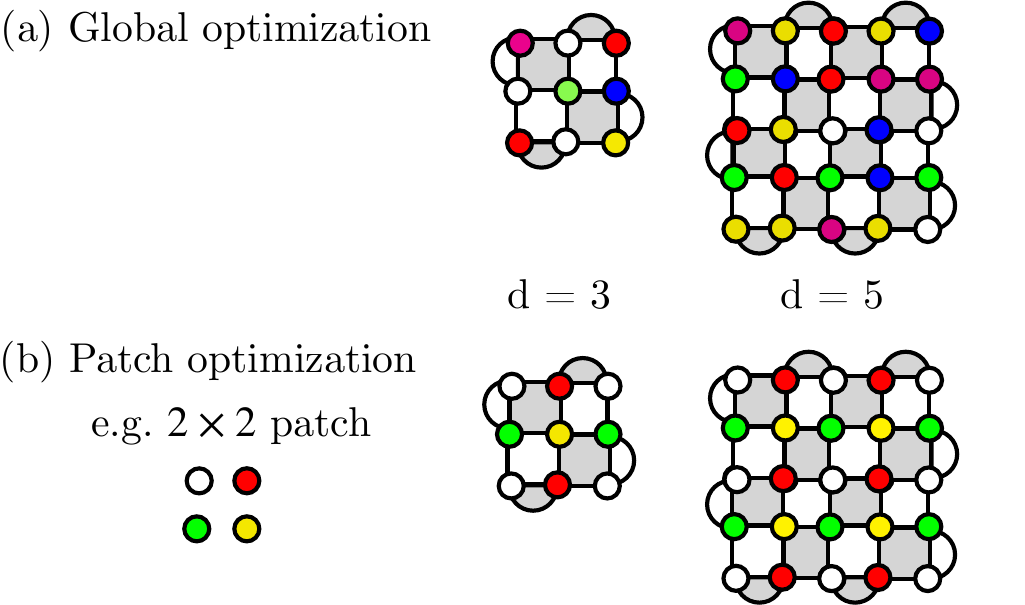}
    \caption{Global and patch deformation of the surface code. The color of each qubit shows its single-qubit Clifford $D_i$, as listed in Sec.~\ref{sec:clifford-deformation-bg}. (a) Global deformation chooses $D_i$ for every qubit. (b) Patch deformation chooses $D_i$ for the qubits of a small $2\times 2$ patch and repeats the patch across the lattice by translation.}
\label{fig:global-patch}
\end{figure}

We illustrate both approaches with the surface code in Fig.~\ref{fig:global-patch}. We choose it because its stabilizers act only on neighboring qubits of a 2D lattice, so the best gate on a qubit should depend mainly on its neighbors. We can define a $2\times 2$ patch and translate it to construct the deformed surface code as illustrated in Fig.~\ref{fig:global-patch}(b). As an example, the XZZX surface code~\cite{bonilla_ataides_xzzx_2021}, where we apply the Hadamard gate $\tikz\draw[black, fill=red] (0,0) circle (0.12cm);\ H_{XZ}$ to every other qubit, can be constructed with the following $2\times2$ patch: $\left[ \begin{matrix}
\tikz\draw[black, fill=white] (0,0) circle (0.12cm);\ I &  \tikz\draw[black, fill=red] (0,0) circle (0.12cm);\    H_{XZ} \\
\tikz\draw[black, fill=red] (0,0) circle (0.12cm); \ H_{XZ} & \tikz\draw[black, fill=white] (0,0) circle (0.12cm);\  I  \\
\end{matrix} \right]$. The simplest patch is a $1\times1$ patch which applies the same Clifford to every qubit. 

Repeating the patch assigns a Clifford to every data qubit in the layout, including those at the boundary. This assignment depends only on the qubit positions. A global deformation can assign different Cliffords to qubits that occupy the same position in different copies of the patch. If the best-performing deformation requires such a distinction, a single repeating patch cannot reproduce it. This can matter at the boundaries of a code or when the noise varies across the device.

Even so, translating a single patch is the simplest way to parametrize a deformation, and it suits the codes and noise models studied here. Wherever both can be run, the best patch performs close to global deformation in most cases (Secs.~\ref{sec:cc-result}, \ref{sec:cl-result} and~\ref{sec:cl-scalability}). For codes with less regular structure, or for noise that is not periodic with the patch, the deformation can be assembled from a small set of tiles $\{T_1, \dots, T_r\}$, where tile $T_j$ assigns Cliffords to $m_j$ qubits, together with a tiling rule $f$ that places them on the code, so that $\mathcal{D} = f(T_1, \dots, T_r)$. The optimization variables are then the gates of all tiles, and the search space, $6^{m_1 + \dots + m_r}$ for general biased noise, does not grow with $n$ as long as the tiles have a fixed size.

\subsection{Direct code search}
\label{sec:code-search}

In \textit{direct code search}, we do not restrict candidates to Clifford deformations of an existing code. Instead, it searches the space of codes directly, extending the framework of Ref.~\cite{webster_engineering_2025}. For fixed $n$ and $k$, any stabilizer code can be written in a canonical form that consists of three binary matrices and a qubit permutation (see Appendix~\ref{app:canonical-form} for more details). The matrices have $O(n^2)$ entries, so the search space has $2^{O(n^2)}$ elements, and searching only over CSS codes shrinks it. For the rest of the paper, it is enough to know that a binary string that encodes the canonical form determines a code, and vice versa. 

Let $\theta$ be the canonical form of a code $C(\theta)$. Direct code search then solves
\begin{equation}
    \label{eq:cost-search}
    \theta^* = \operatorname*{arg\,min}_{\theta} J(C(\theta); \mathcal{N}),
\end{equation}
and the optimized code is $C(\theta^*)$. In the code-capacity setting, we search over all stabilizer codes with the given $n$ and $k$.

At the circuit level, each candidate code also needs a syndrome extraction circuit. Several methods can generate and optimize such circuits~\cite{liu_alphasyndrome_2026, viszlai_prophunt_2026,strikis_high-performance_2026, zhang_optimal_2026,ye_reinforcement_2026,tan_syndrome_2026}, but most of them target CSS codes. We therefore use a two-stage process for direct code search at the circuit level. First, we search over CSS codes with the given $n$ and $k$, evaluating each candidate with its syndrome extraction circuit under the target noise. Second, we apply global deformation to the best CSS code and deform its circuit. This keeps the search tractable, but it does not guarantee the best code–deformation pair, since another CSS code might perform better after deformation. The search is also restricted to codes that are equivalent to CSS codes under local Clifford gates, which excludes some stabilizer codes.

\subsection{Optimization algorithms}
\label{sec:opt-algo}

Equations~\eqref{eq:cost-clifford} and~\eqref{eq:cost-search} are discrete optimization problems. We first write the optimization variable of each approach. For global deformation of an $n$-qubit code, the variable is $\mathbf{x} = [x_1, x_2, \dots, x_n] \in \mathcal{X}^n$, where $x_i$ is the gate $D_i$ on qubit $i$. Here, $\mathcal{X}$ is the set of six single-qubit Clifford gates, or $\{I, H_{XZ}, H_{YZ}\}$ under $Z$-biased noise with $p_X = p_Y$. For patch deformation with a patch of $m$ qubits, the variable is $\mathbf{p} = [p_1, p_2, \dots, p_m] \in \mathcal{X}^m$, and tiling the patch over the code maps $\mathbf{p}$ to $\mathbf{x}$. For direct code search with given $n$ and $k$, the variable is $\theta$, written as a binary string $\mathbf{x} = [x_1, x_2, \dots, x_l] \in \{0,1\}^l$ that encodes the canonical form, where $l$ is its length. Refer to Appendix~\ref{app:canonical-form} for more details on how to construct an $[[n,k]]$ code from $\mathbf{x}$.

When the solution space is small, we evaluate every candidate and keep the one with the lowest $J$. We call this \textit{exhaustive search}. When $J$ is estimated by sampling, exhaustive search returns the candidate with the lowest estimated cost. We use it for patch deformation and global deformation of small codes. For larger spaces, we use a \textit{genetic algorithm} (GA), a metaheuristic evolutionary algorithm that Ref.~\cite{webster_engineering_2025} also used for code search. We describe it briefly here and refer to Ref.~\cite{mitchell_introduction_1996} and Appendix~\ref{app:hyperparam-ga} for more details. The genotype of a candidate is its variable $\mathbf{x}$, and its cost is $J$. The GA starts from a population of random candidates. In each generation, it selects candidates with low $J$ and combines them by crossover and mutation to form the next generation. It stops when $J$ stops improving or after a maximum number of generations, and it returns the best candidate found in any generation. Unlike exhaustive search, the GA does not guarantee the minimum of $J$. Other discrete optimizers can replace it. For example, Ref.~\cite{chengyu_bayesian_2026} uses Bayesian optimization to explore the space of codes more efficiently.

\section{Numerical Experiments}
\label{sec:experiments}

We now numerically compare the three approaches introduced in Sec.~\ref{sec:framework}. After the setup in Sec.~\ref{sec:setup}, Secs.~\ref{sec:cc-result} and~\ref{sec:cl-result} compare the gain and cost of the approaches under code-capacity and circuit-level noise, and Sec.~\ref{sec:cl-scalability} shows how the gain of patch deformation grows with the code distance. These results support the second finding stated in the Introduction: the more costly approaches can give larger gains, but the cheapest one, patch deformation, still gives a large gain. Sections~\ref{sec:cc-to-cl} and~\ref{sec:cl-robustness} test whether a solution still works when the noise setting, the bias, or the code distance differs from the one it was optimized for. Sections~\ref{sec:non-identical-noise},~\ref{sec:correlated-noise}, and~\ref{sec:corr-location} study non-identical noise from device calibration and spatially correlated noise. These results support the first finding: the optimization needs an accurate model of the target noise.

\subsection{Experimental setup}
\label{sec:setup}

\begin{figure}[!thb]
    \centering
    \includegraphics[width=0.9\linewidth]{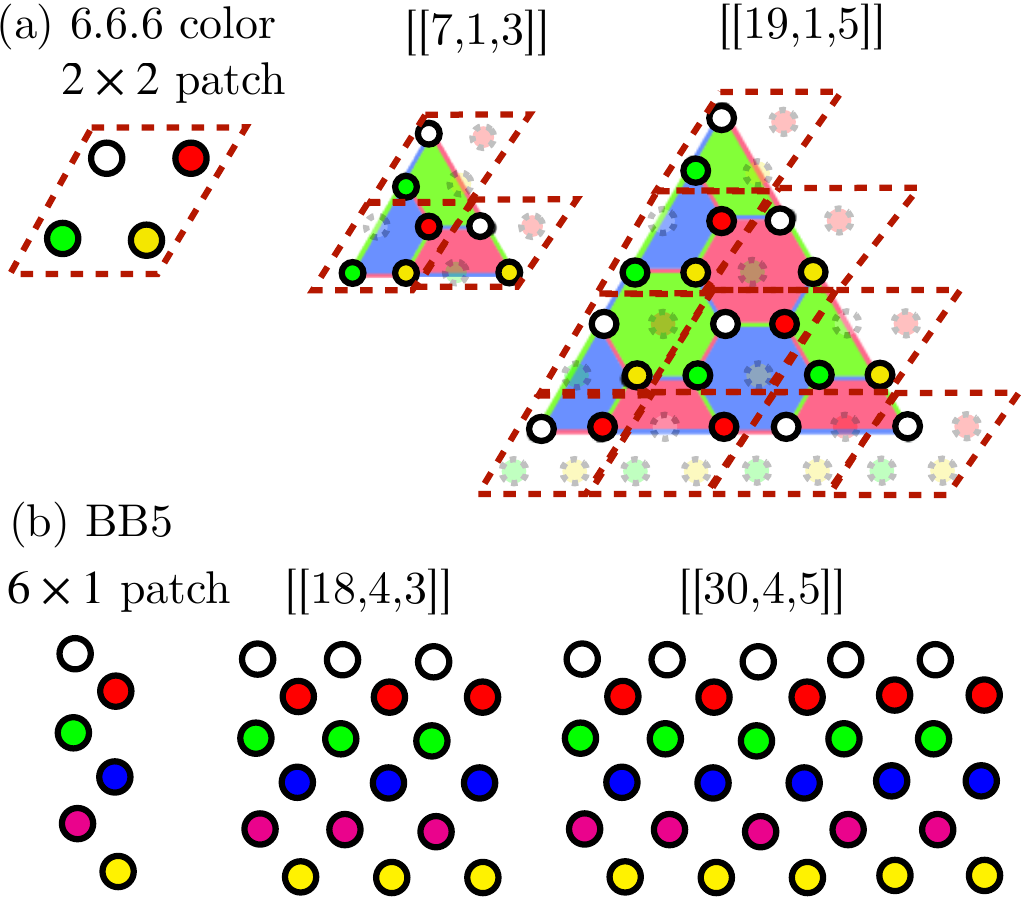}
    \caption{Best patches for (a) the 6.6.6 color code ($2\times2$) and (b) the BB5 code ($6\times1$), tiled onto the distance-$3$ and distance-$5$ codes. The surface code patch is shown in Fig.~\ref{fig:global-patch}(b). Qubits with the same color receive the same Clifford gate. The colors show one example assignment, with the gate colors of Sec.~\ref{sec:clifford-deformation-bg}. The gates themselves are optimized for each noise model, and the optimized patches are listed in Appendix~\ref{app:cc-cl-patches}. Faded circles are patch positions that fall outside the code.}
\label{fig:patch-construction}
\end{figure}

Our framework can take any stabilizer code as the original code for Clifford deformation. To demonstrate its broad applicability, we test it on three experimentally realized code families: the rotated surface code~\cite{kitaev_fault-tolerant_2003} (realized in, e.g., Refs.~\cite{acharya_quantum_2024,he_experimental_2025,vezvaee_surface_2026}), the 6.6.6 color code~\cite{bombin_topological_2006} (realized in, e.g., Refs.~\cite{lacroix_scaling_2025,pogorelov_experimental_2025,lavasani_quantum_2026}), and the qLDPC weight-5 bivariate bicycle (BB5) code~\cite{ye_quantum_2025} (realized in Ref.~\cite{tham_breakeven_2026}). Complete code definitions and qubit orderings, which fix how a deformation is applied, are given in Appendix~\ref{app:code-definition}.

We compare the \textit{original} code, without deformation, with the best code found by each approach:
\begin{enumerate}[noitemsep]
    \item \textit{global} deformation (Sec.~\ref{sec:clifford-deformation});
    \item \textit{patch} deformation (Sec.~\ref{sec:clifford-deformation} and below);
    \item \textit{direct code search} (Sec.~\ref{sec:code-search}), with the same $n$ and $k$ as the original code, although its distance can differ.
\end{enumerate}
Where available, we also compare with \textit{known} Clifford deformations from the literature: the XZZX code~\cite{bonilla_ataides_xzzx_2021} for the surface code and the $X^3Z^3$ code~\cite{tiurev_domain_2024} for the 6.6.6 color code. We are not aware of such a deformation for the BB5 code. Each subsection shows only the codes that its question needs.

Patch deformation has two steps: we first fix the shape of the patch and then optimize the gates in it. The shape itself is a design choice. We chose a few shapes for each code from its layout and from known deformations. Appendix~\ref{app:patches} compares them under code-capacity and circuit-level noise, and the shapes we use are the best, or tied for the best, in both settings. In the rest of the paper, we use the best of these for each code: the $2\times2$ patch for the surface code in Fig.~\ref{fig:global-patch}(b), the $2\times2$ patch for the 6.6.6 color code in Fig.~\ref{fig:patch-construction}(a), and the $6\times1$ patch for the BB5 code in Fig.~\ref{fig:patch-construction}(b). Other shapes could perform better. However, every tiled patch is one of the candidates of global deformation, so the gap between the patch and global deformation gives a rough bound on how much better another shape could perform. If this gap were large, the patch design could be extended to other tiles or to a set of different tiles, as sketched in Sec.~\ref{sec:clifford-deformation}.

We use exhaustive search for all patches and for global deformation of codes with fewer than $10$ qubits, and the GA for global deformation of larger codes and for direct code search.  We implement the GA with the \texttt{MEALPY} library~\cite{van2023mealpy}, using the settings in Appendix~\ref{app:hyperparam-ga}.

\subsection{Approach comparison under code-capacity noise}
\label{sec:cc-result}

\begin{figure}[!htb]
    \centering
    \includegraphics[width=1.0\linewidth]{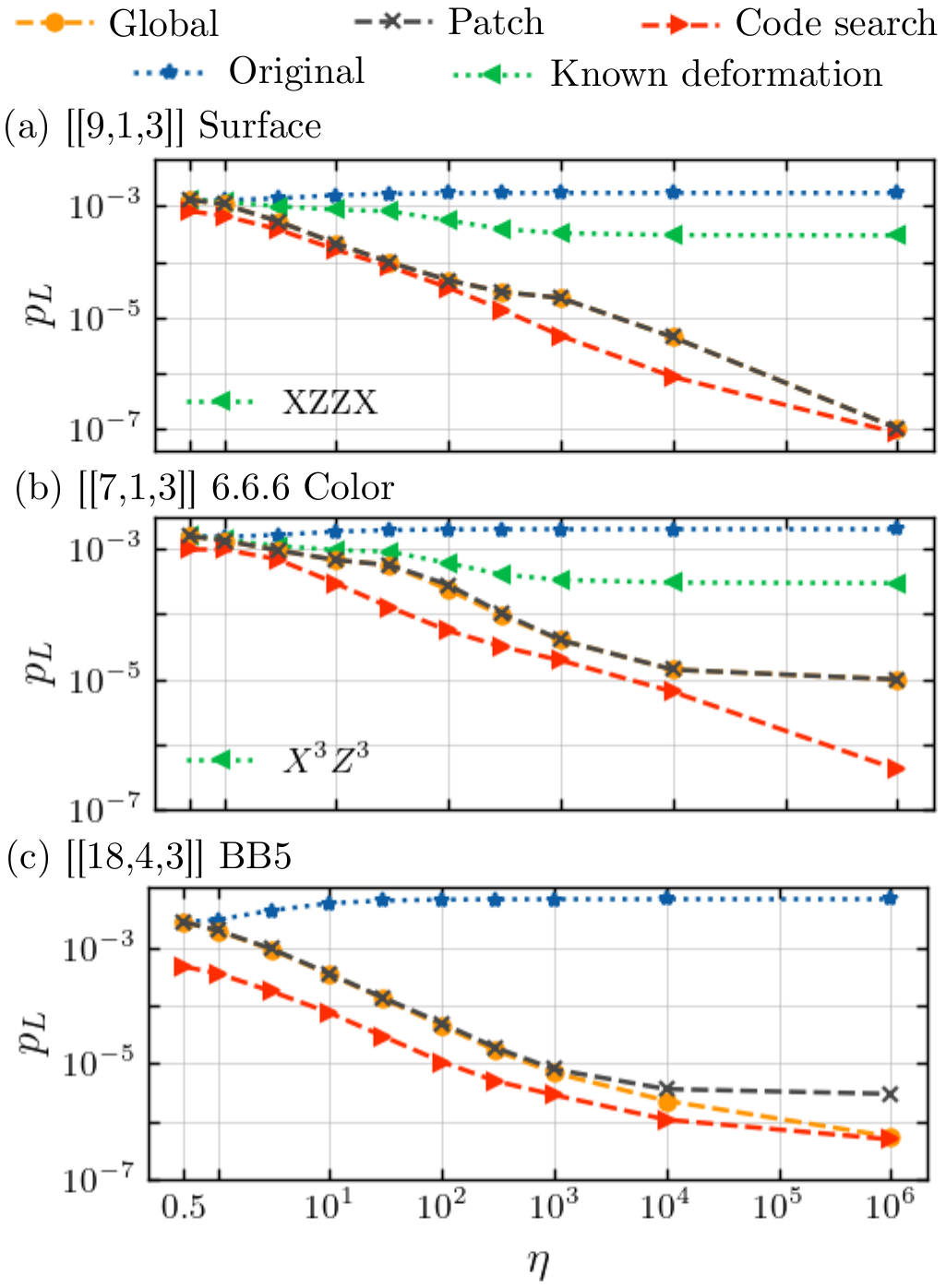}
    \caption{Code-capacity performance of the $d=3$ (a) surface, (b) 6.6.6 color, and (c) BB5 codes under $Z$-biased noise with $p_{\mathrm{err}} = 0.01$. Each marker is a value of $\eta$ at which we optimize, from $\eta = 0.5$ (depolarizing) to $\eta = 10^6$. Dashed lines show optimized codes, and dotted lines show the original and known deformed codes. }

    \label{fig:cc-result}
\end{figure}

We first compare the optimization approaches under code-capacity noise, in particular $Z$-biased noise. This isolates the effect of the code from errors introduced by the syndrome extraction circuit and provides a controlled benchmark for the circuit-level results later. 

\textit{Setup.} We focus on the $d=3$ code of each family: the $[[9,1,3]]$ rotated surface code, the $[[7,1,3]]$ 6.6.6 color code, which is the Steane code~\cite{steane_multiple-particle_1996}, and the $[[18,4,3]]$ BB5 code. We fix $p_{\mathrm{err}}=0.01$ and vary the $Z$-bias $\eta$ from $0.5$ (depolarizing) to $10^6$. For each value of $\eta$, we optimize each approach independently. Since the noise is $Z$-biased, we restrict each $D_i$ to $\{I, H_{XZ}, H_{YZ}\}$. We compute
$p_L$ in Eq.~\eqref{eq:ler} with a maximum likelihood (ML) decoder that enumerates the most likely errors, following Ref.~\cite{rigby_optimizing_2020}. This gives $p_L$ without statistical error, and the contribution of the neglected errors is too small to resolve in any of our code-capacity figures. For the BB5 code, which has $k=4$, $p_L$ is the probability that at least one logical qubit fails. Therefore, comparisons should be made within each panel because the BB5 code encodes four logical qubits, whereas the surface and color codes encode one.

\textit{Results.} Figure~\ref{fig:cc-result} shows $p_L$ as a function of $\eta$. From $\eta = 3$ on, all optimized codes improve on the original and known codes, and the gap to the original code grows with $\eta$. The original codes get slightly worse as $\eta$ grows, since they were designed for balanced noise. At $\eta = 10^6$, global and patch deformation reduce $p_L$ by about four orders of magnitude for the surface code and two for the color code. For the BB5 code, the reduction is about four orders of magnitude for global deformation and three for patch deformation.

As expected, the more costly approaches give lower $p_L$, since the search space of each one contains those of the cheaper ones. Direct code search gives the lowest $p_L$ for all three codes. Patch deformation matches global deformation for the surface and color codes over the whole range of $\eta$. For these two codes, we find global deformation by exhaustive search, so no other patch shape could do better at this size.  For the BB5 code, the two agree up to $\eta \approx 10^3$, after which the $6\times1$ patch levels off at about $3\times10^{-6}$ while global deformation keeps improving. There, a better patch shape could help. For the surface code at $\eta = 10^2$, global and patch deformation also stay ahead of the original and XZZX codes for $p_{\mathrm{err}}$ from $2\times10^{-4}$ to $0.1$ (Appendix~\ref{app:perr-cc-cl}). Direct code search is the only approach that clearly beats the original code at $\eta = 0.5$.  This is because at $\eta = 0.5$, the channel is unbiased, and the depolarizing channel is unchanged by Clifford deformation. The gain comes from finding a different, better code with the same $n$ and $k$. 

The discovered solutions provide some insight into the performance trends in Fig.~\ref{fig:cc-result}. For the surface and color code, direct code search retains distance $d=3$ up to $\eta=10^4$ and $10^3$, respectively. For the BB5 size, it finds an $[[18,4,4]]$ code for $\eta\leq10^3$, improving on the distance $d=3$ of the original BB5 code. At stronger biases, the conventional distance decreases: the searched surface and color codes reach $d=1$, while the BB5 code returns to $d=3$. Since the search directly minimizes the decoded logical failure probability rather than maximizing distance, it can sacrifice protection against rare Pauli errors to obtain stronger protection against the dominant errors. The best patch also changes little with the bias: the same $2\times2$ patterns $\left[ \begin{matrix}
\tikz\draw[black, fill=blue] (0,0) circle (0.12cm);\ H_{YZ} &  \tikz\draw[black, fill=red] (0,0) circle (0.12cm);\    H_{XZ} \\
\tikz\draw[black, fill=white] (0,0) circle (0.12cm); \ I & \tikz\draw[black, fill=blue] (0,0) circle (0.12cm);\  H_{YZ}  \\
\end{matrix} \right]$ are found for the surface code over $1\leq \eta \leq10^3$  and $\left[ \begin{matrix}
\tikz\draw[black, fill=white] (0,0) circle (0.12cm);\ I &  \tikz\draw[black, fill=white] (0,0) circle (0.12cm);\ I \\
\tikz\draw[black, fill=red] (0,0) circle (0.12cm); \ H_{XZ} & \tikz\draw[black, fill=blue] (0,0) circle (0.12cm);\  H_{YZ}  \\
\end{matrix} \right]$ for the color code over all $\eta$, whereas the BB5 $6\times1$ pattern changes more frequently. The optimized patch assignments used in the main figures are listed in Appendix~\ref{app:cc-cl-patches}. Complete outputs, including global deformations and the stabilizer descriptions of the searched codes, are available in our code repository~\cite{github}.

The direct code search above allows any stabilizer code, so it can return codes with mixed Pauli or high-weight checks that are hard to implement. In Appendix~\ref{app:code-search-constraint}, we repeat it with a maximum check weight or with a CSS constraint. With the weight limit, direct code search stays comparable to Clifford deformation, better for some codes and biases and worse for others. The CSS codes we find are worse than global and patch deformation for all $\eta \geq 3$, likely because only the $X$-type checks of a CSS code detect the dominant $Z$ errors, and we fix them to half of the checks. %

\textit{Takeaway.} Whichever approach we use, tailoring the code to the noise gives larger gains as the bias grows. This agrees with earlier work on bias-tailored codes~\cite{tuckett_ultrahigh_2018,bonilla_ataides_xzzx_2021,dua_clifford-deformed_2024,roffe_bias-tailored_2023}, and our results add further evidence for it. At small size, more freedom gives better codes: direct code search is best, followed by global and then patch deformation, in line with the second finding of Sec.~\ref{sec:intro}. With the patch shapes we chose, patch deformation loses little here because both the codes and the IID noise are translation invariant, which suits a single repeated patch. It matches global deformation for the surface and color codes and falls behind only for the BB5 code at strong bias, using only $3^4$ or $3^6$ choices, a number that does not grow with the code, compared with $3^7$ to $3^{18}$ for global deformation.

The code-capacity setting assumes perfect stabilizer measurements and does not account for error propagation through the syndrome-extraction circuit. We next test whether the solutions found here remain effective when evaluated in the circuit-level setting.

\subsection{Transfer of deformations from code-capacity to circuit-level noise}

\label{sec:cc-to-cl}

\begin{figure}[!htb]
    \centering
    \includegraphics[width=1.0\linewidth]{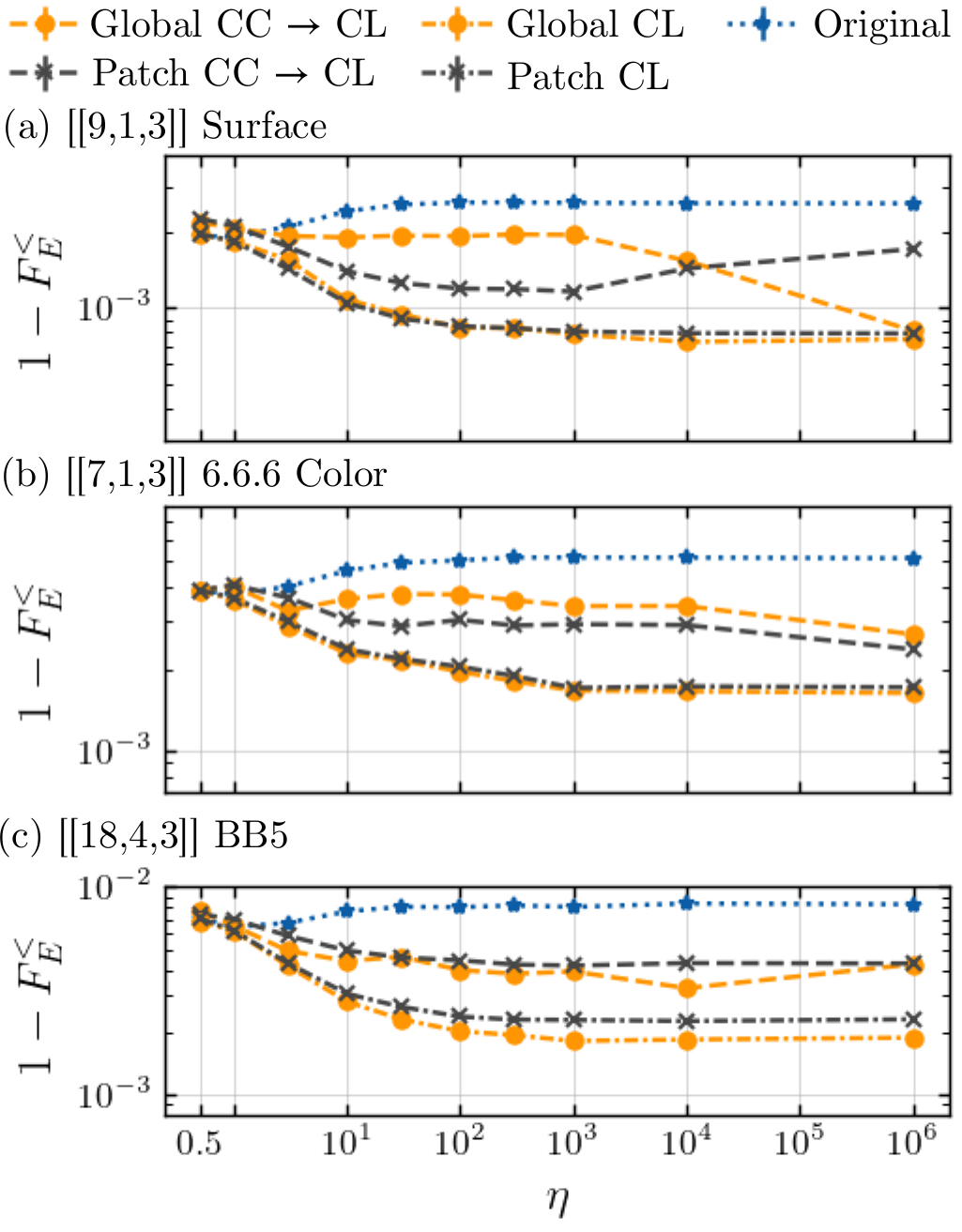}
\caption{Transfer from code-capacity (CC) to circuit-level (CL) for the $d=3$ (a) surface, (b) 6.6.6 color, and (c) BB5 codes under $Z$-biased noise with $p_{\mathrm{err}} = 0.001$. Dashed lines show deformations optimized in code capacity and evaluated at the circuit level (CC$\to$CL). Dash-dotted lines show deformations optimized at the circuit level. The dotted line is the original code. Error bars show one standard error (Eq.~\eqref{eq:stderr}).}
\label{fig:cc-to-cl-result}
\end{figure}

We now ask whether the deformations found at code capacity remain effective at the circuit level when a syndrome extraction circuit is included. We do not test whether the codes found by direct code search transfer. In the code-capacity setting, direct code search returns a general stabilizer code, which is often not CSS. Building a good syndrome extraction circuit for such a code is not straightforward, since most circuit construction methods target CSS codes. Instead, we search directly at the circuit level with the two-stage approach described in Sec.~\ref{sec:code-search} and show the results in Sec.~\ref{sec:cl-result}.

\textit{Setup.} In the circuit-level setting, we insert the channel given in Eq.~\eqref{eq:noise-iid} after each reset, before each measurement, after each single-qubit gate, and independently on both qubits after each two-qubit gate, following Ref.~\cite{das_clifford-deformed_2026}. We also apply the channel to each data qubit at the start of each syndrome round, which stands in for idle errors. We do not add a separate channel at each idle time step within a round. We set $p_{\mathrm{err}} = 0.001$. For the surface code at $\eta = 10^2$, Appendix~\ref{app:perr-cc-cl} shows that global and patch deformation stay ahead of the original and XZZX codes for $p_{\mathrm{err}}$ from $5\times10^{-5}$ to $2\times10^{-2}$.

Because the same $Z$-biased channel follows every gate, our model assumes that every gate is \textit{bias-preserving}: noise during a gate does not turn the dominant $Z$ errors into $X$ or $Y$ errors. This is optimistic for many platforms. The noise model is an input to the framework, so Appendix~\ref{app:non-bp} reruns the search for the surface code under two other models: one in which only the CZ gate preserves the bias, and one that also adds long idling. In both, deformation still lowers $1 - F_E^<$, and the gain grows with distance, to about $5\times$ and $11\times$ at $d = 7$. A deformation optimized under our model and then used under these models gives about $3\times$ less gain at $d = 7$, so the search should use the noise model of the target device. %

The cost function is the two-basis infidelity $J = 1 - F_E^<$ in Eq.~\eqref{eq:cost}. We estimate the logical error rates $p_0$ and $p_+$  of the $Z$- and $X$-memory experiments with the \texttt{Stim} library~\cite{gidney_stim_2021}. Each experiment runs for $d$ rounds, and we sample $N = 10^{6}$ shots of each. For each candidate deformation, we first apply the Clifford deformation to the noiseless circuit of the original code, as described in Sec.~\ref{sec:clifford-deformation-bg} and Appendix~\ref{app:syndrome-deforming-circuit}, and then insert circuit-level noise. \texttt{Stim} samples the resulting noisy circuit and generates its full, undecomposed detector error model (DEM).

We use Tesseract~\cite{beni_tesseract_2025} as the decoder. It searches for the most likely error that explains the measured syndromes using the DEM, so it decodes with the same biased noise model that generates the samples.  Unlike the maximum-likelihood decoder that we use in the code-capacity setting, Tesseract is approximate. However, Appendix~\ref{app:decoder-cl} shows that it agrees closely with more accurate but more expensive decoders. Tesseract is chosen because it provides a suitable balance between decoding accuracy and computational cost.

We estimate $p_0$ and $p_+$ from separate runs, so the two estimates are independent, and the standard error of $J$ follows from the usual error propagation,
\begin{equation}
\sigma_J = \sqrt{(1-p_0)^2\,\sigma_{+}^2 + (1-p_+)^2\,\sigma_{0}^2},
\label{eq:stderr}
\end{equation}
where $\sigma_{0} = \sqrt{p_0(1-p_0)/N}$ and $\sigma_{+} = \sqrt{p_+(1-p_+)/N}$ are the binomial standard errors.

The surface code circuits are generated using \texttt{Stim}'s built-in memory-circuit generator~\cite{gidney_stim_2021}. For the 6.6.6 color code, we use the superdense syndrome extraction circuits~\cite{gidney_new_2023,lee2025color}. The BB5 circuits are generated using the \texttt{Macro-scheduler} library~\cite{tan_syndrome_2026}. The selected BB5 schedule contains five two-qubit interaction layers per syndrome round.  

For each $\eta$, we compare two solutions. The first is the deformation found in the code-capacity setting at the same $\eta$ (Sec.~\ref{sec:cc-result}), evaluated at the circuit level (CC$\to$CL). The second is found by optimizing directly at the circuit level (CL) using the same approaches. Both settings use the single-qubit channel of Eq.~\eqref{eq:noise-iid} with the same $\eta$. We do not otherwise match the code-capacity model to the circuit: it keeps $p_{\mathrm{err}} = 0.01$ from Sec.~\ref{sec:cc-result}, and it has no noise on the ancillas, gates, or measurements. A different $p_{\mathrm{err}}$ could change the code-capacity solution, but no model with noise on the data qubits alone includes errors on the ancillas, which flip check outcomes and spread to the data qubits through the two-qubit gates. As we discuss below, these effects help shape the circuit-level solutions.

\textit{Results.} Figure~\ref{fig:cc-to-cl-result} shows that code-capacity optimization does not reliably find the best circuit-level deformation. The transferred solutions (CC$\to$CL) gain much less than those optimized directly at the circuit level (CL). Their results are also less consistent, because the code-capacity solution changes with $\eta$. For the surface code, the transferred patch gets worse at strong bias, but the transferred global deformation instead catches up at $\eta=10^6$, where it differs from a CL solution at only the center qubit.  For the color code, the transferred solutions lower $1 - F_E^<$ by only about $1.4$--$2.2\times$ for $\eta\geq10$, compared with about $1.9$--$3.1\times$ for the CL solutions. For the BB5 code, they are about $2\times$ worse than the CL solutions at high bias.

The solutions themselves show why the two settings differ. The code-capacity patches use both \tikz\draw[black, fill=red] (0,0) circle (0.12cm);  $H_{XZ}$ and \tikz\draw[black, fill=blue] (0,0) circle (0.12cm);  $H_{YZ}$, but the circuit-level solutions use almost only \tikz\draw[black, fill=white] (0,0) circle (0.12cm);  $I$ and \tikz\draw[black, fill=red] (0,0) circle (0.12cm);  $H_{XZ}$ at $d=3$. For $\eta\geq3$, the best $1\times1$ patch applies \tikz\draw[black, fill=red] (0,0) circle (0.12cm);  $H_{XZ}$ to every qubit for all three codes. For the surface and color codes, this patch gives no gain under code-capacity noise, but it lowers $1 - F_E^{<}$ at the circuit level. The gain must therefore depend on an effect that only appears at the circuit level. 

We can explain this by looking at the ancillas. A deformation changes the data qubits, but the ancilla noise remains $Z$-biased. A $Z$ error on an ancilla can flip the result of a check whose ancilla is in the $X$ basis during the two-qubit gates, but not one whose ancilla is in the $Z$ basis. The color- and BB5-code circuits prepare and measure these ancillas in the $X$ basis, and the surface-code circuit puts them in the $X$ basis with a Hadamard gate before and after the two-qubit gates. In the original code, these are the checks that detect the dominant $Z$ errors on the data qubits. Applying \tikz\draw[black, fill=red] (0,0) circle (0.12cm);  $H_{XZ}$ moves the detection of these errors to the more reliable checks in the $Z$ basis. Code-capacity noise assumes perfect checks, so it cannot capture this effect. This helps explain why its solutions transfer poorly to the circuit level. The effect relies on the ancillas keeping their $Z$ bias, as assumed in our bias-preserving noise model (Appendix~\ref{app:non-bp}).

The circuit-level results also level off at much lower bias than the code-capacity results. Since we vary $\eta$ at fixed $p_{\mathrm{err}}$, a larger $\eta$ removes $X$ and $Y$ errors but leaves $Z$ errors at a rate close to $p_{\mathrm{err}}$. $1 - F_E^<$ therefore stops improving once most failures are caused by $Z$ errors alone. How soon this happens depends on how many $Z$ errors are needed to cause a failure. In the code-capacity setting, the optimized deformations need a high-weight pattern of $Z$ errors on the data qubits, so failures that involve the rarer $X$ and $Y$ errors still dominate, and $p_L$ keeps decreasing up to $\eta=10^6$. At the circuit level, $Z$ errors also occur on the ancillas and during syndrome extraction, where they can flip measurement outcomes or spread to the data qubits. A few such errors can then cause a failure, so failures from $Z$ errors alone dominate already at moderate bias, and a larger $\eta$ gives little further gain.

As in the code-capacity setting, the circuit-level search finds the same small patches over a broad range of biases. For the color code, the $2\times2$ patch $\left[ \begin{matrix}
\tikz\draw[black, fill=red] (0,0) circle (0.12cm);\ H_{XZ} &  \tikz\draw[black, fill=red] (0,0) circle (0.12cm);\    H_{XZ} \\
\tikz\draw[black, fill=red] (0,0) circle (0.12cm); \ H_{XZ} & \tikz\draw[black, fill=white] (0,0) circle (0.12cm);\  I  \\
\end{matrix} \right]$ is best from $\eta=3$ to $10^6$. For the surface code, the search returns two patches for $\eta\geq3$, $\left[ \begin{matrix}
\tikz\draw[black, fill=red] (0,0) circle (0.12cm);\ H_{XZ} &  \tikz\draw[black, fill=red] (0,0) circle (0.12cm);\    H_{XZ} \\
 \tikz\draw[black, fill=white] (0,0) circle (0.12cm);\  I & \tikz\draw[black, fill=red] (0,0) circle (0.12cm); \ H_{XZ}  \\
\end{matrix} \right]$ and $\left[ \begin{matrix}
\tikz\draw[black, fill=red] (0,0) circle (0.12cm);\ H_{XZ} &  \tikz\draw[black, fill=red] (0,0) circle (0.12cm);\    H_{XZ} \\
\tikz\draw[black, fill=white] (0,0) circle (0.12cm); \ I & \tikz\draw[black, fill=white] (0,0) circle (0.12cm);\  I  \\
\end{matrix} \right]$, which differ only at the center qubit. The BB5 patches found for $\eta\geq3$ also describe a single deformed code (Appendix~\ref{app:cc-cl-patches}). We list all optimized patches in Appendix~\ref{app:cc-cl-patches}, and the complete outputs, including global deformations, are in our code repository~\cite{github}.

\textit{Takeaway.} Deformations optimized at code capacity are not reliably effective at the circuit level, because code capacity cannot see the effect of noise during syndrome extraction. Optimizing directly at the circuit level gives a consistent improvement. This is the first part of our first finding (Sec.~\ref{sec:intro}): the optimization needs an accurate model of the target noise. The same holds between circuit-level noise models: when only the CZ gate preserves the bias, a deformation optimized for bias-preserving gates gives less gain than one re-optimized for that noise (Appendix~\ref{app:non-bp}). From here on, we therefore optimize at the circuit level, and we give the remaining code-capacity results in the appendices.

\subsection{Approach comparison under circuit-level noise}

\label{sec:cl-result}

\begin{figure}[!htb]
    \centering
    \includegraphics[width=1.0\linewidth]{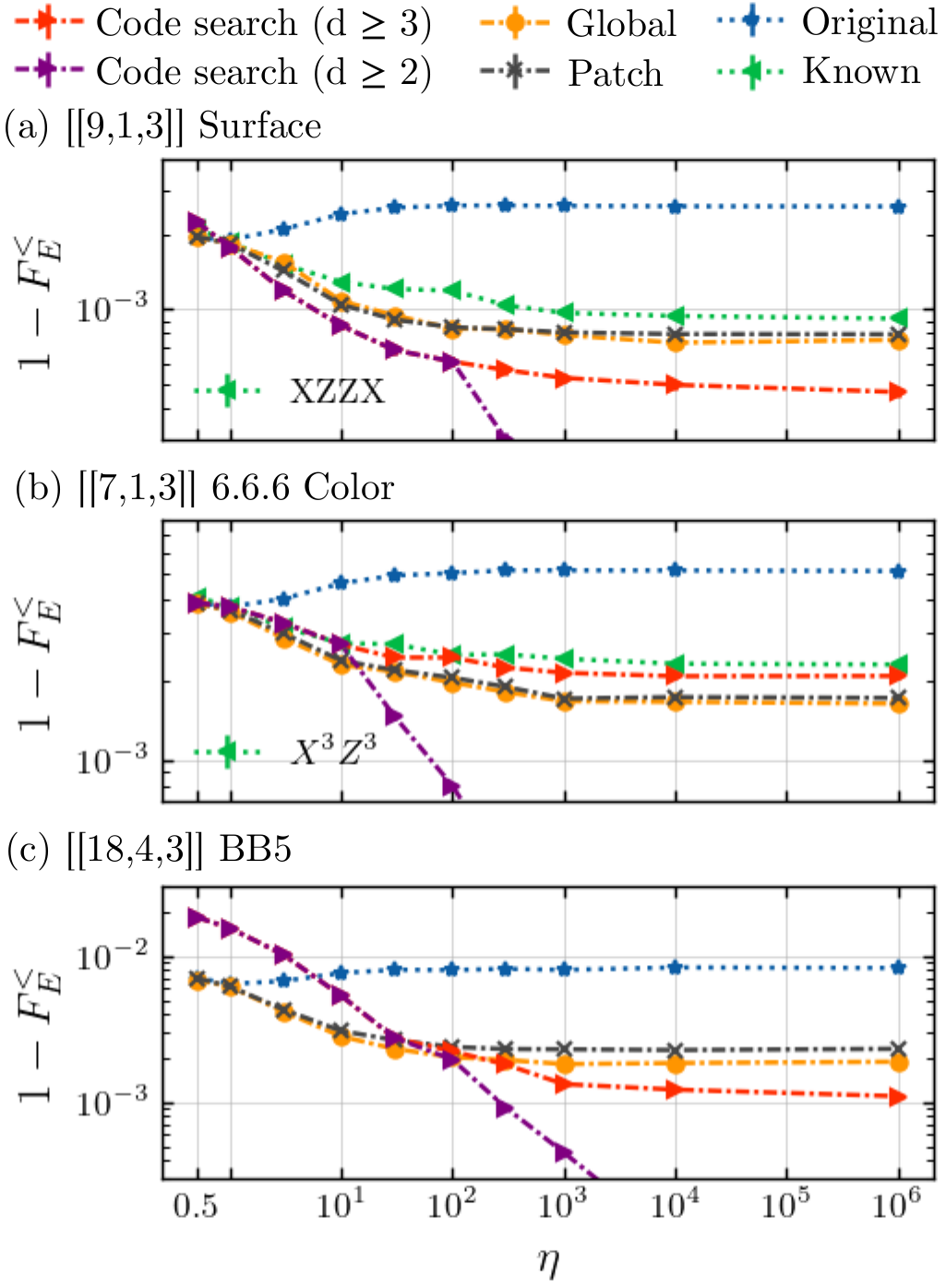}
\caption{Circuit-level performance of the $d=3$ (a) surface, (b) 6.6.6 color, and (c) BB5 codes under $Z$-biased noise with $p_{\mathrm{err}} = 0.001$. All deformations and searched codes are optimized at the circuit level.  Direct code search uses the two-stage approach of Sec.~\ref{sec:code-search}, with the code distance constrained to $d \geq 3$ or $d \geq 2$. The $d \geq 2$ curves continue below the plotted range at high bias. Error bars show one standard error (Eq.~\eqref{eq:stderr}).  }
\label{fig:cl-result}
\end{figure}

The previous subsection showed that deformations should be optimized at the circuit level. Here, we compare all approaches in this setting, including direct code search and known deformed codes.

\textit{Setup.} We use the same noise model, decoder, and number of shots as in Sec.~\ref{sec:cc-to-cl}. For direct code search, we use the two-stage approach of Sec.~\ref{sec:code-search}: we search over CSS codes with the same $n$ and $k$ as the original code, then apply global deformation to the best one. We build the syndrome extraction circuit of each candidate with the SMT method of the \texttt{Auto-Stabilizer-Check} library~\cite{zhang_optimal_2026}, which gives a circuit of minimum depth. All codes in the same panel use three rounds of syndrome extraction. We run direct code search with two distance constraints. The first requires the distance of the original code, $d \geq 3$. We impose it by adding a penalty to the cost for codes with a smaller distance. The second allows $d \geq 2$, so that the search can give up distance against one type of error to gain it against the other. Since every code with $d \geq 3$ also has $d \geq 2$, the second search includes the codes of the first.

Note that we do not constrain the structure of the codes found by direct code search. Unlike the surface, color, and BB5 codes, they need not have local checks, a planar layout, or a translation symmetry, and their stabilizers can have higher weight. Such requirements can be added to the cost in the same way as the distance constraint, for example by bounding the stabilizer weight, as we do for code-capacity search in Appendix~\ref{app:code-search-constraint}, or the number of checks on each qubit, or by fixing the qubit connectivity. We leave this to future work.

We do, however, fix the number $n_Z$ of $Z$-type stabilizers in each run. A CSS code with $n-k$ stabilizers can split them between the $X$ and $Z$ types in different ways, so we run the search for several values of $n_Z$: $n_Z = 1,\dots,(n-k)/2$ for the surface and color codes, and $n_Z = 4,\dots,7$ for the BB5 code. We keep $n_Z \leq (n-k)/2$ because $X$-type stabilizers detect $Z$ errors, so under $Z$-biased noise more $X$-type stabilizers can give more protection against the dominant errors. BB5 starts at $n_Z = 4$ to reduce the computational cost.

\textit{Results.} Figure~\ref{fig:cl-result} shows the results. As under code-capacity noise (Sec.~\ref{sec:cc-result}), global and patch deformation perform almost the same for the surface and color codes, and the patch is slightly worse for the BB5 code. At strong bias, global deformation lowers $1 - F_E^<$ by about $3$--$4.5\times$ relative to the original codes, and patch deformation by about $3$--$3.7\times$. For the surface code, both also beat the XZZX code, and direct code search with $d \geq 3$ lowers $1 - F_E^<$ by a further factor of about $1.5$. So for this small instance, searching beyond Clifford deformation finds a better code with the same distance.

For the color code, direct code search with $d \geq 3$ does not beat global deformation. The color code uses the superdense syndrome extraction circuit~\cite{gidney_new_2023}, which was designed for this code, while direct code search uses a general circuit construction. To separate the effect of the code from that of the circuit, we also build \texttt{Auto-Stabilizer-Check} circuits for the original codes and deform them in the same way (Appendix~\ref{app:circuit-control}). With these circuits, the original codes perform much worse than with their specialized circuits, and direct code search beats the deformed codes for all three codes.

For the BB5 code, direct code search with $d\geq3$ behaves differently at low and high bias. At $\eta=0.5$, it is about $3\times$ worse than the original code. It then improves quickly, matches global deformation between $\eta=100$ and $\eta=300$, and passes it at higher bias. At $\eta\geq10^3$, it lowers $1 - F_E^<$ by about $6$--$8\times$ relative to the original code, compared with about $4.4\times$ for global deformation. Appendix~\ref{app:circuit-control} separates the effect of the code from that of the circuit. The loss at low bias comes from the circuit: when both codes use \texttt{Auto-Stabilizer-Check} circuits, the searched code is slightly better than the BB5 code even at $\eta = 0.5$. The gain at high bias comes from the code, since the searched code wins even though its circuit is worse.

Allowing $d \geq 2$ shows a clear trade-off. At low bias, the best codes still have $d \geq 3$, so the two searches give the same results. Above about $\eta \approx 100$ for the surface and BB5 codes and $\eta \approx 10$ for the color code, the search switches to codes with $d = 2$, which reach the lowest failure rates of all codes at high bias. At $\eta = 10^3$, the $d \geq 2$ BB5 code lowers $1 - F_E^<$ by about $18\times$ relative to the original code, compared with about $6\times$ for the $d \geq 3$ code. The $d \geq 2$ codes have $d_X = 2$ but $d_Z = 4$ for the surface code, $d_X = 2$ but $d_Z = 3$ for the color code, and $d_X = 2$ but up to $d_Z = 5$ for the BB5 code. Here, $d_X$ ($d_Z$) is the smallest number of $X$ ($Z$) errors that cause an undetected logical error in the discovered CSS code, before the deformation stage.

Under strong $Z$ bias, logical failures need many $Z$ errors or a few rare $X$ and $Y$ errors, so a larger $d_Z$ matters more than a smaller $d_X$. The CSS stage of the search therefore already favors codes with a large $d_Z$, before any deformation is applied. This is the same idea behind rectangular and anisotropic surface codes under biased noise~\cite{tuckett_tailoring_2019, tiurev_correcting_2023, benito_optimizing_2026}. Here, direct code search finds it on its own, at a fixed number of qubits.  Complete outputs, including the stabilizer descriptions of the searched codes, are available in our code repository~\cite{github}.

\textit{Takeaway.} At the circuit level, global and patch deformation give similar gains, about $3$--$4.5\times$ for the smallest codes at strong bias, and beat the known deformed codes. Direct code search can do better, but it is the most expensive approach, and its gain depends on the syndrome extraction circuit available for each code it finds. A deformed code keeps the layout and the specialized circuit of the original code, while a new code needs a new circuit. By relaxing the distance, direct code search also finds codes that give up protection against rare errors for stronger protection against common ones, which pays off at high bias. These results support the second finding stated in the introduction: more costly approaches can give larger gains, but the cheapest one, patch deformation, already gives most of the gain of global deformation.

Global deformation and direct code search, however, scale poorly with code size. Next, we ask how patch deformation performs at larger distances, where it is the only approach that remains practical.

\subsection{Patch deformation scalability to larger codes}

\label{sec:cl-scalability}

\begin{figure}[!htb]
    \centering
    \includegraphics[width=1.0\linewidth]{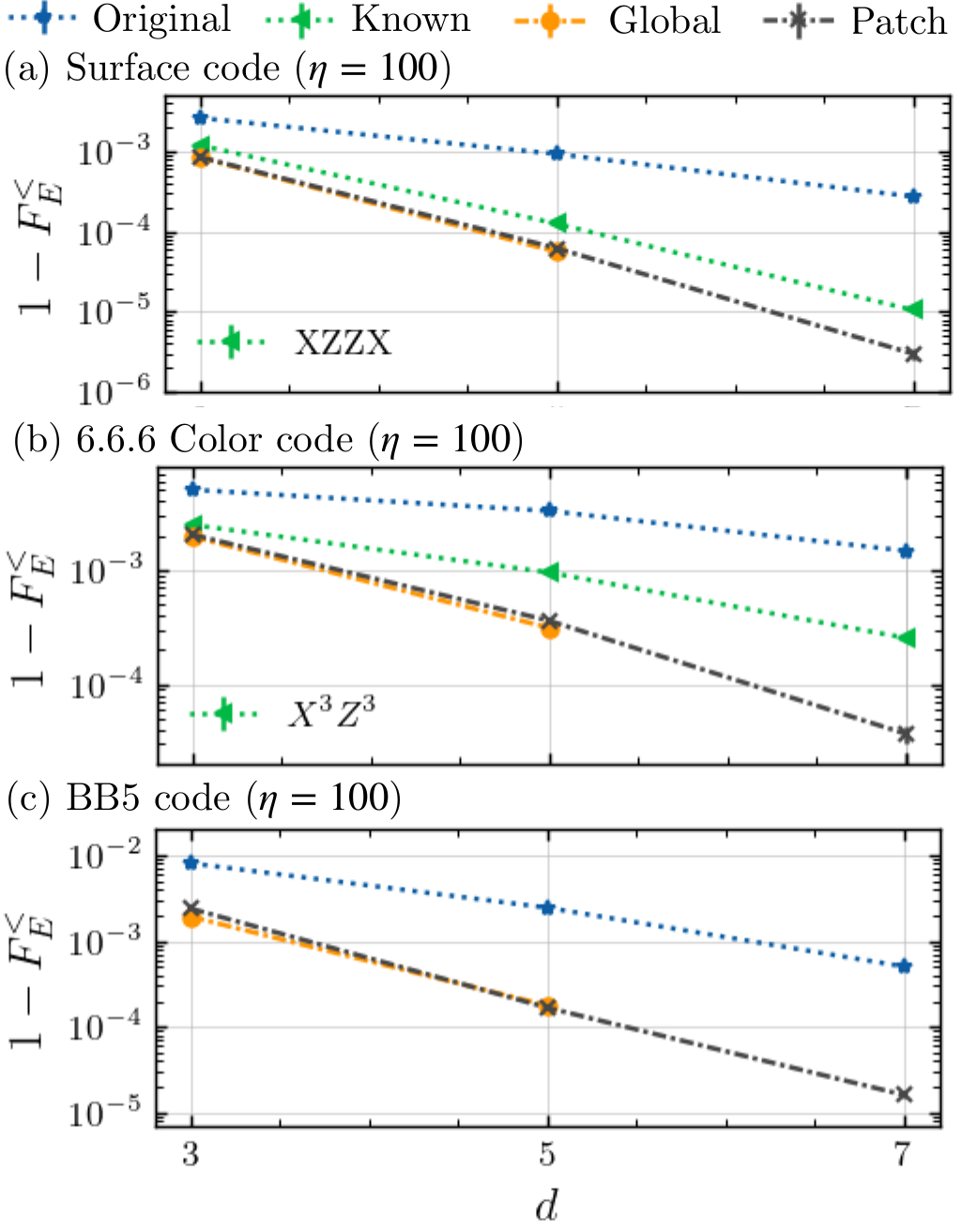}
    \caption{Scaling of circuit-level performance with code distance for the (a) surface, (b) 6.6.6 color, and (c) BB5 codes at $\eta = 10^2$ and $p_{\mathrm{err}} = 0.001$. Each memory experiment runs $d$ rounds.  Patch deformation is re-optimized at each distance. Global deformation is shown up to $d = 5$. Error bars show one standard error. Results for code-capacity noise are shown in Appendix~\ref{app:cc-scalability}.}
\label{fig:cl-scalability}
\end{figure}

Section~\ref{sec:cl-result} compared the approaches at $d=3$. Global deformation and direct code search, however, scale poorly, because their search spaces grow at least exponentially with $n$. Here, we ask whether patch deformation, whose search space does not grow with $n$, keeps its advantage as the code distance grows. We use circuit-level noise. Appendix~\ref{app:cc-scalability} gives the results for code-capacity noise.

\textit{Setup.} We fix $\eta = 10^2$, a bias at which all approaches give a clear gain at $d=3$ (Fig.~\ref{fig:cl-result}), and use $d = 3$, $5$, and $7$. For the BB5 code, these distances correspond to the $[[18,4,3]]$, $[[30,4,5]]$, and
$[[48,4,7]]$ codes (Table~\ref{tab:bb5-code}). Each memory experiment runs $d$ rounds of syndrome extraction. We use $10^6$, $5\times10^6$, and $10^7$ shots for $d = 3$, $5$, and $7$, respectively. Noise model, decoder, and $p_{\mathrm{err}} = 0.001$ are as in Sec.~\ref{sec:cc-to-cl}. As known deformed codes, we show the XZZX surface code and the $X^3Z^3$ color code. Note that the syndrome extraction circuit of the $[[48,4,7]]$ code generated by the \texttt{Macro-scheduler} library~\cite{tan_syndrome_2026} has circuit-level distance $6$, one less than the actual code distance.

We optimize the patch again at each distance by exhaustive search over its $3^4 = 81$ choices for the surface and color codes and $3^6 = 729$ choices for the BB5 code. The number of choices does not depend on $d$. Only the cost of evaluating each choice grows. Whether a patch found at one distance can be reused at another is studied in Sec.~\ref{sec:cl-robustness}. We run global deformation only up to $d = 5$. At $d = 7$, the surface code alone
has $3^{49} \approx 2\times10^{23}$ possible deformations, each candidate needs $10^7$ shots, and the search did not fit within our computational budget.

\textit{Results.} Figure~\ref{fig:cl-scalability} shows $1 - F_E^<$ as a function of $d$. For all three codes, the patch improves faster with distance than the original and the known deformed codes, so its advantage grows with $d$. For the surface code, the patch is about $1.4\times$ better than the XZZX code at $d = 3$ and about $4\times$ better at $d = 7$. It is about $90\times$ better than the original code at $d = 7$.  For the color code, the gap to the $X^3Z^3$ code grows from about $1.2\times$ to $7\times$, and the patch is about $40\times$ better than the original code at $d = 7$.  For the BB5 code, the patch is about $30\times$ better than the original code at $d = 7$. Across all codes where global deformation is available, the patch stays close to it. 

The best deformation also changes with distance. At $d=3$, the best patches use only \tikz\draw[black, fill=white] (0,0) circle (0.12cm);  $I$ and \tikz\draw[black, fill=red] (0,0) circle (0.12cm); $H_{XZ}$ for all three codes. At larger distances, \tikz\draw[black, fill=blue] (0,0) circle (0.12cm);  $H_{YZ}$ appears in the surface and color code patches, but not in the BB5 patch. The complete discovered patch deformations for all three code families are listed in Appendix~\ref{app:cc-cl-patches}. 

\textit{Takeaway.} Patch deformation scales to larger codes. Its search space stays small, so we can re-optimize it at each distance, and it stays close to global deformation wherever both can be run. Its advantage over the original and known deformed codes grows with distance, reaching about $90\times$, $40\times$, and $30\times$ over the original surface, color, and BB5 codes at $d = 7$. This supports the second finding stated in the introduction: the cheapest approach already gives a large gain.

We re-optimized the patch at each distance. Next, we ask whether this is necessary, or whether a patch found at one distance or bias can be reused at another.

\subsection{Patch deformation robustness}
\label{sec:cl-robustness}

\begin{figure}[!htb]
    \centering
    \includegraphics[width=1.0\linewidth]{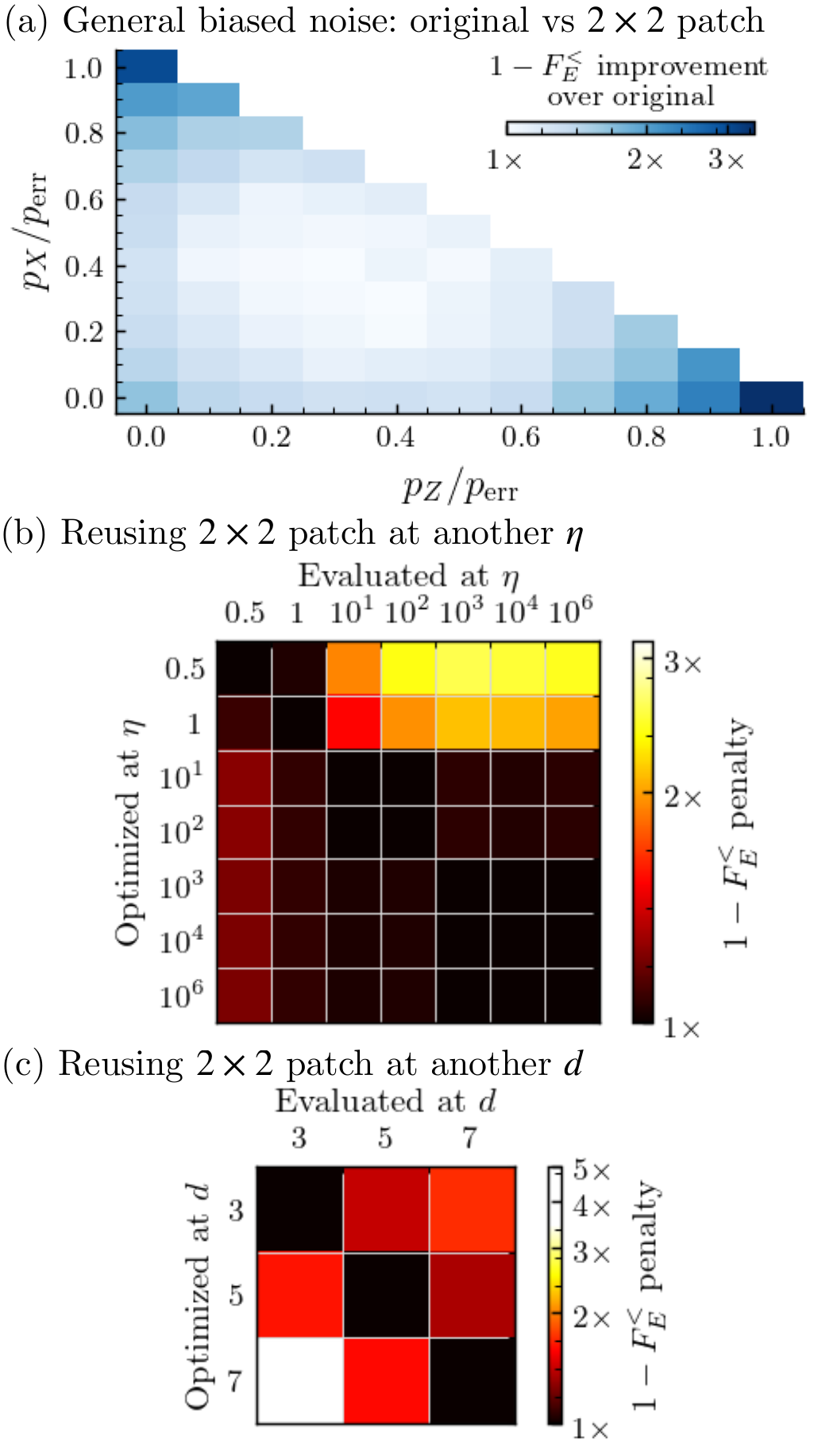}
    \caption{Robustness of $2\times2$ patch deformation for the rotated surface code at the circuit level, with $p_{\mathrm{err}} = 0.001$. (a) Improvement over the original code, $(1-F_E^<)_{\mathrm{orig}}/(1-F_E^<)_{\mathrm{patch}}$, under general biased noise with $p_X + p_Y + p_Z = p_{\mathrm{err}}$, for $d = 3$. The patch is re-optimized at each point. (b), (c) Penalty for reusing a patch optimized at one bias $\eta$ or distance $d$ (rows) when evaluating it at another (columns), $(1-F_E^<)^{s\to t}/(1-F_E^<)^{t\to t}$, where $s\to t$ denotes a patch optimized at $s$ and evaluated at $t$. A value of $1$ means the reused patch performs as well as one re-optimized at $t$. (b) uses $d = 3$, and (c) uses $\eta = 10^2$. All color scales are logarithmic. Results for code-capacity noise are shown in Appendix~\ref{app:cc-robustness}.}
\label{fig:cl-robustness}
\end{figure}

So far, we have studied $Z$-biased noise with a known bias $\eta$ and re-optimized the patch for each setting. In practice, the bias may point in another direction, its strength may be known only approximately, and the code size may change. Here, we ask whether patch deformation still helps when the bias points in another direction, and how much is lost when a patch is reused at another bias strength or code size. We use the rotated surface code with the $2\times2$ patch at the circuit level, with $p_{\mathrm{err}} = 0.001$. Appendix~\ref{app:cc-robustness} gives the results for code-capacity noise.

\textit{Bias direction.} We first replace $Z$-biased noise with general biased noise. We vary $p_X/p_{\mathrm{err}}$ and $p_Z/p_{\mathrm{err}}$ from $0$ to $1$ in steps of $0.1$, with $p_Y = p_{\mathrm{err}} - p_X - p_Z$, and re-optimize the patch at each point for $d = 3$. Since $p_X \neq p_Y$ in general, we now search over all six single-qubit Cliffords, giving $6^4 = 1296$ choices per patch. 

Figure~\ref{fig:cl-robustness}(a) shows the improvement over the original code. The re-optimized patch never does worse than the original code, and its gain grows as the noise moves away from depolarizing noise near the center of the triangle. The gain is largest for pure $X$ and pure $Z$ noise, at about $3\times$. These two corners behave alike, as expected from the symmetry between $X$ and $Z$ in the surface code. For pure $Y$ noise, the gain is smaller, because the original surface code already handles $Y$-biased noise well: a $Y$ error flips both types of checks~\cite{tuckett_ultrahigh_2018}.

\textit{Bias strength.} Next, we return to $Z$-biased noise and ask what happens when the patch is optimized for the wrong $\eta$. We take the patch optimized at one $\eta$ and evaluate it at another, again for $d = 3$. Figure~\ref{fig:cl-robustness}(b) shows the penalty, i.e., the ratio between the failure rate of the reused patch and that of a patch re-optimized at the target $\eta$. Patches optimized for $\eta \geq 10$ stay within about $1.3\times$ of the best patch at every $\eta$, with the largest loss at $\eta = 0.5$. Patches optimized for $\eta \leq 1$ do not exploit the bias and lose up to about $3\times$ when the bias is strong. So overestimating the bias costs little, while underestimating it is costly, and when $\eta$ is uncertain it is safer to optimize for a high bias.

\textit{Distance.} Finally, we fix $\eta = 10^2$ and ask whether a patch found at one distance can be reused at another. Figure~\ref{fig:cl-robustness}(c) shows that the penalty is not negligible. A patch optimized at $d = 3$ loses about $1.5\times$ at $d = 5$ and $2\times$ at $d = 7$, and a patch optimized at $d = 7$ loses about $5\times$ at $d = 3$. 
This differs from the code-capacity setting, where the best patch is the same at all distances (see Appendix~\ref{app:cc-robustness}). So at the circuit level, the best patch depends on the code size, possibly because the effect of the boundaries and of the syndrome extraction circuit changes with $d$. Re-optimizing the patch remains affordable, however, since its search space does not grow with $d$.

\textit{Takeaway.} When re-optimized, patch deformation does at least as well as the original code for every bias direction we tested, and it gains the most when one Pauli error dominates. The strength of a $Z$ bias need not be known exactly, but underestimating it is costly: a patch optimized for strong bias stays within about $1.3\times$ of the best patch at every $\eta$, while one optimized near depolarizing noise loses up to $3\times$ at strong bias. The code size also matters. A patch found at one distance can lose up to $5\times$ at another, so it should be re-optimized for each size, which remains affordable. These results support the first finding stated in the introduction: the optimization needs an accurate model of the target noise.

So far, every qubit has had the same noise. Next, we let the noise vary from qubit to qubit, using calibration data from a real device.

\subsection{Non-identical noise from device calibration}
\label{sec:non-identical-noise}

\begin{figure}[!hbt]
    \centering
    \includegraphics[width=1.0\linewidth]{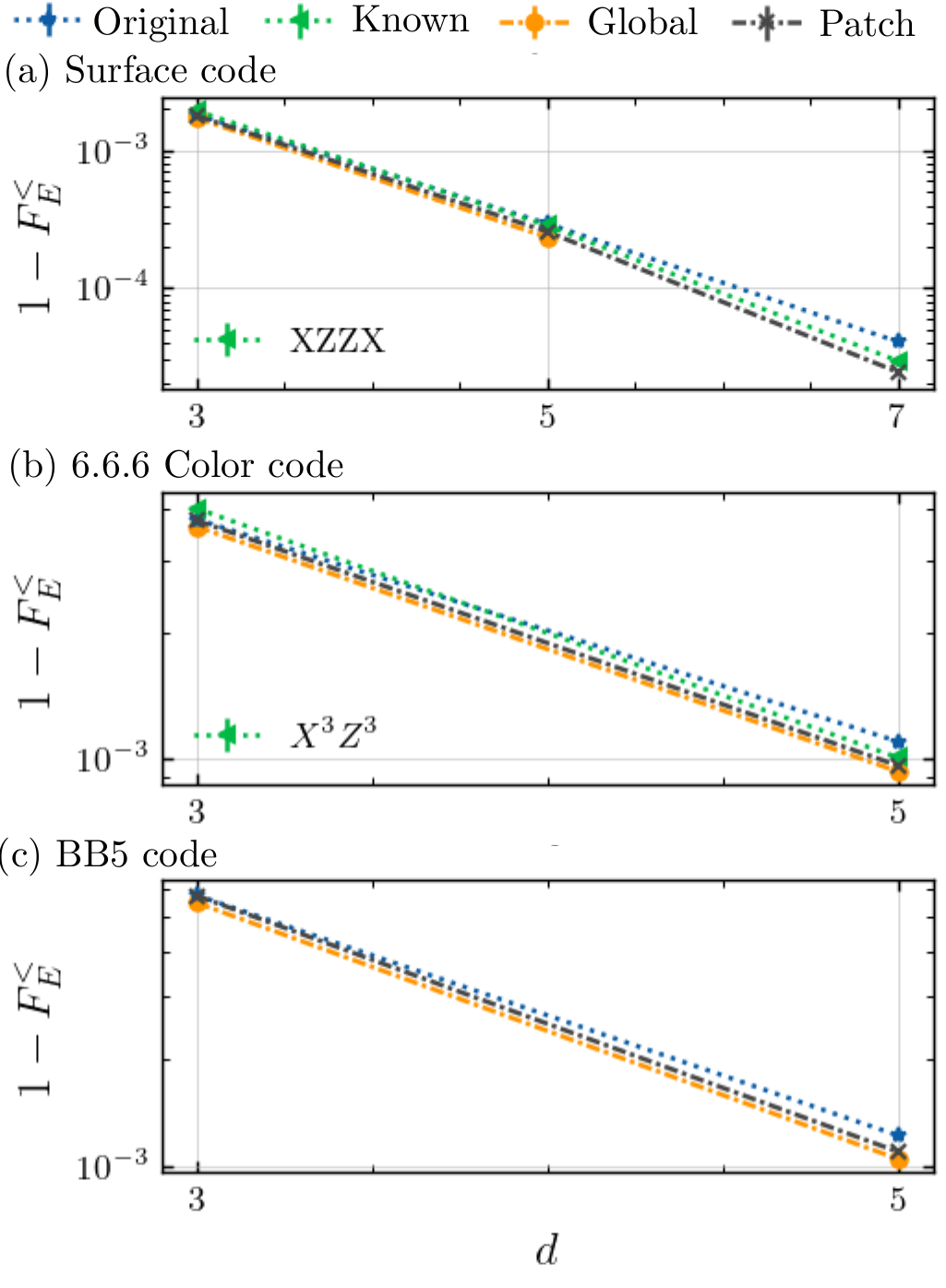}
    \caption{Circuit-level performance under non-identical noise derived from Willow~\cite{acharya_quantum_2024} calibration data, for the (a) surface, (b) 6.6.6 color, and (c) BB5 codes, with $p_{\mathrm{err}} = 0.001$. Each qubit has its own bias, with a median of $\eta \approx 0.9$. Figure~\ref{fig:willow-layout} shows the placement of each code and the bias of each qubit. Each memory experiment runs $d$ rounds. Error bars show one standard error. Results for code-capacity noise are shown in Appendix~\ref{app:cc-ni}.}
\label{fig:results-non-identical}
\end{figure}

On real devices, the bias varies from qubit to qubit. Here, we ask what deformation gives under such non-identical noise, using calibration data from Google's Willow processor~\cite{acharya_quantum_2024}.

\textit{Setup.} We use the Willow calibration snapshot released with Ref.~\cite{yun_computationally_2026}, which gives the $T_1$ and $T_2$ times of each qubit. Following Ref.~\cite{yun_computationally_2026}, we convert these times into a per-qubit Pauli bias, i.e., the relative probabilities of $X$, $Y$, and $Z$ errors, with the Pauli twirling approximation of amplitude damping and dephasing~\cite{ghosh_surface_2012} (Appendix~\ref{app:willow}). We place each code on a fixed region of the device, and each data and ancilla qubit takes the bias of its site. The placement only assigns noise to qubits. We do not model the connectivity of the device. We use the same syndrome extraction circuits as before and assume that a two-qubit gate can act on any pair of qubits, not only on neighbors. Similarly, we do not compile the circuits into the native gates of the device or model its actual gate errors.  The bias comes from idle decoherence, but we apply it after every gate. So this experiment tests the effect of spatially varying bias. It is not a prediction of performance on Willow.

As before, we keep the total error probability $p_{\mathrm{err}} = 0.001$ the same on every qubit, so only the bias varies. Appendix~\ref{app:willow} describes the construction, and Fig.~\ref{fig:willow-layout} shows the placements and the bias of each qubit. In our convention, the median bias across the device is $\eta \approx 0.9$, with a range of about $0.1$ to $8$. So most qubits are only mildly phase-biased, and some are bit-biased. Since $p_X = p_Y$ on every qubit, we again restrict each $D_i$ to $\{I, H_{XZ}, H_{YZ}\}$. We use $d = 3$, $5$, and $7$ for the surface code and $d = 3$ and $5$ for the color and BB5 codes, whose $d = 7$ layouts do not fit on the device. We use the number of shots of Sec.~\ref{sec:cl-scalability}. Each memory experiment runs $d$ rounds. The patch and global deformations are optimized for the full non-identical noise map.

\textit{Results.} Figure~\ref{fig:results-non-identical} shows $1 - F_E^<$ as a function of $d$. Although most qubits are close to depolarizing noise, deformation improves on the original code, and as in Sec.~\ref{sec:cl-scalability}, the gain grows with distance. For the surface code, the patch lowers $1 - F_E^<$ by about $1.75\times$ relative to the original code at $d = 7$, and by about $1.25\times$ relative to the XZZX code. For the color and BB5 codes, global deformation lowers $1 - F_E^<$ by about $1.2\times$ at $d = 5$, with the patch close behind. At $d = 3$, all deformations perform close to the original code. 

These gains come from a small bias that also changes from qubit to qubit. With a median of $\eta \approx 0.9$, most qubits are close to depolarizing noise, where deformation has little to exploit (Fig.~\ref{fig:cl-robustness}(a)).  Reference~\cite{yun_computationally_2026} reports average gains of $4$--$13\%$ over competing baselines on calibration-derived noise maps. Our gains at $d = 3$ are also modest, but they grow with distance and reach about $1.75\times$ at $d = 7$. Appendix~\ref{app:cc-ni} gives the results for code-capacity noise.

\textit{Takeaway.} Even on Willow-derived noise, where most qubits are only mildly biased, optimizing the deformation for the measured noise map lowers $1 - F_E^<$, and the gain grows with distance, reaching about $1.75\times$ for the $d = 7$ surface code. Patch optimization reaches this gain with only $81$ candidate deformations to check at each distance, and it stays close to global deformation wherever both can be run, even though the bias varies in strength and direction across the qubits. So an accurate noise model pays off even when the bias is mild, and the cheapest approach still gives a clear gain, as stated in both findings in the introduction.

Next, we turn to a different departure from IID noise: errors that are correlated between qubits.

\subsection{Spatially correlated noise model}
\label{sec:correlated-noise}

\begin{figure}[!hbt]
    \centering
    \includegraphics[width=1.0\linewidth]{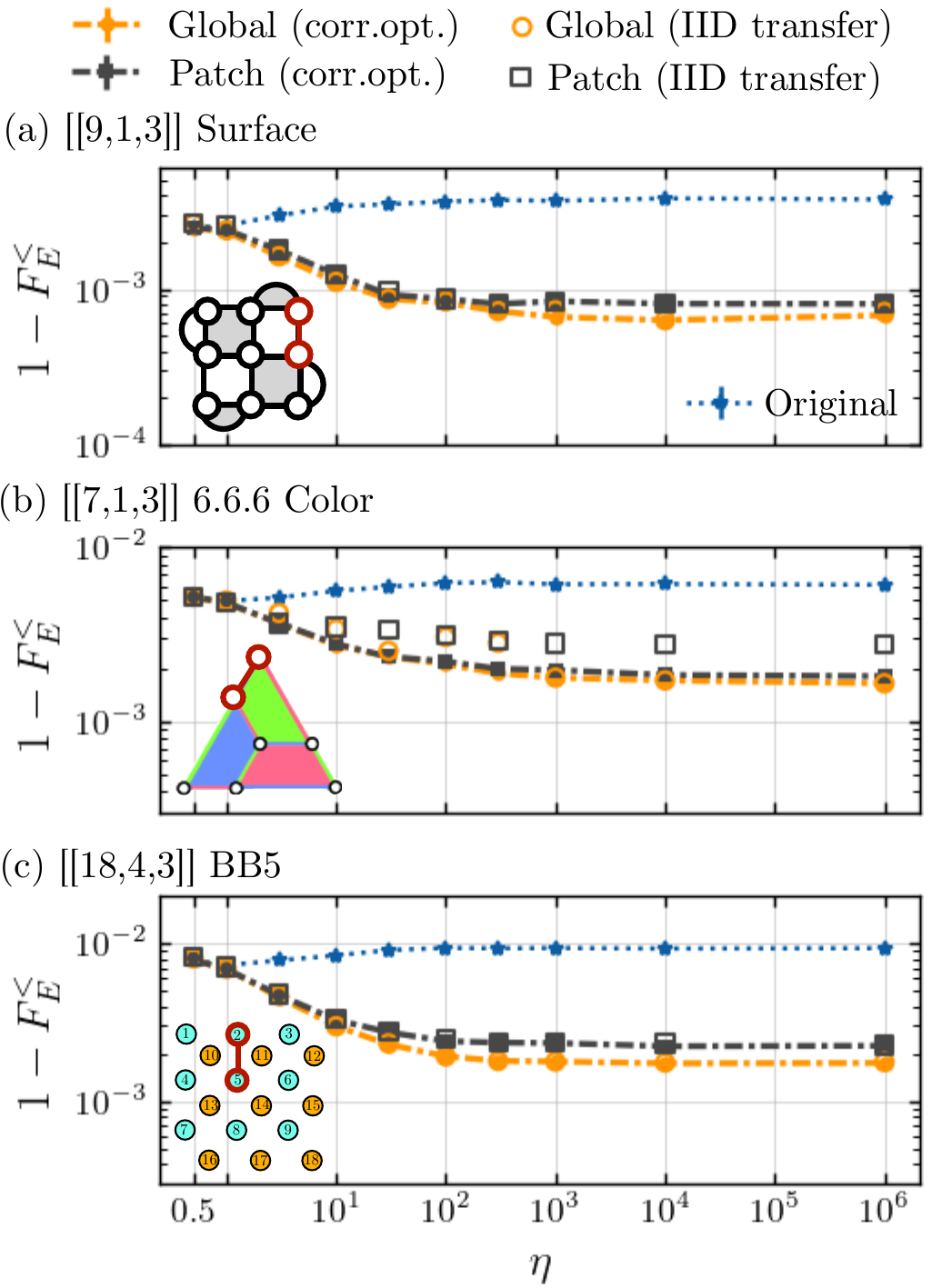}
    \caption{Circuit-level performance under spatially correlated noise for the $d=3$ (a) surface, (b) 6.6.6 color, and (c) BB5 codes, with $p_{\mathrm{err}} = 0.001$. In addition to the IID biased noise, a correlated two-qubit channel with $p_{2\mathrm{q}} = p_{\mathrm{err}}$ and $\eta_{2\mathrm{q}} = \eta/2$ acts on the data-qubit pair shown in red before each round. Lines with filled markers show deformations optimized for the correlated noise (corr.~opt.). Hollow markers show deformations optimized for IID noise and evaluated under correlated noise (IID transfer). Error bars show one standard error. Results for code-capacity noise are shown in Appendix~\ref{app:cc-correlated}.}
\label{fig:results-corr}
\end{figure}

Real devices also show errors that act on several qubits at once~\cite{harper_efficient_2020,mcewen_resolving_2022}, and such errors can degrade QEC~\cite{wang_effect_2025,wang_threshold_2026,pantaleoni_when_2026}. Here, we add a spatially correlated error to the IID noise and ask two questions. Does Clifford deformation still help? And does the optimization need to know about the correlation? We keep this test small: one correlated pair of data qubits in the $d = 3$ codes. We use circuit-level noise and give the code-capacity results in Appendix~\ref{app:cc-correlated}.

\textit{Setup.} On top of the IID biased noise of
Sec.~\ref{sec:cc-to-cl}, we add the correlated two-qubit channel of Eq.~\eqref{eq:noise-correlated}, with the $Z$-biased probabilities of Eq.~\eqref{eq:biased-2q}, on one pair of data qubits, shown in red in Fig.~\ref{fig:results-corr}. The channel acts before every round of syndrome extraction, with $p_{2\mathrm{q}} = p_{\mathrm{err}} = 0.001$ per round. We set $\eta_{2\mathrm{q}} = \eta/2$. This choice keeps the ratio between favored and unfavored outcomes the same as in the single-qubit channel, since $p_Z/p_X = 2\eta$ and $p_{ZZ}/p_{XX} = 4\eta_{2\mathrm{q}}$. For all of the codes, the pair lies on the logical $Z_L$ support. We study the effect of this location in Sec.~\ref{sec:corr-location}. We use $d=3$ codes and $10^6$ shots. Each memory experiment runs for $d$ rounds.

We compare two deformations for each code. The first is optimized directly under the correlated noise. The second is the deformation optimized under IID noise in Sec.~\ref{sec:cl-result}, evaluated under the correlated noise. In both cases, the detector error model, and hence the decoder, includes the correlated channel. So the two differ only in the deformation. 

We also ran direct code search with $d \geq 3$ under the correlated noise for the surface and color codes. It ranks as under IID noise (Sec.~\ref{sec:cl-result}). For the surface code, it lowers $1 - F_E^<$ by a further factor of about $1.4$ relative to global deformation at strong bias. For the color code, it stays about $1.3\times$ behind global deformation, since it cannot use the specialized circuit of the color code. We therefore leave it out of Fig.~\ref{fig:results-corr}. Complete outputs are available in our code repository~\cite{github}.

\textit{Results.} Figure~\ref{fig:results-corr} shows the results. The correlated pair raises $1 - F_E^<$  of all codes, but deformation still helps. At strong bias, the optimized deformations lower $1 - F_E^<$ by about $4$--$5\times$ relative to the original surface and BB5 codes, and by about $3.5\times$ relative to the original color code.

For the surface and BB5 codes, the deformation optimized for IID noise performs as well as the one optimized for the correlated noise. The hollow markers lie on the lines for all $\eta$. So for these codes, the correlated pair does not change the best deformation.

The color code is the exception. The IID-optimized patch is about $1.4$--$1.6\times$ worse than the correlation-optimized one for $\eta \geq 30$. The IID-optimized global deformation is also worse at several values of $\eta$ between $3$ and $300$, but it matches the correlation-optimized one at higher bias. Appendix~\ref{app:cc-correlated} finds a similar effect under code-capacity noise and traces it to ties: several patches perform equally well under IID noise, and the correlated pair breaks the tie. We expect the same cause here.

\textit{Takeaway.} In this small test, deformation remains useful under spatially correlated noise. For the surface and BB5 codes, the deformation optimized for IID noise is already close to the best one for the correlated noise, so the correlation can be left out of the search. For the color code, including even a single correlated pair in the optimization lowers $1 - F_E^<$ by up to about $1.6\times$. This supports the first finding stated in Sec.~\ref{sec:intro}: the optimization benefits from an accurate model of the target noise.

Next, we ask how the location of the correlated pair affects these results.

\subsection{Effect of spatial correlation location}
\label{sec:corr-location}

\begin{figure}[!hbt]
    \centering
    \includegraphics[width=1.0\linewidth]{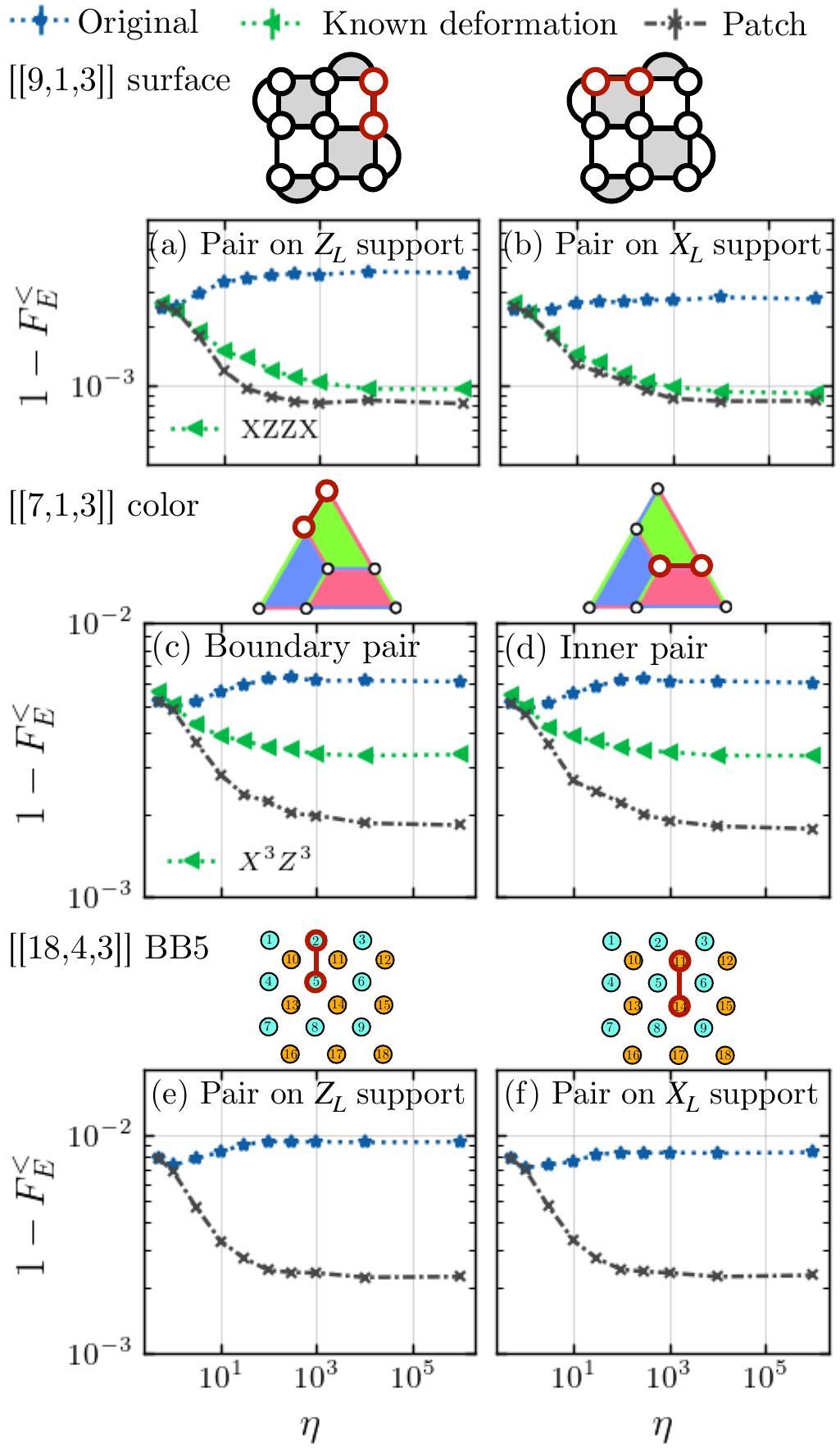}
    \caption{Effect of the location of the correlated pair for the $d=3$ (a, b) surface, (c, d) 6.6.6 color, and (e, f) BB5 codes, with $p_{\mathrm{err}} = p_{2\mathrm{q}} = 0.001$ and $\eta_{2\mathrm{q}} = \eta/2$. The red qubits in the diagrams mark the correlated pair. A pair is on the $Z_L$ ($X_L$) support if both qubits lie in the support of a minimum-weight logical $Z$ ($X$) operator. For the color code, every pair lies on the support of both, so we compare a boundary pair with an inner pair. The patch is optimized for each location. Error bars show one standard error.}
\label{fig:results-corr-location}
\end{figure}

In Sec.~\ref{sec:correlated-noise}, the correlated pair had a fixed location. Under code-capacity noise, the effect of a correlated pair can depend strongly on its location, with different magnitudes across codes~\cite{pantaleoni_when_2026}. Here, we ask whether the location matters at the circuit level, relative to the logical operators of the code.

\textit{Setup.} We use the same correlated noise as in
Sec.~\ref{sec:correlated-noise}, with $p_{2\mathrm{q}} = p_{\mathrm{err}} = 0.001$, $\eta_{2\mathrm{q}} = \eta/2$, the $d=3$ codes, and $10^6$ shots. We place the pair at two locations for each code (Fig.~\ref{fig:results-corr-location}). We say a pair is on the $Z_L$ ($X_L$) support if both qubits lie in the support of a minimum-weight logical $Z$ ($X$) operator, i.e., the qubits on which that operator acts nontrivially. For the surface and BB5 codes, we compare a pair on the $Z_L$ support with a pair on the $X_L$ support. The 6.6.6 color code is self-dual, so its $X_L$ and $Z_L$ operators have the same supports. For this code, we instead compare a pair on the boundary with the inner pair. For each location, we optimize the patch under the correlated noise.

\textit{Results.} For the original surface code, the location matters. A pair on the $Z_L$ support gives a higher failure rate than a pair on the $X_L$ support, by about $30\%$ at high bias.  Under $Z$-biased noise, the pair mostly suffers $ZZ$ errors. On the $Z_L$ support, such an error covers two of the three qubits of a minimum-weight
logical $Z$, so a single further $Z$ error completes it. On the $X_L$ support, the two qubits belong to different minimum-weight $Z_L$ operators, so this shortcut does not exist. For the deformed codes, the location barely matters. The XZZX code and the patch perform about the same at both locations, and the patch stays slightly ahead of the XZZX code. This follows from a symmetry of the surface code. Rotating the lattice by $90^\circ$ maps the $Z_L$ support onto the $X_L$ support and swaps the $X$- and $Z$-type stabilizers, which is the same as applying $H_{XZ}$ to every qubit. Moving the pair from one support to the other is therefore equivalent, up to local Cliffords, to changing the deformation. An optimized deformation can absorb this change, whereas the original code cannot. Under code-capacity noise, this equivalence is exact. At the circuit level, the ancillas and the syndrome extraction circuit do not transform in the same way, but the remaining difference in Fig.~\ref{fig:results-corr-location}(a, b) is small.

For the color code, the two locations give the same results for all codes. This is expected. The $[[7,1,3]]$ color code has seven minimum-weight logical operators, each acting on three qubits, and every pair of qubits lies in the support of exactly one of them. So every pair, on the boundary or in the bulk, is on the $Z_L$ and $X_L$ supports, and no location is special. For the BB5 code, the original code is slightly more sensitive to a pair on the $Z_L$ support, while the patch gives the same failure rate for both locations.

\textit{Takeaway.} In this small test, the location of a correlated pair relative to the logical operators matters for the original surface and BB5 codes, by up to about $30\%$. Deformation, whether known or optimized, largely removes this sensitivity, and for the surface code a lattice symmetry explains why. In the $[[7,1,3]]$ color code, every pair lies on a minimum-weight logical operator, and we see no dependence on location. Since we test only one pair in the $d = 3$ codes, we do not draw general conclusions about correlated noise. Reference~\cite{pantaleoni_when_2026} studies how the location of a correlated pair matters across many more codes under code-capacity noise.

\section{Conclusion}

We introduced a framework for optimizing QEC codes under biased Pauli noise with spatial non-uniformity and correlations, in both the code-capacity and circuit-level settings. It combines three approaches of increasing cost: patch Clifford deformation, global Clifford deformation, and direct code search. We tested this framework on the surface, 6.6.6 color, and BB5 codes. Our results support two findings.

First, the optimization needs an accurate model of the target noise. Code capacity treats syndrome measurements as perfect, so it cannot see the noise on the ancillas, which flip check outcomes and spread to the data qubits through the gates. Deformations optimized there therefore transfer poorly to the circuit level. The code size also matters: a patch optimized at one distance can lose up to $5\times$ at another. The strength of a $Z$ bias does not need to be known exactly. For the $d = 3$ surface code, a patch optimized for $\eta \geq 10$ stays close to the best patch at every bias, while one optimized for $\eta \leq 1$ loses up to $3\times$ at strong bias, so when the bias is uncertain, it is safer to overestimate it. With one correlated pair in the $d = 3$ codes, deformations optimized for IID noise are already close to optimal for the surface and BB5 codes, while including the correlation improves the color code by up to about $1.6\times$. Deformation also makes the codes less sensitive to where the correlated pair sits.

Second, the more costly approaches can give larger gains, but the cheapest one still gives a large gain. When it keeps the distance of the original code, direct code search finds the best codes for the $[[9,1,3]]$ surface code and, at high bias, for the $[[18,4,3]]$ BB5 code. When the distance may drop, it finds the best codes at high bias for all three codes, by trading a smaller $X$ distance for a larger $Z$ distance. But direct code search has the fastest-growing search space, and each searched code needs its own syndrome extraction circuit, whose quality decides how much of the gain remains. Global deformation keeps the original layout and circuit, and improves the performance by about $3$--$4.5\times$ at $d = 3$ and high bias. Patch deformation stays close to global deformation, while its search space does not grow with the code size. Its gain grows with distance and reaches about $90\times$, $40\times$, and $30\times$ for the surface, color, and BB5 codes at $d = 7$ and $\eta = 10^2$. Under the Willow-derived noise, where the median bias is only $\eta \approx 0.9$, the patch still improves the $d = 7$ surface code by about $1.75\times$, and the gain again grows with distance.

These findings suggest a simple procedure for a QEC experiment. First, characterize the noise of each qubit and gate as well as possible, including the separate $X$, $Y$, and $Z$ error rates, since a better noise model gives a better optimized code. Second, optimize the code at the circuit level, with the gates the device uses and at the code size that will be run. If the strength of the bias is uncertain, optimize for a strong bias toward the dominant error. Third, run at least a patch optimization. No device is exactly unbiased, and the number of patch candidates does not grow with the code size. It keeps the qubit layout and the schedule of the syndrome extraction circuit. Only the single-qubit gates at the start and end of the experiment and the type of each controlled-Pauli gate change. This step can therefore lower the logical error rate of an experiment at little cost.

Our study has limitations. Most results assume that every gate preserves the bias, which is optimistic for many platforms. We tested other gates and idle noise only for the surface code, where the gain is smaller, but still grows with distance (Appendix~\ref{app:non-bp}). Our study does not currently model connectivity, compilation to native gates, idle errors within a round, or leakage. Our test of spatial correlations is also small, with one correlated pair in $d = 3$ codes. In the Willow test, only the bias varies between qubits, and we keep the total error rate the same on every qubit. Furthermore, our circuit-level direct code search is a two-stage heuristic. It first finds a CSS code and then deforms it, so it misses codes that are not equivalent to a CSS code. It also ranks the CSS codes before they are deformed, so it can discard a code that would be best after deformation. Finally, we used a single repeating patch, which cannot follow a bias that varies across the device. This is a limit of the single-patch parametrization, not of the framework (Sec.~\ref{sec:clifford-deformation}).

Several extensions follow. First, the optimization could run directly on the device instead of a simulator, since the framework only needs an estimate of the logical performance. The search would then account for correlations and non-identical noise without a model of them, which Sec.~\ref{sec:correlated-noise} shows can matter, and the patch keeps the number of candidates small. Second, the noise model can include temporal and spatiotemporal correlations~\cite{kam_spatiotemporal_2026}, and a realistic gate-level noise model where each gate type has its own error channel from calibration data.  Finally, we used fixed syndrome-extraction circuits. These circuits could be optimized together with the code, for example with machine-learning methods for circuit scheduling~\cite{liu_alphasyndrome_2026, ye_reinforcement_2026}.

\begin{acknowledgments}
O.C. is supported by the Sydney Quantum Academy.
This project is funded through the Department of Defence Advanced Strategic Capabilities Accelerator (ASCA). This work was supported by Monash eResearch capabilities, including M3 and with the assistance of resources and services from the National Computational Infrastructure (NCI) allocation scheme. NCI is an NCRIS-enabled capability supported by the Australian Government.

\end{acknowledgments}

\section*{CODE AND DATA AVAILABILITY}
The code and data used in this paper are publicly available~\cite{github}.

\section*{AI USE STATEMENT}
Generative AI tools were used to assist with code development and language editing. All suggested code and text were reviewed, tested, and revised by the authors. The authors take full responsibility for the results, interpretations, and final manuscript.

\appendix

\section{Constructing and deforming syndrome-extraction circuits}
\label{app:syndrome-deforming-circuit}

\textit{Parent circuits.} Our memory circuits are standard~\cite{gidney_stim_2021}. Each one prepares the data qubits in the memory basis, runs $d$ rounds of syndrome extraction, and measures the data qubits. Detectors compare ancilla outcomes in consecutive rounds, and compare the last round with the final data readout. We do not design circuits ourselves. For each code, we take the noiseless circuit before deformation, which we call its parent circuit, from an existing source: the \texttt{Stim} library~\cite{gidney_stim_2021} for the rotated surface code, the superdense circuit~\cite{gidney_new_2023} for the color code, the \texttt{Macro-scheduler} library~\cite{tan_syndrome_2026} for the BB5 code, and the \texttt{Auto-Stabilizer-Check} library~\cite{zhang_optimal_2026} for codes found by direct code search.

\textit{Deforming the circuit.} We deform a parent circuit in the usual way~\cite{das_clifford-deformed_2026,bonnelykke_decoder-_2026}, by conjugating it with $\mathcal{D} = \bigotimes_i D_i$ on the data qubits, so that the stabilizer group becomes $\mathcal{S}' = \mathcal{D} \mathcal{S} \mathcal{D}^\dagger$. This changes the circuit in three places:
\begin{enumerate}[noitemsep]
  \item After the data qubits are prepared, we apply $D_i$ to each data qubit $i$.
  \item Each controlled-$P$ gate on data qubit $i$, with $P \in \{X, Y, Z\}$, becomes a controlled-$P'$ gate with $P' = D_i P D_i^\dagger$ (up to a sign). For example, $H_{XZ}$ turns a CZ into a CX, and $H_{YZ}$ turns a CZ into a CY. Single-qubit Cliffords on data qubits within a round are conjugated in the same way.
  \item Just before the final readout, we apply $D_i^\dagger$ to each data qubit, so the parent readout, detectors, and logical observable are reused.
\end{enumerate}
Between rounds, $\mathcal{D}^\dagger$ and $\mathcal{D}$ cancel, so no gates are added within the rounds. A data qubit with $D_i = I$ gets no gate in either layer. Everything else is unchanged: the ancillas are not deformed, and the qubits, timing, and order of the two-qubit gates are those of the parent. In our gate model, where every controlled-Pauli gate is available, the deformed circuit therefore has the same circuit-level distance as its parent. Under biased noise, however, the deformation changes which of the minimum-weight faults are likely. We apply the same $\mathcal{D}$ to the $X$- and $Z$-memory circuits, so both describe the same deformed code.

\textit{Three Cliffords suffice.} Section~\ref{sec:clifford-deformation-bg} restricts $D_i$ to $\{I, H_{XZ}, H_{YZ}\}$ when $p_X = p_Y$. This restriction is also exact for our circuits. Two Cliffords that map the same Pauli to $Z$ differ by a Clifford $G$ that fixes $Z$ and swaps $X$ and $Y$, up to signs. Replacing $D_i$ by $G D_i$ therefore conjugates every later operation on qubit $i$ by $G$, which turns a controlled-$X$ on that qubit into a controlled-$Y$ and back. Every channel we use is unchanged by this conjugation: the single-qubit channels have $p_X = p_Y$, the two-qubit channel of Eq.~\eqref{eq:biased-2q} treats $X$ and $Y$ alike on each qubit, and the hybrid model of Appendix~\ref{app:non-bp} gives CX and CY the same depolarizing noise. The two noisy circuits therefore have the same logical error rates. The one exception is $D_i = I$, whose partner adds a noisy gate to each layer.

\textit{Differences from earlier work.} Our construction differs from earlier ones in three choices.
\begin{enumerate}[noitemsep]
  \item \textit{Any circuit and any Clifford.} Reference~\cite{das_clifford-deformed_2026} builds deformed circuits for one code family and the gates $H_{XZ}$ and $H_{YZ}$. Since the rule above acts on gates, we apply it to any parent circuit built from controlled-Pauli gates, including all four sources above, and with all six single-qubit Cliffords.
  \item \textit{Explicit deformation layers.} We deform the noiseless parent circuit first and add noise afterwards (Sec.~\ref{sec:cc-to-cl}), because deforming a noisy circuit would also conjugate its noise. The $\mathcal{D}$ and $\mathcal{D}^\dagger$ layers are then noisy like any other single-qubit gate. This keeps one rule for every parent circuit and every Clifford, since the parent's preparation, readout, and detectors are reused unchanged. On hardware, however, the two layers can be merged into the preparation and readout of the data qubits, which then take place in the rotated basis, so our choice adds noise that a deformed code need not have. In a check on the $d = 3$ surface code with the XZZX deformation and with $H_{XZ}$ on every qubit, merging the layers lowers $1 - F_E^{<}$ by $8$--$24\%$ at $\eta = 0.5$ and $100$. EBBI~\cite{bonnelykke_decoder-_2026} instead makes the layers noiseless, and Chameleon~\cite{yun_computationally_2026} treats the deformation as a choice of Pauli frame that adds no gates.
  \item \textit{Native controlled-Pauli gates.} We keep CX, CY, and CZ as native gates with the same biased noise as every other gate. EBBI instead compiles the circuit to CZ gates, single-qubit rotations, and $Z$-basis preparation and measurement. Reference~\cite{higgott_improved_2023} also assumes native CY gates with the same noise as CX, but with perfect preparation and readout, while Refs.~\cite{martinez_leveraging_2025,benito_optimizing_2026} give each gate its own noise. Appendix~\ref{app:non-bp} discusses when our assumption is optimistic and tests two models in which only CZ preserves the bias. Compiling to a native gate set would add gates and may reduce the bias, which we leave to future work.
\end{enumerate}

\section{Canonical form of a stabilizer code}
\label{app:canonical-form}

To search over codes, we need a binary string that always decodes to a valid stabilizer code. We use the canonical form of Ref.~\cite{webster_engineering_2025}. Any $[[n,k]]$ stabilizer code is equivalent, up to a permutation of the qubits, to a code whose check matrix $[\,X \,|\, Z\,]$ has the form
\begin{equation}
\left[
\begin{array}{ccc|ccc}
I_r & A_1 & A_2 & B & 0 & C_1 \\
0 & 0 & 0 & D & I_s & C_2
\end{array}
\right],
\label{eq:standard-form}
\end{equation}
where the columns are split into blocks of $r$, $s$, and $k$ qubits, with $r + s + k = n$. The first $r$ rows contain $X$ or $Y$ operators, and the last $s$ rows contain only $Z$ operators. All blocks follow from three binary matrices:
\begin{gather}
A = [A_1 \; A_2] \in \mathbb{F}_2^{r \times (n-r)}, \quad
C = \begin{bmatrix} C_1 \\ C_2 \end{bmatrix} \in \mathbb{F}_2^{(n-k) \times k}, \nonumber \\
M = M^{T} \in \mathbb{F}_2^{r \times r},
\end{gather}
with
\begin{equation}
B = M + C_1 A_2^{T}, \qquad D = A_1^{T} + C_2 A_2^{T} .
\end{equation}
For any choice of $A$, $C$, and symmetric $M$, the stabilizers commute, and
the logical operators are
\begin{align}
\bar{X} &= [\,0 \;\; C_2^{T} \;\; I_k \,|\, C_1^{T} \;\; 0 \;\; 0\,], \\
\bar{Z} &= [\,0 \;\; 0 \;\; 0 \,|\, A_2^{T} \;\; 0 \;\; I_k\,].
\end{align}
So every binary string gives a valid code with $k$ logical qubits.

\textit{Binary string to code.} We fix $n$, $k$, and the number $s$ of $Z$-only rows, which sets $r = n - k - s$. The string is split into the entries of $C$, then $A$, then the upper triangle of $M$. We fill $M$ symmetrically, build $B$ and $D$, and read off the stabilizers and logical operators from the equations above. A diagonal entry $M_{ii}$ changes $X$ to $Y$ on the pivot qubit $i$, which is a local Clifford that swaps $X$ and $Y$. Under $Z$-biased noise with $p_X = p_Y$ this does not change performance, so we set $\mathrm{diag}(M) = 0$ and drop it from the string. The string length is then $(n-k)k + r(n-r) + \tfrac{1}{2} r(r-1)$.

\textit{Code to binary string.} Given a code, we bring its check matrix into the form of Eq.~\eqref{eq:standard-form} by Gaussian elimination over $\mathbb{F}_2$. Row operations change only the choice of generators. Column swaps change the qubit order, and we record them as a permutation $\pi$. We then read off $A$ and $C$ from the blocks and compute $M = B + C_1 A_2^{T}$. We use this direction to place known codes in the search space, for example to check that the search can find them.

\textit{CSS codes.} If $M = 0$ and $C_1 = 0$, then $B = 0$. The first $r$ rows contain only $X$ operators and the last $s$ rows only $Z$ operators, so the code is CSS. To search over CSS codes only, we fix $M = 0$ and $C_1 = 0$ and store just $A$ and $C_2$. The string length becomes $sk + r(n-r)$. Here $r$ and $s$ are the numbers of $X$- and $Z$-type stabilizers, so $s$ is the number $n_Z$ that we fix in Sec.~\ref{sec:cl-result}.

\textit{Qubit permutations.} The canonical form fixes the qubit order up to $\pi$. Under identical noise, a permutation does not change performance. Under non-identical noise, it can, since the same code placed on different physical qubits sees different noise. We do not optimize $\pi$. Each searched code is placed on the device in a fixed order. Global and patch deformation also keep the placement of the original code, so all approaches are compared with a fixed placement. Optimizing the placement together with the code could improve the results under non-identical noise, and we leave it to future work.

\textit{Example: the $[[5,1,3]]$ code.} Take the generators $XZZXI$, $IXZZX$, $XIXZZ$, and $ZXIXZ$. Elimination needs no qubit permutation and gives $r = 4$, $s = 0$, and $k = 1$, with the stabilizers
$YZIZY$, $IXZZX$, $ZZXIX$, $ZIZYY$.

The canonical matrices are
\begin{equation}
A = \begin{bmatrix} 1 \\ 1 \\ 1 \\ 1 \end{bmatrix}, \quad
C = \begin{bmatrix} 1 \\ 0 \\ 0 \\ 1 \end{bmatrix}, \quad
M = \begin{bmatrix}
0 & \mathbf{0} & \mathbf{1} & \mathbf{0} \\
0 & 0 & \mathbf{1} & \mathbf{1} \\
1 & 1 & 0 & \mathbf{0} \\
0 & 1 & 0 & 0
\end{bmatrix}.
\end{equation}
Concatenating $C$, $A$, and the upper triangle of $M$ gives the 14-bit string
$\underbrace{1001}_{C}\;\underbrace{1111}_{A}\;\underbrace{010110}_{M}.$ Decoding this string gives back the same stabilizers, with logical operators
$\bar{X} = ZIIZX$ and $\bar{Z} = ZZZZZ$. Since $M \neq 0$, the string lies outside the CSS subspace, as expected, because no CSS code has parameters $[[5,1,3]]$.

\section{Alternative cost functions}

\label{app:cost-function}

Several alternatives to LER can be used as optimization objectives. A simple choice is to maximize the code distance $d$. However, the distance does not depend on the noise model $\mathcal{N}$. Codes with the same distance can have different logical error rates, especially for non-IID noise models. Moreover, local Clifford deformations preserve Pauli weight and hence preserve the code distance, so the distance cannot rank deformations. The effective distance used in Ref.~\cite{dua_clifford-deformed_2024} extends this by accounting for the relative probabilities of different Pauli errors. Reference~\cite{webster_engineering_2025} uses an undetectable error rate to measure errors that act nontrivially without producing a syndrome. Efficient surrogates for the LER can also be constructed~\cite{yun_computationally_2026}. These quantities are useful when direct decoding is too expensive. However, they capture only selected aspects of code performance and, as noted in Sec.~\ref{sec:cost-function}, might not preserve the ordering of candidate solutions by their decoded LER under a given noise model.

\section{Two-basis infidelity cost function}
\label{app:entanglement-fidelity}

We first assume that the code only encodes one logical qubit ($k=1$), and discuss the extension below. The entanglement fidelity $F_{E}$ quantifies how well a noisy logical channel preserves the quantum information on average over arbitrary logical input states. It is defined as
\begin{equation}
F_{E} = \langle \Phi_L | (\mathcal{I}\otimes\Psi_L)(|\Phi_L\rangle\langle\Phi_L|) | \Phi_L \rangle ,
\end{equation}
where $|\Phi_L\rangle = (|0_L0_L\rangle + |1_L1_L\rangle)/\sqrt{2}$ is the maximally entangled logical state, $\mathcal{I}$ is the identity channel, and $\Psi_L$ is the effective logical channel.

Under our stochastic Pauli noise, we treat $\Psi_L$ as a Pauli channel with logical error probabilities $q_I$, $q_X$, $q_Y$, and $q_Z$. Then $F_{E} = q_I$. The $Z$-memory experiment fails under a logical $X$ or $Y$, and the $X$-memory experiment fails under a logical $Z$ or $Y$, so $p_0 = q_X + q_Y$ and $p_+ = q_Z + q_Y$. This gives
\begin{equation}
1-F_{E} = p_0 + p_+ - q_Y . \label{eq:exact_infidelity}
\end{equation}
The two memory experiments do not give $q_Y$. Finding it needs a third experiment in the logical $Y$ basis, whose failure probability is $p_{+i} = q_X + q_Z$, and then $1-F_{E} = (p_0 + p_+ + p_{+i})/2$. However, preparing $|{+i}\rangle_L$ and measuring $Y_L$ is not easily implemented for most codes.

We therefore use the two-basis infidelity from Eq.~\eqref{eq:cost}, $J = 1-F_{E}^{<}$ with $F_{E}^{<} = (1-p_0)(1-p_+)$. Comparing it with Eq.~\eqref{eq:exact_infidelity} gives
\begin{equation}
J - (1-F_{E}) = q_Y - p_0 p_+ . \label{eq:gap}
\end{equation}
So $J = 1-F_{E}$ when the failures of the two memory experiments are independent, that is, when $q_Y = p_0p_+$. Otherwise, the gap can have either sign. For example, if $q_Y = 0$ then $J < 1-F_{E}$, so $F_{E}^{<}$ is not always a lower bound on $F_{E}$. Since $0 \le q_Y \le \min(p_0,p_+)$, Eq.~\eqref{eq:exact_infidelity} still gives the range
\begin{equation}
\max(p_0,p_+) \le 1-F_{E} \le p_0 + p_+ ,
\end{equation}
and therefore $J/2 \le 1-F_{E} \le J + p_0 p_+$. $J$ is largest relative to $1-F_{E}$ when logical $Y$ errors dominate, because they fail both experiments and $J$ counts them twice.

For $k>1$, we assume that the $Z$- and $X$-memory experiments prepare $|00\ldots0\rangle_L$ and $|{+}{+}\cdots{+}\rangle_L$, respectively. We define $p_{00\ldots0}$ and $p_{++\cdots+}$ as the block failure probabilities, where a shot fails if the decoder predicts at least one of the $k$ logical readouts incorrectly. For $k=4$, for example, a wrong logical readout such as $0101$ counts as one failed shot and not two. We write each logical error as $X^{a}Z^{b}$ with $a,b\in\mathbb{F}_2^{k}$. The $Z$-memory experiment fails when $a\neq0$, the $X$-memory experiment fails when $b\neq0$, and $F_{E} = \Pr(a=0,\,b=0)$. Hence
\begin{equation}
1-F_{E} = p_{00\ldots0} + p_{++\cdots+} - \Pr(a\neq0,\,b\neq0) .
\end{equation}
This has the same form as Eq.~\eqref{eq:exact_infidelity}, so the range above also holds for $k>1$, with $p_0$ and $p_+$ replaced by the block failure probabilities.

These relations treat the two memory experiments as sampling one logical channel. This is an approximation at the circuit level, because the two experiments differ in preparation and readout. Our results therefore report $J = 1-F_{E}^{<}$ and not $1-F_{E}$. $J$ is appropriate for ranking codes with the same $k$, but it should not be used to compare the performance of codes with different $k$.

We refer the reader to Refs.~\cite{benito_optimizing_2026,vezvaee_surface_2026} for a more detailed discussion of this cost function.

\section{Code definitions}
\label{app:code-definition}

\begin{figure}[hbt]
    \centering
    \includegraphics[width=1.0\linewidth]{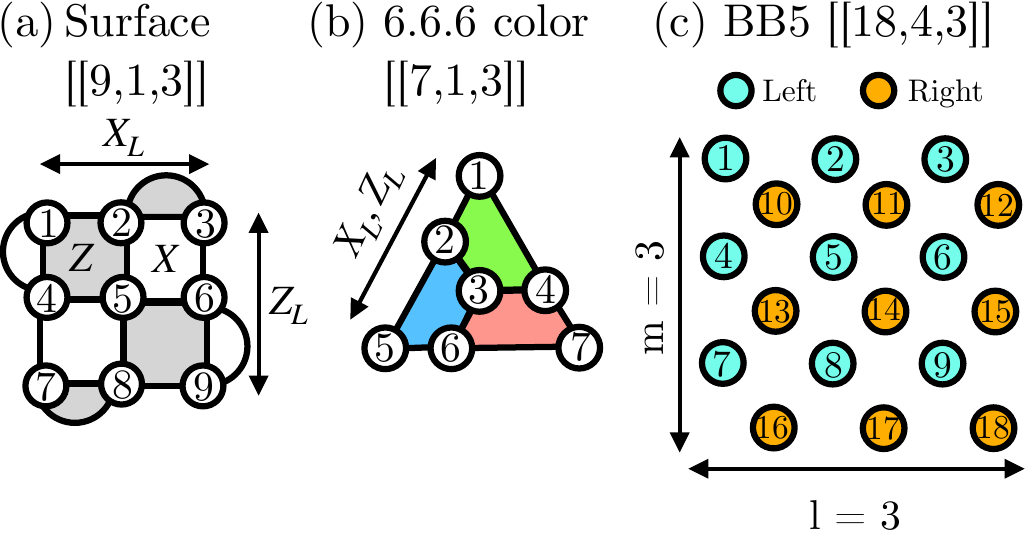}
    \caption{Code definitions and qubit ordering for the three distance-3 codes that we consider: (a) $[[9,1,3]]$ surface code, (b) $[[7,1,3]]$ 6.6.6 color code, and (c) $[[18,4,3]]$ BB5 code. For simplicity, the check connectivities are omitted for the BB5 code since they are non-local.}
\label{fig:code-definition}
\end{figure}

We use the \texttt{qecsim} library~\cite{qecsim} to construct the rotated surface code and 6.6.6 color code, and the \texttt{qLDPC} library~\cite{perlin2023qldpc} to construct the BB5 code. Table~\ref{tab:bb5-code} shows the parameters used to construct the BB5 codes, following Ref.~\cite{ye_quantum_2025}.

The qubit ordering is important for applying the Clifford deformation.
Figure~\ref{fig:code-definition} shows the distance-3 stabilizers and qubit ordering for each code. The ordering extends to larger distances in the same way. Figure~\ref{fig:code-definition}(a) shows the $[[9,1,3]]$ surface code, where the dark plaquettes are the $Z$-type stabilizers and the light plaquettes are the $X$-type stabilizers. The qubits follow row-major order. Figure~\ref{fig:code-definition}(b) shows the $[[7,1,3]]$ 6.6.6 color code, where each plaquette supports both an $X$-type and a $Z$-type stabilizer. The qubits are ordered from top to bottom. The physical qubits of a BB code can be arranged on a 2D toroidal grid~\cite{bravyi_high-threshold_2024} and split into left and right qubits, whose rows are interleaved. The parameter $l$ is the number of qubits in each row, and $m$ is the number of rows of left qubits, and of right qubits. Figure~\ref{fig:code-definition}(c) shows the qubit arrangement and ordering of the $[[18,4,3]]$ BB5 code. The $X$- and $Z$-check connectivities are omitted for simplicity, since they are not local, but they follow from $\mathcal{A}$ and $\mathcal{B}$. The qubits follow row-major order, first for the left qubits and then for the right qubits.

\begin{table}[htb]
\caption{\label{tab:bb5-code} Parameters of the BB5 codes. Each code has $n = 2lm$ physical qubits.}
\begin{tabular}{@{}ccccc@{}}
\toprule
Code & $l$ & $m$ & $\mathcal{A}$ & $\mathcal{B}$      \\ \midrule
$[[18,4,3]]$     & 3   & 3   & $1+x$       & $1 + y + xy^2$   \\
$[[30,4,5]]$     & 5   & 3   & $1+x$       & $1 + y + x^2y^2$ \\
$[[48,4,7]]$     & 8   & 3   & $1+x$       & $1 + y + x^3y^2$ \\
\bottomrule
\end{tabular}
\end{table}

\section{Comparison of patch shapes}
\label{app:patches}
\begin{figure}[hbt]
    \centering
    \includegraphics[width=0.9\linewidth]{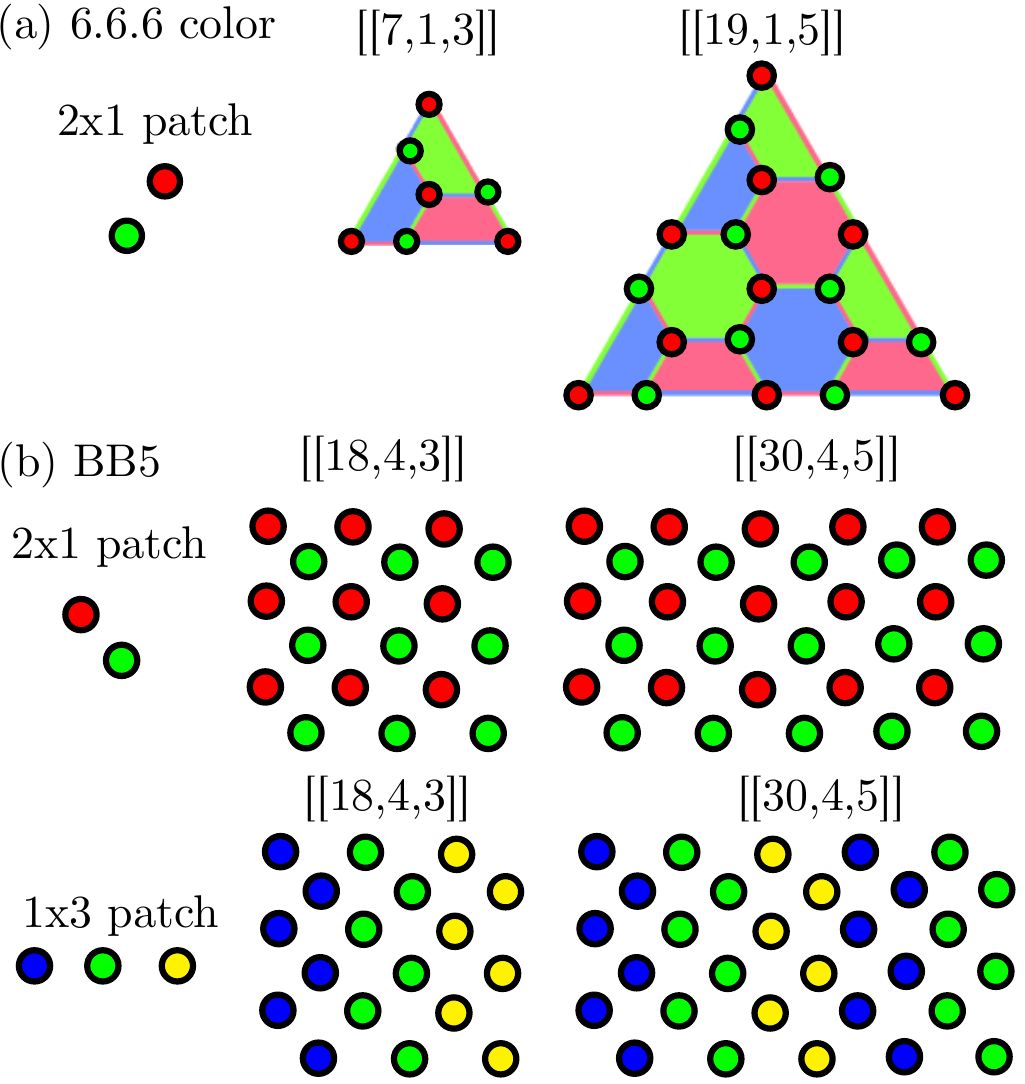}
    \caption{Additional patch shapes. Qubits of the same color receive the same Clifford gate. The colors show one example assignment, with the gate colors of Sec.~\ref{sec:clifford-deformation-bg}. (a) The $2\times1$ patch on the $[[7,1,3]]$ and $[[19,1,5]]$ 6.6.6 color codes. (b) The $2\times1$ and $1\times3$ patches on the $[[18,4,3]]$ and $[[30,4,5]]$ BB5 codes, drawn as $2m$ rows of $l$ qubits, with the rows of the $L$ and $R$ blocks interleaved [Fig.~\ref{fig:code-definition}(c)]. The patches used in the main text are shown in Fig.~\ref{fig:patch-construction}.}
\label{fig:patch-construction-app}
\end{figure}

\begin{figure}[hbt]
    \centering
    \includegraphics[width=1.0\linewidth]{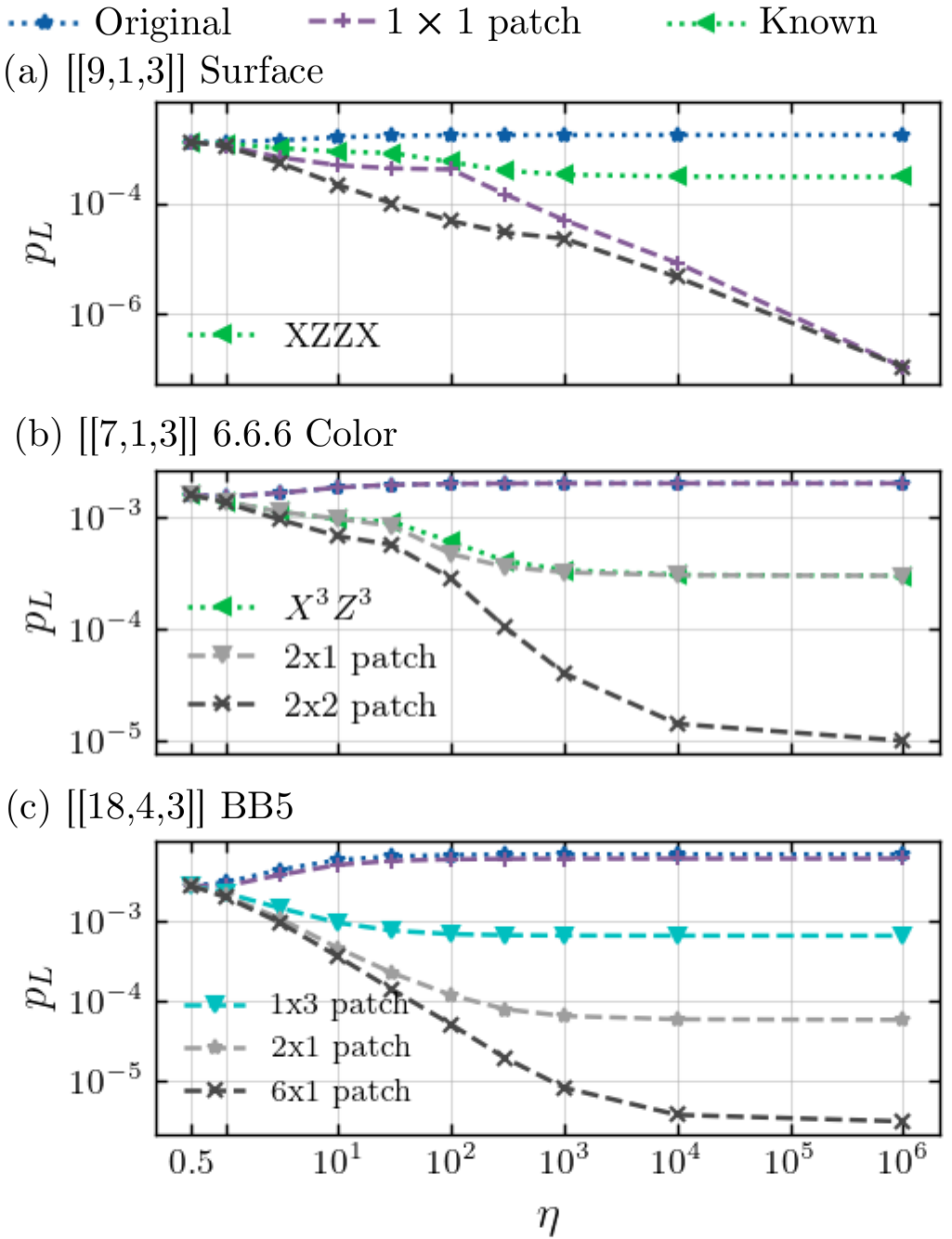}
    \caption{ Logical error rate $p_L$ of different patch shapes under code-capacity noise with $p_{\mathrm{err}} = 0.01$, as a function of the bias $\eta$. (a) $[[9,1,3]]$ surface code. (b) $[[7,1,3]]$ 6.6.6 color code.  (c) $[[18,4,3]]$ BB5 code. Dotted lines show the original code and the best known deformation (XZZX for the surface code and $X^3Z^3$ for the 6.6.6 color code). Dashed lines show optimized patches. The black line in each panel is the patch used in the main text.}
\label{fig:cc-result-patch}
\end{figure}

\begin{figure}[hbt]
    \centering
    \includegraphics[width=1.0\linewidth]{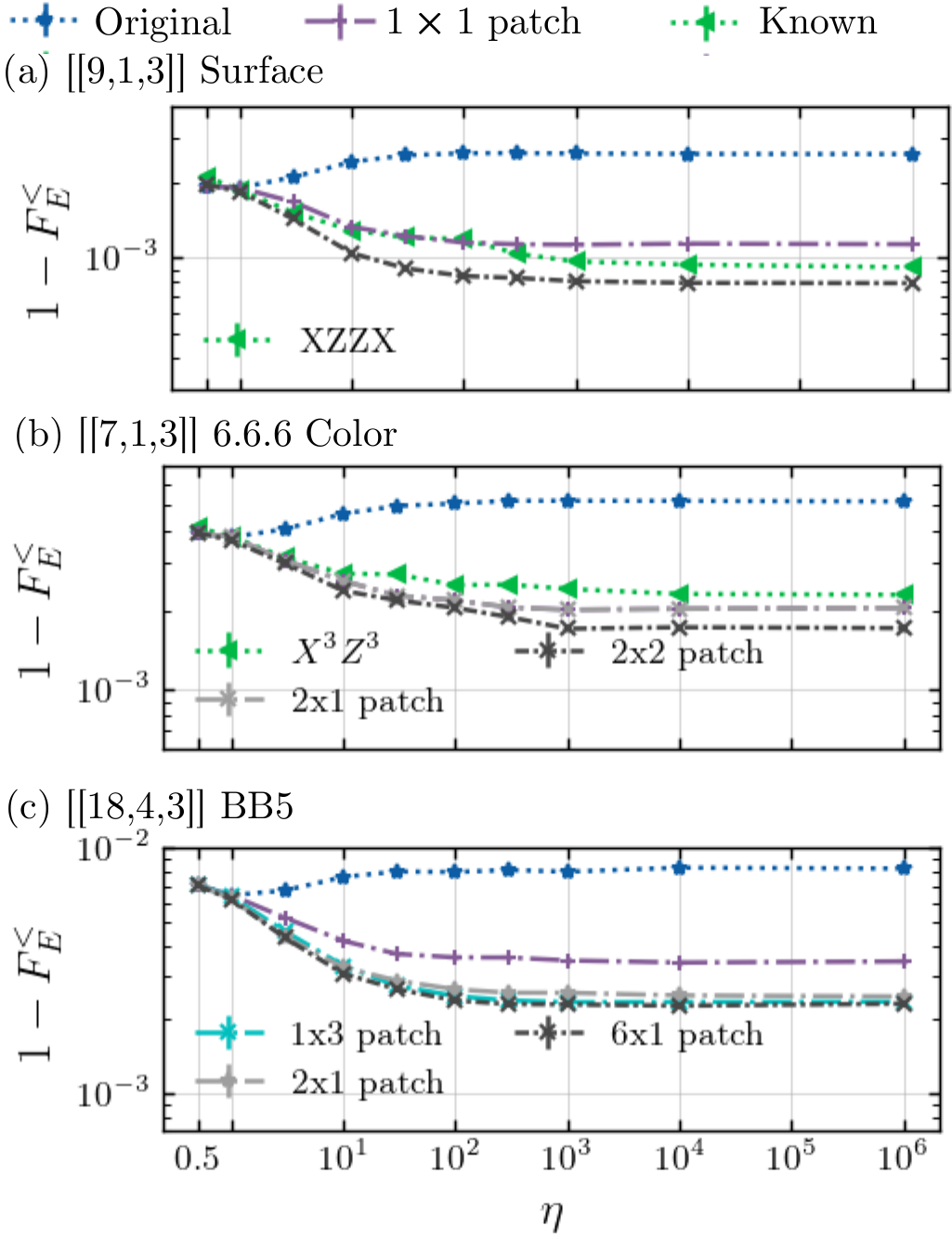}
    \caption{Two-basis infidelity $1 - F_E^<$ of different patch shapes under circuit-level noise with $p_{\mathrm{err}} = 0.001$, as a function of the bias $\eta$. (a) $[[9,1,3]]$ surface code. (b) $[[7,1,3]]$ 6.6.6 color code. (c) $[[18,4,3]]$ BB5 code. The noise model, decoder, number of shots, and three rounds of syndrome extraction follow Sec.~\ref{sec:cc-to-cl}. Dotted lines show the original code and the best known deformation (XZZX for the surface code and $X^3Z^3$ for the 6.6.6 color code). The black line in each panel is the patch used in the main text. In (b), the $1\times1$ curve lies under the $2\times1$ curve. Error bars show one standard error.}
\label{fig:cl-result-patch}
\end{figure}

A patch restricts the Clifford deformation to a small periodic unit cell. Qubits with the same color in Fig.~\ref{fig:patch-construction-app} receive the same single-qubit Clifford gate, and the gate at each position of the patch is optimized independently. As in Fig.~\ref{fig:patch-construction}, the colors show one example assignment, with the gate colors of Sec.~\ref{sec:clifford-deformation-bg}. Figure~\ref{fig:cc-result-patch} compares the patch shapes considered in this work for each code under code-capacity noise with $p_{\mathrm{err}} = 0.01$ and $D_i \in \{I, H_{XZ}, H_{YZ}\}$. All other settings follow Sec.~\ref{sec:cc-result}. The main-text figures show only the best patch for each code.

For all codes, we also consider the $1\times1$ patch, which applies the same gate to every qubit. It shows why larger patches are needed. For the surface and BB5 codes, the best $1\times1$ patch applies \tikz\draw[black, fill=blue] (0,0) circle (0.12cm); $H_{YZ}$, which swaps $Y$ and $Z$, to every qubit. For the surface code, this gives the XY surface code~\cite{tuckett_ultrahigh_2018}. For the BB5 code, it gives almost no gain over the original code [Fig.~\ref{fig:cc-result-patch}(c)]. For the 6.6.6 color code, every $1\times1$ patch gives back the original code, because the color code is self-dual~\cite{calderbank_good_1996}: applying the same gate to every qubit leaves its stabilizer group unchanged, up to signs. A $1\times1$ patch therefore cannot improve the color code, as Fig.~\ref{fig:cc-result-patch}(b) shows.

For the 6.6.6 color code, the use of a two-class deformation is motivated by the $XYZ$ color code and the $X^3Z^3$ domain-wall color code~\cite{miguel_cellular_2023,tiurev_domain_2024}. Both codes use a small number of repeated local Clifford choices, although their spatial arrangements are different. The $2\times1$ construction shown in Fig.~\ref{fig:patch-construction-app}(a) uses an alternating assignment of two Clifford gates. We also consider a periodic $2\times2$ unit cell. This is a generic extension rather than a deformation taken from a specific code: it assigns independent Clifford gates according to the row and column parity of each qubit. It therefore provides more local freedom while keeping the search space fixed at four gates, or $3^4 = 81$ choices under $Z$-biased noise.

For the BB5 codes, each of the two circulant blocks, denoted by $L$ and $R$, contains $m$ rows of $l$ qubits (Appendix~\ref{app:code-definition}). We display them as $2m$ rows, with each row of the $L$ block followed by the corresponding row of the $R$ block. The $2\times1$ patch assigns one Clifford gate to all qubits in the $L$ block and another to all qubits in the $R$ block. The $1\times3$ patch instead repeats a three-gate pattern along each row, with the same pattern in both blocks and in every row. The $6\times1$ patch assigns an independent Clifford gate to each of the six interleaved $L$ and $R$ rows. It therefore distinguishes both the block and the row, while remaining uniform along each row. Since $m = 3$ for all three BB5 codes (Table~\ref{tab:bb5-code}), the $6\times1$ patch tiles each of them.

\textit{Circuit-level comparison.} We chose the patch shapes under code-capacity noise, but code-capacity solutions can transfer poorly to the circuit level (Sec.~\ref{sec:cc-to-cl}). We therefore repeat the comparison under circuit-level noise in Fig.~\ref{fig:cl-result-patch}. The shapes used in the main text remain the best, or tied for the best. For the surface code, the $2\times2$ patch is about $1.5\times$ better than the $1\times1$ patch at strong bias. For the 6.6.6 color code, the $2\times2$ patch is about $1.2\times$ better than the $2\times1$ patch at $\eta \geq 10^3$, and both beat the $X^3Z^3$ code. The $2\times1$ patch performs the same as the $1\times1$ patch, so their curves overlap. For the BB5 code, the $2\times1$, $1\times3$, and $6\times1$ patches perform almost the same. Unlike under code-capacity noise, the $1\times1$ patch now gives a clear gain for the color and BB5 codes. It applies $H_{XZ}$ to every qubit, which moves the detection of the dominant $Z$ errors to the more reliable checks in the $Z$ basis (Sec.~\ref{sec:cc-to-cl}). So the choice of shape made under code-capacity noise also holds at the circuit level for these codes.

\section{Genetic algorithm and its parameters}
\label{app:hyperparam-ga}

We use the genetic algorithm (GA) of the \texttt{MEALPY} library~\cite{van2023mealpy} for all searches that are not exhaustive. These are global deformation of codes with at least $10$ qubits and direct code search. Patch deformation always uses exhaustive search (Sec.~\ref{sec:setup}). A candidate solution is a vector of integers: the Clifford index of each qubit for global deformation, or the bits of the canonical form for direct code search. The GA keeps a population of $N_{\mathrm{pop}} = 200$ candidates and repeats four steps in each generation:
\begin{enumerate}[noitemsep]
  \item Selection: pick two parents by tournament selection, taking the best two of a random $20$\% of the population.
  \item Crossover: with probability $p_c = 0.8$, apply uniform crossover, where each entry of the two children comes from either parent with equal probability.
  \item Mutation: replace each entry of a child with a random valid value with probability $p_m = 0.2$.
  \item Survival: compare each child with the worst of a random 10\% of the current population and keep the better of the two.
\end{enumerate}
We run at most $100$ generations. We stop early if the best cost improves by less than $10^{-8}$ for $50$ generations in a row. We use the default \texttt{MEALPY} settings for all other parameters. For each setting, we run the GA 10 times with random seeds $0$ to $9$ and keep the candidate with the lowest cost.

\section{Varying error rate results for code-capacity and circuit-level settings}
\label{app:perr-cc-cl}
\begin{figure}[hbt]
    \centering
    \includegraphics[width=1.0\linewidth]{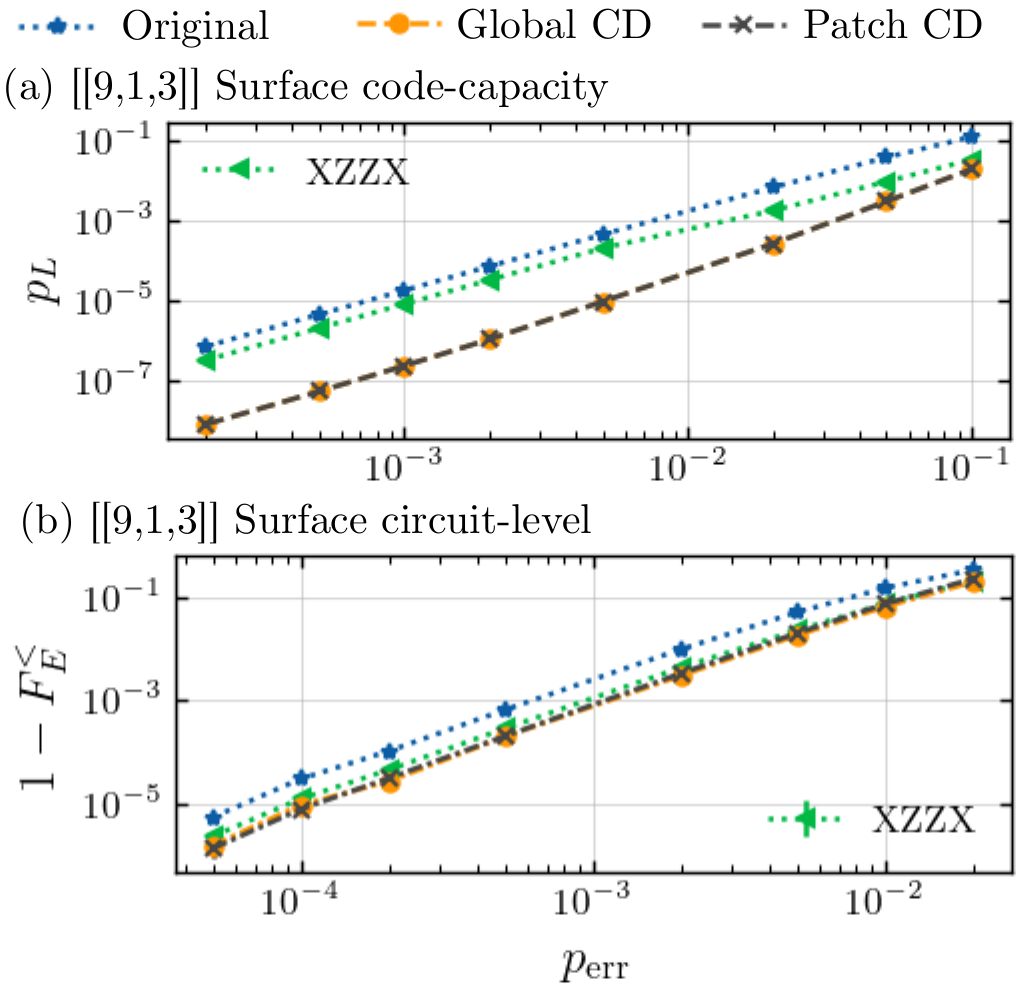}
    \caption{ Dependence on the physical error probability for the $[[9,1,3]]$ surface code at $\eta=100$. (a) Code-capacity logical error rate. (b) Circuit-level performance using three rounds of syndrome extraction and the Tesseract decoder. We fix the deformations found at the main-text $p_{\mathrm{err}}$ and only evaluate them at other values. The ranking of the codes does not change over the ranges considered.}
\label{fig:perr-results}
\end{figure}

The main text fixes $p_{\mathrm{err}} = 0.01$ for code capacity and $p_{\mathrm{err}} = 0.001$ for circuit-level noise. Here we check whether the ranking of the codes depends on this choice. We take the $[[9,1,3]]$ surface code at $\eta = 100$ and vary $p_{\mathrm{err}}$ from $2\times10^{-4}$ to $0.1$ under code-capacity noise and from $5\times10^{-5}$ to $2\times10^{-2}$ at the circuit level. We fix the deformations found at the main-text $p_{\mathrm{err}}$ and only evaluate them at other values. The other settings follow Secs.~\ref{sec:cc-result} and~\ref{sec:cc-to-cl}.

Figure~\ref{fig:perr-results} shows that the ranking is unchanged across the tested range. Under code-capacity noise, global and patch deformation give nearly identical results and consistently outperform both the original and XZZX codes. The same ranking holds at the circuit level, although the differences become smaller as $p_{\mathrm{err}}$ increases. So, for this code and bias, the ranking found at the main-text error probabilities holds over the whole range.

\section{Patch deformation results for code-capacity and circuit-level settings}
\label{app:cc-cl-patches}

This appendix lists the optimized patches used in the main-text figures. Table~\ref{tab:cc-patches} shows the best patches found at each $\eta$ under code-capacity noise (Fig.~\ref{fig:cc-result}). In all tables, the gates are listed row by row, starting at the top left, in the patch order of Figs.~\ref{fig:global-patch}(b) and~\ref{fig:patch-construction}. Other patches can tie with those listed. We searched all patches exhaustively, so each patch listed has the lowest $p_L$ for its code and patch shape. We omit $\eta=0.5$, because the noise is then depolarizing and every deformation gives the same $p_L$. Note that a patch that changes with $\eta$ does not always mean that a new code is needed. Different patches can give the same $p_L$. 

\begin{table}[!htb]
\caption{Best patches found under code-capacity noise with $p_{\mathrm{err}}=0.01$. Gates are listed in the patch order of Figs.~\ref{fig:global-patch}(b) and~\ref{fig:patch-construction}. We omit $\eta=0.5$, where every deformation gives the same $p_L$. Other patches can tie with those listed.\label{tab:cc-patches}}

\begin{ruledtabular}
\begin{tabular}{lll}
Code & $\eta$ & Patch gates \\
\hline
Surface ($2\times2$) & $1$--$10^3$ & $H_{YZ},\,H_{XZ},\,I,\,H_{YZ}$ \\
 & $10^4$ & $H_{YZ},\,H_{XZ},\,H_{YZ},\,H_{XZ}$ \\
 & $10^6$ & $H_{YZ},\,H_{YZ},\,H_{YZ},\,H_{YZ}$ \\
\hline
6.6.6 color ($2\times2$) & $1$--$10^6$ & $I,\,I,\,H_{XZ},\,H_{YZ}$ \\
\hline
BB5 ($6\times1$) & $1$ & $H_{YZ},\,I,\,H_{XZ},\,H_{YZ},\,H_{XZ},\,I$ \\
 & $3$--$30$ & $H_{XZ},\,H_{YZ},\,H_{XZ},\,I,\,H_{YZ},\,I$ \\
 & $100$ & $H_{XZ},\,I,\,H_{YZ},\,I,\,H_{XZ},\,H_{YZ}$ \\
 & $300$--$10^3$ & $H_{YZ},\,I,\,H_{XZ},\,I,\,H_{XZ},\,H_{YZ}$ \\
 & $10^4$ & $H_{XZ},\,H_{YZ},\,H_{YZ},\,I,\,H_{XZ},\,I$ \\
 & $10^6$ & $H_{XZ},\,I,\,H_{XZ},\,H_{YZ},\,H_{YZ},\,I$ \\
\end{tabular}
\end{ruledtabular}
\end{table}

Table~\ref{tab:cl-patches} shows the best patches found under circuit-level noise (Figs.~\ref{fig:cc-to-cl-result} and~\ref{fig:cl-result}). Unlike the code-capacity patches in Table~\ref{tab:cc-patches}, they use only $I$ and $H_{XZ}$. We omit $\eta=0.5$, where the noise has no bias for a deformation to exploit. For the BB5 code, the patch returned for $\eta\geq3$ alternates between three gate lists. All three apply $H_{XZ}$ to every left qubit and to one row of right qubits, and differ only in which row. A shift of this row is a translation, and BB codes are unchanged under translation, so the three lists describe the same deformed code, and we list only one of them. Many candidates in the search space are equivalent in this way. Future work could remove them to reduce the number of candidates that the search needs to evaluate.

\begin{table}[t]
\caption{Best patches found under circuit-level noise with $p_{\mathrm{err}}=0.001$. Gates are listed in the patch order of Figs.~\ref{fig:global-patch}(b) and~\ref{fig:patch-construction}. We omit $\eta=0.5$.}
\label{tab:cl-patches}
\begin{ruledtabular}
\begin{tabular}{lll}
Code & $\eta$ & Patch gates \\
\hline
Surface ($2\times2$) & $1$ & $I,\,H_{XZ},\,I,\,I$ \\
 & $3$ & $H_{XZ},\,H_{XZ},\,I,\,I$ \\
 & $10$--$300$ & $H_{XZ},\,H_{XZ},\,I,\,H_{XZ}$ \\
 & $10^3$--$10^6$ & $H_{XZ},\,H_{XZ},\,I,\,I$ \\
\hline
6.6.6 color ($2\times2$) & $1$ & $I,\,I,\,H_{XZ},\,I$ \\
 & $\geq3$ & $H_{XZ},\,H_{XZ},\,H_{XZ},\,I$ \\
\hline
BB5 ($6\times1$) & $1$ & $I,\,I,\,I,\,I,\,H_{XZ},\,I$ \\
 & $\geq3$ & $H_{XZ},\,H_{XZ},\,H_{XZ},\,I,\,H_{XZ},\,I$ \\
\end{tabular}
\end{ruledtabular}
\end{table}

Table~\ref{tab:scalability-patches} shows the best patches found at each distance in Sec.~\ref{sec:cl-scalability}. At $d=3$, the patches use only $I$ and $H_{XZ}$. At larger distances, $H_{YZ}$ appears in the surface and color code patches. The BB5 patches use only $I$ and $H_{XZ}$ at all three distances. At $d = 3$, the color-code patch differs from the one found by the separate search in Table~\ref{tab:cl-patches} at $\eta = 100$. The two patches give different deformed codes, but at the circuit level they perform the same within the sampling error. The two searches therefore returned different patches from a statistical tie.

\begin{table}[t]
\caption{Best patches found at each code distance under circuit-level noise with $\eta=100$ and $p_{\mathrm{err}}=0.001$. Gates are listed in the patch order of Figs.~\ref{fig:global-patch}(b) and~\ref{fig:patch-construction}.}
\label{tab:scalability-patches}
\begin{ruledtabular}
\begin{tabular}{lll}
Code & $d$ & Patch gates \\
\hline
Surface ($2\times2$) & $3$ & $H_{XZ},\,H_{XZ},\,I,\,H_{XZ}$ \\
 & $5$ & $H_{XZ},\,H_{YZ},\,H_{XZ},\,I$ \\
 & $7$ & $H_{XZ},\,H_{YZ},\,H_{XZ},\,H_{YZ}$ \\
\hline
6.6.6 color ($2\times2$) & $3$ & $H_{XZ},\,I,\,H_{XZ},\,H_{XZ}$ \\
 & $5$ & $H_{XZ},\,H_{XZ},\,H_{XZ},\,H_{YZ}$ \\
 & $7$ & $H_{XZ},\,H_{XZ},\,H_{XZ},\,H_{YZ}$ \\
\hline
BB5 ($6\times1$) & $3$ & $H_{XZ},\,H_{XZ},\,H_{XZ},\,I,\,H_{XZ},\,I$ \\
 & $5$ & $H_{XZ},\,H_{XZ},\,H_{XZ},\,I,\,H_{XZ},\,I$ \\
 & $7$ & $H_{XZ},\,I,\,H_{XZ},\,H_{XZ},\,H_{XZ},\,H_{XZ}$ \\
\end{tabular}
\end{ruledtabular}
\end{table}

\section{Constraining direct code search}
\label{app:code-search-constraint}

The direct code search in Sec.~\ref{sec:cc-result} explores stabilizer codes with fixed $n$ and $k$. This provides the largest search space, but it can return codes with mixed-Pauli or high-weight checks. Such codes may be difficult to implement, even if they perform well under code-capacity noise. We therefore repeat the search with two practical restrictions: a CSS constraint and a maximum check weight.

For a set of measured checks $\{S_j\}$, we define
\begin{equation}
    w_{\max} = \max_j \left|\operatorname{supp}(S_j)\right|.
\end{equation}
The weight restriction is imposed through the penalty
\begin{equation}
    P_w = \max(0,w_{\max}-w_{\mathrm{cap}}),
\end{equation}
so that codes satisfying the weight cap receive no penalty. We use
$w_{\mathrm{cap}}=4$ for the $[[9,1,3]]$ and $[[7,1,3]]$
searches, and $w_{\mathrm{cap}}=5$ for the $[[18,4,3]]$ search. For a searched code, the checks are the generators given by its canonical form. These can have a higher weight than the lowest-weight generators of the same code, so the cap can also exclude codes that have a set of checks within it.
The CSS search further requires every check to contain only $X$ operators or only $Z$ operators.  This is done by fixing $M = 0$ and $C_1 = 0$ in the canonical form (Appendix~\ref{app:canonical-form}). We set the number of $Z$-type stabilizers to $(n-k) / 2$. These constraints affect the algebraic form and weight of the checks, but do not impose a spatial layout or hardware connectivity. Locality or connectivity restrictions could be added as
separate constraints in the same framework.

\begin{figure}[hbt]
    \centering
    \includegraphics[width=1.0\linewidth]{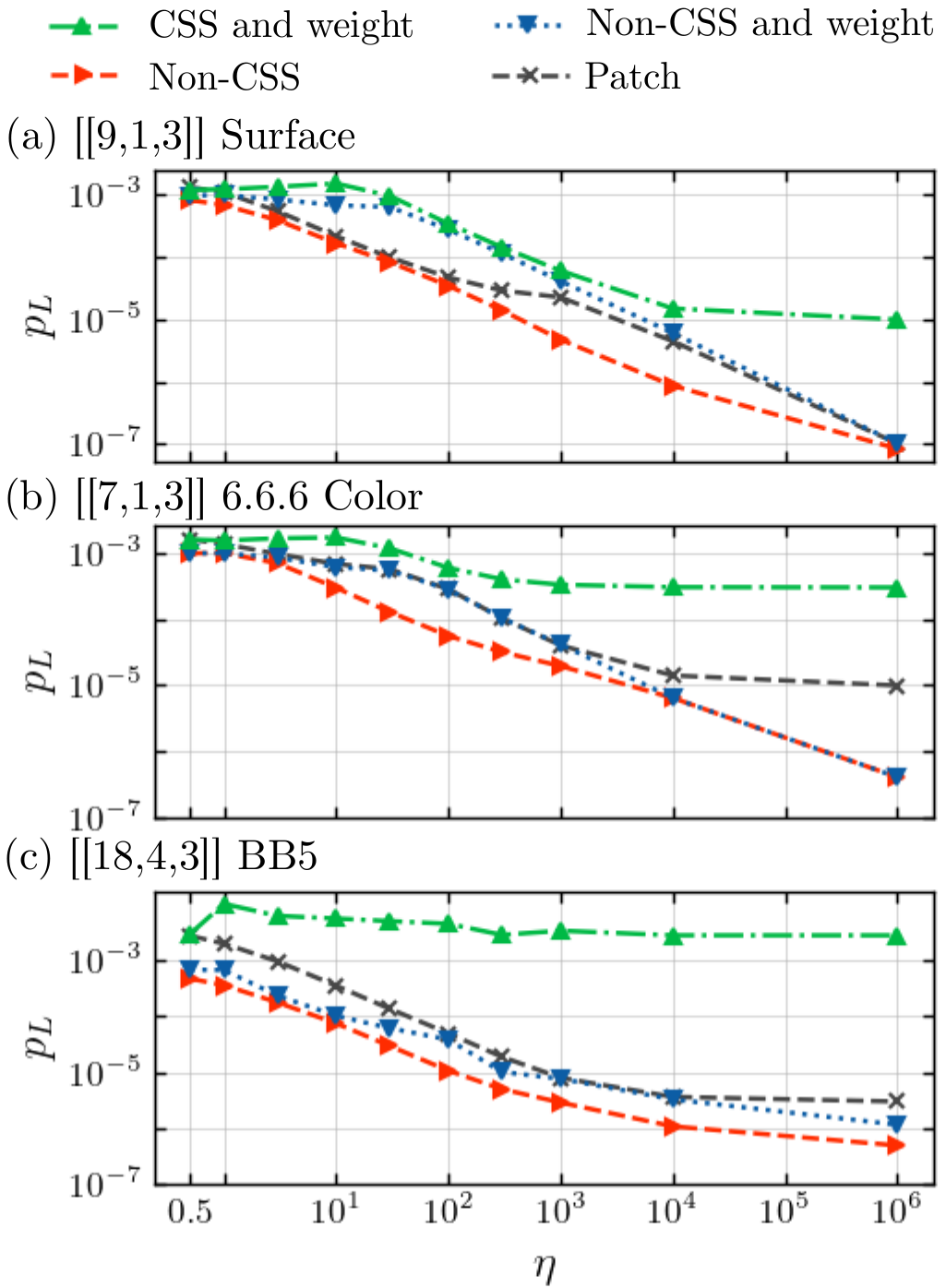}
   \caption{Direct code search with constraints under code-capacity noise with $p_{\mathrm{err}} = 0.01$, as a function of the bias $\eta$. (a) $[[9,1]]$, (b) $[[7,1]]$, and (c) $[[18,4]]$ codes, with the same $n$ and $k$ as the surface, 6.6.6 color, and BB5 codes. ``Non-CSS'' places no constraint on the code and is the direct code search of Fig.~\ref{fig:cc-result}. ``Non-CSS and weight'' limits the check weight to $w_{\mathrm{cap}}$, the maximum check weight of the original code ($4$ in (a) and (b), $5$ in (c)). ``CSS and weight'' also restricts the search to CSS codes. ``Patch'' is the patch deformation of Fig.~\ref{fig:cc-result}, shown for reference.}
\label{fig:search-constraint}
\end{figure}

Figure~\ref{fig:search-constraint} shows the best codes found under these restrictions, together with patch deformation for reference. Limiting the check weight costs the most at intermediate bias. For the surface code size, the weight-limited search is about $7$--$9\times$ worse than the unconstrained search for $30 \leq \eta \leq 10^4$ and catches up only at $\eta = 10^6$. For the color code size, the loss is at most about $5\times$, and the two searches agree for $\eta \geq 10^4$. For BB5, the loss is at most about $4\times$. Compared with patch deformation, the weight-limited search is worse for the surface code at $10 \leq \eta \leq 10^3$, similar for the color code up to $\eta = 10^3$ and better above, and better or similar for BB5 at all biases.

Restricting the search to CSS codes has a much larger effect. For all three code sizes, the CSS codes are worse than both the unconstrained search and patch deformation for $\eta \geq 3$, and their $p_L$ levels off at strong bias. At $\eta = 10^6$, they are about $100\times$ worse than patch deformation for the surface code size, $30\times$ for the color code size, and nearly three orders of magnitude for BB5. A likely reason is the split between check types. Under strong $Z$ bias, only the $X$-type checks of a CSS code detect the dominant errors, and we fix them to half of the $n-k$ checks, whereas a Clifford-deformed or non-CSS code can make every check sensitive to $Z$ errors. These results suggest that mixed-Pauli checks provide useful freedom when tailoring small codes to strongly biased noise. They also support the two-stage circuit-level procedure used in the main text: we first search within the CSS family so that a syndrome extraction circuit can be constructed, and then recover some of the lost freedom through Clifford deformation.

The curves report the best solutions found with a fixed optimization budget and should not be interpreted as the optimal solution. In particular, they do not rule out better CSS or weight-limited codes outside the solutions reached by the genetic algorithm.

\section{Other circuit-level noise models}
\label{app:non-bp}

\begin{figure}[t]
\includegraphics[width=\columnwidth]{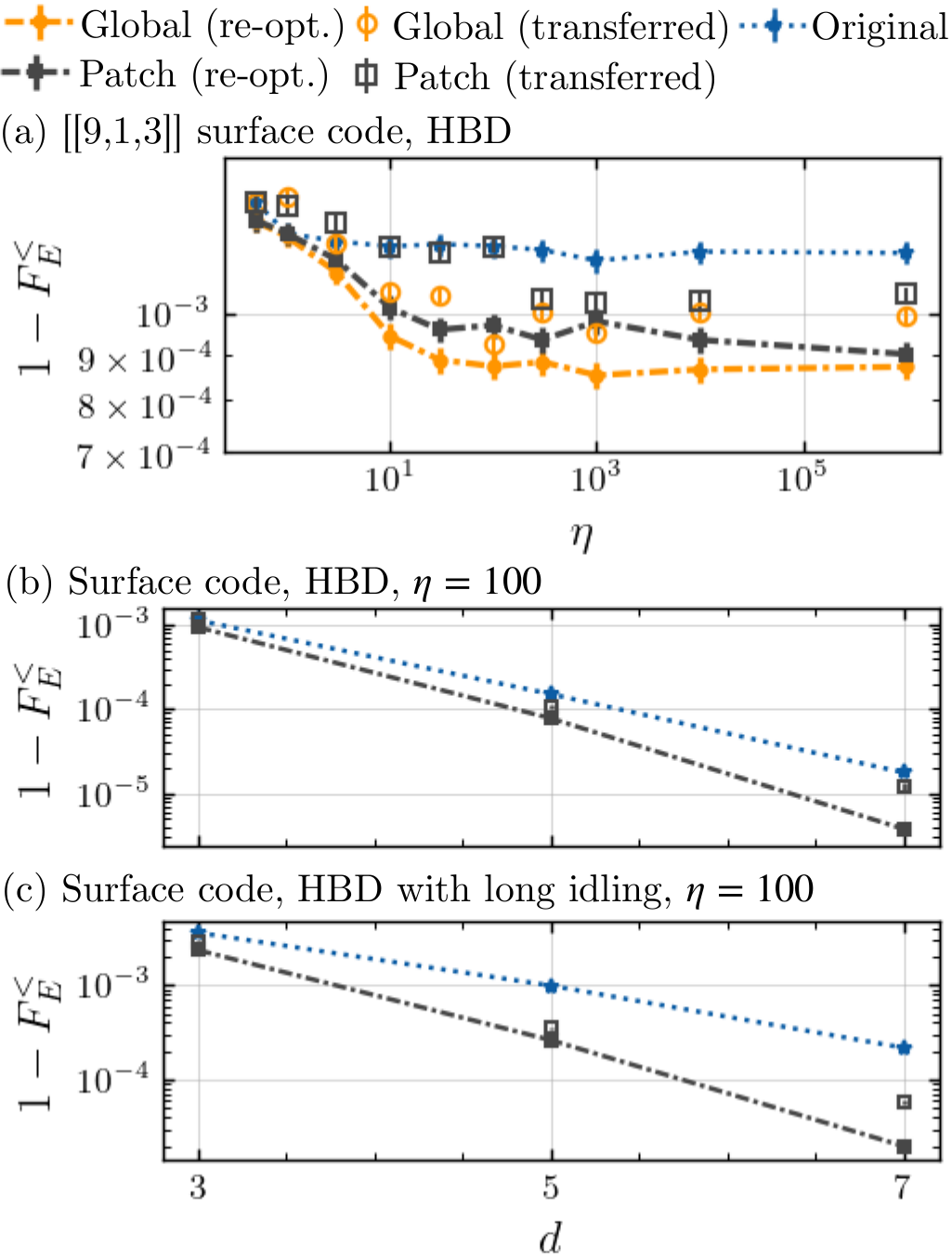}
\caption{Circuit-level performance of the surface code under two noise models in which only the CZ gate preserves the bias, with $p_{\mathrm{err}}=0.001$. (a) The $[[9,1,3]]$ code under the hybrid biased-depolarizing (HBD) model, as a function of $\eta$. (b) Scaling with code distance under the HBD model at $\eta = 10^2$. (c) As in (b), with long idling. Lines show deformations re-optimized under each model. Hollow markers show deformations optimized under the bias-preserving model of the main text (Secs.~\ref{sec:cl-result} and~\ref{sec:cl-scalability}) and evaluated under each model (transferred). In (b) and (c), the patch is re-optimized at each distance, each memory experiment runs $d$ rounds, and global deformation is not shown. Error bars show one standard error. In (b) and (c), they are hidden by the markers; the largest relative standard error is $16\%$, for the re-optimized patch at $d = 7$ in (b).}
\label{fig:non-bp}
\end{figure}

The main-text model places the same $Z$-biased channel after every gate, so it assumes that every gate is bias-preserving: noise during a gate does not turn the dominant $Z$ errors into $X$ or $Y$ errors. Whether a gate has this property depends on how it is implemented. A CZ gate commutes with $Z$ errors and can preserve the bias on many platforms, and CX gates that preserve the bias have been proposed for cat qubits~\cite{puri_bias-preserving_2020,darmawan_practical_2021}. On most platforms, however, CX, CY, and Hadamard-type gates, such as the deformation layers $H_{XZ}$ and $H_{YZ}$, turn part of the $Z$ errors that occur during the gate into $X$ or $Y$ errors, so the main-text model is optimistic for them. Here, we run the same search under two other circuit-level noise models for the surface code. In the first, only the CZ gate preserves the bias. In the second, the data qubits also idle for a long time in each round. We ask whether deformation still improves the original code, whether the gain still grows with distance, and whether a deformation optimized under the main-text model can be reused.

\textit{Noise models.} The first is a reduced hybrid biased-depolarizing (HBD) model inspired by Refs.~\cite{martinez_leveraging_2025,benito_optimizing_2026}. We first compile each check to the same form. The ancilla is prepared and measured in the $X$ basis, and it interacts with each data qubit through a CX, CY, or CZ gate, according to the Pauli that the check applies to that qubit. Only the CZ gate preserves the bias. It has a joint biased Pauli channel with total error rate $p_{2\mathrm{q}}$ and bias $\eta_{2\mathrm{q}}$. The CX and CY gates have two-qubit depolarizing noise with total error rate $p_{2\mathrm{q}}$, and the Hadamard gates have depolarizing noise with total error rate $p_{\mathrm{err}}$. State preparation and measurement outcomes flip with probability $p_{\mathrm{err}}$. At the start of each round, data qubits have biased noise with total error rate $p_{\mathrm{err}}$ and bias $\eta$. We use $p_{\mathrm{err}}=0.001$, $p_{2\mathrm{q}}=p_{\mathrm{err}}$, and $\eta_{2\mathrm{q}}=\eta / 2$.

The second model, HBD with long idling, raises the total error rate of the round-start noise on the data qubits to $4p_{\mathrm{err}}$ and keeps everything else. In many devices, the data qubits wait while the ancillas are measured and reset, and these steps take longer than the gates. The superconducting-inspired SI1000 model of Ref.~\cite{gidney_fault-tolerant_2021}, for example, gives a waiting qubit an error rate of $2p$ during each measurement step and each reset step, where $p$ is the error rate of a two-qubit gate, so about $4p$ in each round. Unlike SI1000, we keep this noise biased, with bias $\eta$, as for a qubit whose idle errors are mostly dephasing.

These models differ from the bias-preserving model in more than the gate noise, for example in how two-qubit faults are placed. We therefore compare gains relative to the original code in each model, not absolute values of $1 - F_E^<$. A deformation now also changes the gates in the circuit. For example, $H_{YZ}$ turns a $Z$ in a check into a $Y$, which replaces a CZ gate with a noisier CY gate.

\textit{Search.} We compare two kinds of solution. The first is re-optimized under each noise model. The second is optimized under the bias-preserving model, in Sec.~\ref{sec:cl-result} for Fig.~\ref{fig:non-bp}(a) and in Sec.~\ref{sec:cl-scalability} for Fig.~\ref{fig:non-bp}(b) and (c), and then evaluated under the new model. We call it transferred. In Fig.~\ref{fig:non-bp}(a), we use the same cost, decoder, and three rounds as in the main text, with $10^6$ shots per memory experiment. In Fig.~\ref{fig:non-bp}(b) and (c), we fix $\eta = 10^2$, as in Sec.~\ref{sec:cl-scalability}, and evaluate all $81$ patches at each distance with $2\times10^5$, $5\times10^5$, and $10^6$ shots per memory experiment for $d = 3$, $5$, and $7$. We then evaluate the best patches, the transferred patch, and the original code again with $2\times10^6$, $5\times10^6$, and $10^7$ shots, and we report these values.

\textit{Results at $d = 3$.} Figure~\ref{fig:non-bp}(a) shows that deformation still lowers $1 - F_E^{<}$ under the HBD model, but by less than with bias-preserving gates. At $\eta\geq10^3$, re-optimization lowers $1 - F_E^{<}$ relative to the original code by about $1.35\times$ for global deformation and $1.2$--$1.3\times$ for the patch. This compares with about $3\times$ with bias-preserving gates. The original code also stays almost flat as $\eta$ grows, since most gate noise no longer depends on $\eta$.

\textit{Scaling with distance.} The gain grows with distance under both models. Under the HBD model [Fig.~\ref{fig:non-bp}(b)], the re-optimized patch lowers $1 - F_E^<$ relative to the original code by $1.2\times$, $1.9\times$, and $4.7\times$ at $d = 3$, $5$, and $7$. With long idling [Fig.~\ref{fig:non-bp}(c)], the gain is larger: $1.5\times$, $3.8\times$, and $10.9\times$. In both models, the original code fails mostly in the $X$-basis memory experiment, and almost only there at $d = 7$, that is, through logical $Z$ errors caused by the dominant $Z$ errors. With long idling, its $1 - F_E^<$ therefore falls slowly with distance, by about $4\times$ for each increase of $d$ by two. The patch balances the failures of the two memory experiments, so its $1 - F_E^<$ falls by about $9\times$ and $13\times$ over the same steps.

\textit{Transferred solutions.} The transferred solutions perform worse than the re-optimized ones in every panel. In Fig.~\ref{fig:non-bp}(a), the transferred global deformation retains part of its advantage, but the transferred patch approaches the performance of the original code at strong bias. In Fig.~\ref{fig:non-bp}(b) and (c), the gap grows with distance. At $d = 7$, the transferred patch improves the original code by only $1.45\times$ and $3.75\times$, about $3\times$ less than the re-optimized patch. Thus, a deformation optimized for one circuit-noise model need not remain optimal after the gate and idle noise change. This supports the first finding stated in Sec.~\ref{sec:intro}: the optimization needs an accurate model of the target noise, including the noise of each gate and of idling.

\textit{Limitations.} These tests use only the surface code. Our compilation to CX, CY, and CZ gates assumes that each ancilla is changed to the $X$ basis by one layer of Hadamard gates before the check gates and one after, as in the \texttt{Stim} surface-code circuits. The color-code and BB5 circuits prepare and measure their $X$-check ancillas directly in the $X$ basis, without Hadamard gates, so we did not test them. Both models are still idealized stochastic Pauli models and are not calibrated to a particular device.

\section{Comparison of decoders for circuit-level noise}
\label{app:decoder-cl}

\begin{figure}[!htb]
    \centering
    \includegraphics[width=1.0\linewidth]{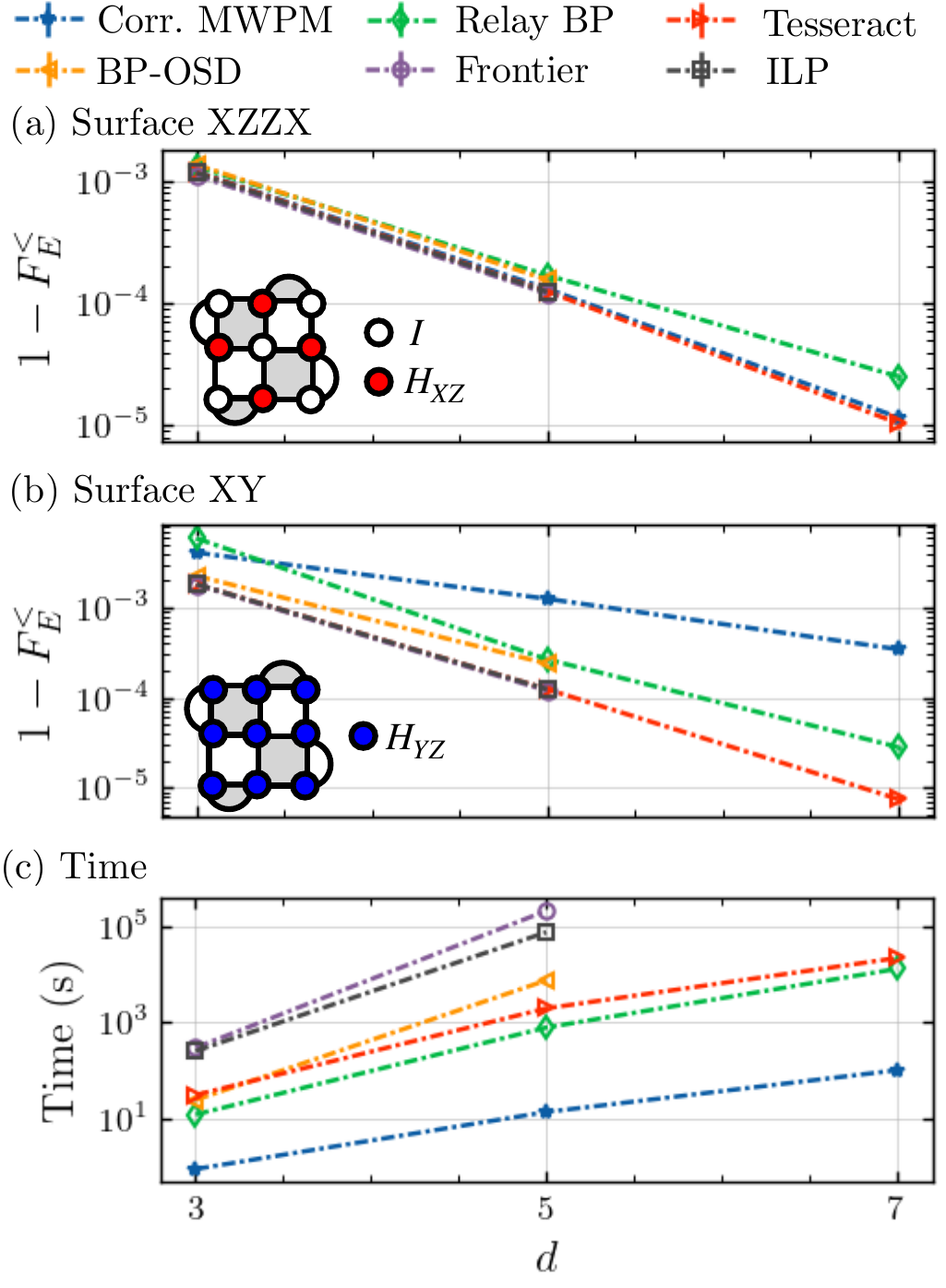}
    \caption{ Comparison of circuit-level decoders for rotated surface codes under biased Pauli noise. Panels (a) and (b) show the two-basis infidelity for the XZZX~\cite{bonilla_ataides_xzzx_2021} and XY~\cite{tuckett_ultrahigh_2018} surface codes, respectively. The insets show the corresponding $d=3$ deformation. Panel (c) gives the wall-clock time. Error bars show one standard error. Frontier, ILP, and BP-OSD are evaluated only up to $d=5$ because their computational cost becomes prohibitive at larger distance.
    }
    \label{fig:cl-decoders}
\end{figure}

The circuit-level results depend on both the deformation and the decoder. In this appendix, we compare six decoders on two deformed surface codes and explain our choice of Tesseract. We use the XZZX code~\cite{bonilla_ataides_xzzx_2021}, which applies $H_{XZ}$ in a checkerboard pattern, and the XY code~\cite{tuckett_ultrahigh_2018}, which applies $H_{YZ}$ to every qubit. We use the noise model of the main text with $p_{\mathrm{err}} = 0.001$ and $\eta = 100$, $d$ rounds of syndrome extraction, and $10^6$, $5\times10^6$, and $10^7$ shots at $d=3$, $5$, and $7$, respectively.

All decoders start from the detector error model that \texttt{Stim}~\cite{gidney_stim_2021} builds from the noisy deformed circuit. This model lists the independent fault mechanisms, with the prior probability, detectors and logical observables of each one. We build a new model for each circuit. The same interface therefore works for CSS and non-CSS circuits, and we do not need separate $X$ and $Z$ decoders.

We now give the settings of each decoder. Settings we do not mention are the package defaults. For MWPM, we turn on the correlated second pass of \texttt{PyMatching}~\cite{higgott_sparse_2025}. For BP-OSD, we use the \texttt{ldpc} package~\cite{roffe_decoding_2020} with min-sum belief propagation, which scales each check-to-fault message by a factor of $0.625$. All messages update at once in each iteration, and the iteration limit equals the number of fault mechanisms. We use OSD order 0. For Relay-BP~\cite{muller_improved_2025}, we use the defaults of the \texttt{relay-bp} library with 64-bit precision. For Tesseract~\cite{beni_tesseract_2025}, we use the short-beam settings recommended by its authors. The search drops states with too many unresolved detection events, and the beam of 15 sets this limit. Beam climbing varies the beam up to this limit across 16 detector orderings, and the best result is kept. The priority queue holds at most $2\times10^5$ states, and a shot that exhausts the queue stops the run with an error, so such shots are never counted as ordinary results. We turn off error sparsification so that faults with many detectors stay available. For ILP, we use the HiGHS solver through \texttt{ILPQEC}~\cite{ilpqecsoftware} with an optimality gap of zero and no time limit, and we require a proven optimal solution. For Frontier~\cite{leverrier_approximating_2026}, $K = 16$ caps the number of partial solutions kept at each step, and $\Delta = 100$ removes those whose score falls too far below the best one. We reorder the fault variables to keep the frontier narrow. We also decode in both the forward and backward directions and keep the more confident result.

Figure~\ref{fig:cl-decoders} shows the results. For the XZZX deformation in Fig.~\ref{fig:cl-decoders}(a), correlated MWPM, BP-OSD, Tesseract, Frontier, and ILP give similar results. Relay-BP gives a higher infidelity at the larger distances, about $1.5\times$ at $d = 5$ and $2.4\times$ at $d = 7$. This agreement suggests that the XZZX detector structure is well matched to graph-based decoding and that the graphlike decomposition used by correlated MWPM retains most of the relevant information.

The difference is clearer for the XY deformation in Fig.~\ref{fig:cl-decoders}(b). Tesseract closely tracks ILP and Frontier where those decoders are computationally feasible. BP-OSD gives an infidelity about $1.3$--$2\times$ higher and Relay-BP about $2$--$4\times$ higher, while correlated MWPM falls further behind as the distance increases, to about $50\times$ at $d = 7$. The uniform $H_{YZ}$ deformation couples the two Pauli sectors through effective $Y$-type fault mechanisms. These mechanisms are represented directly in the undecomposed DEM but must be approximated by a graphlike decomposition for MWPM. The ranking of the two deformations therefore depends on the decoder, even when correlated matching is enabled: at $d = 7$, the XY code beats the XZZX code with Tesseract, but it is about $30\times$ worse with correlated MWPM.

Figure~\ref{fig:cl-decoders}(c) shows the total run time. As expected, MWPM is the fastest method by a wide margin. Frontier and ILP become expensive by $d=5$ and are not practical for the larger optimization studies. Tesseract is slower than MWPM, but it remains tractable for the code sizes considered here and agrees closely with the ILP baseline when ILP results are available. We therefore use Tesseract for the main circuit-level experiments. This choice provides a useful balance between accuracy and computational cost while retaining the full detector hypergraph.

\section{Effect of the syndrome-extraction circuit on direct code search}
\label{app:circuit-control}

\begin{figure}[!htb]
  \centering
  \includegraphics[width=\columnwidth]{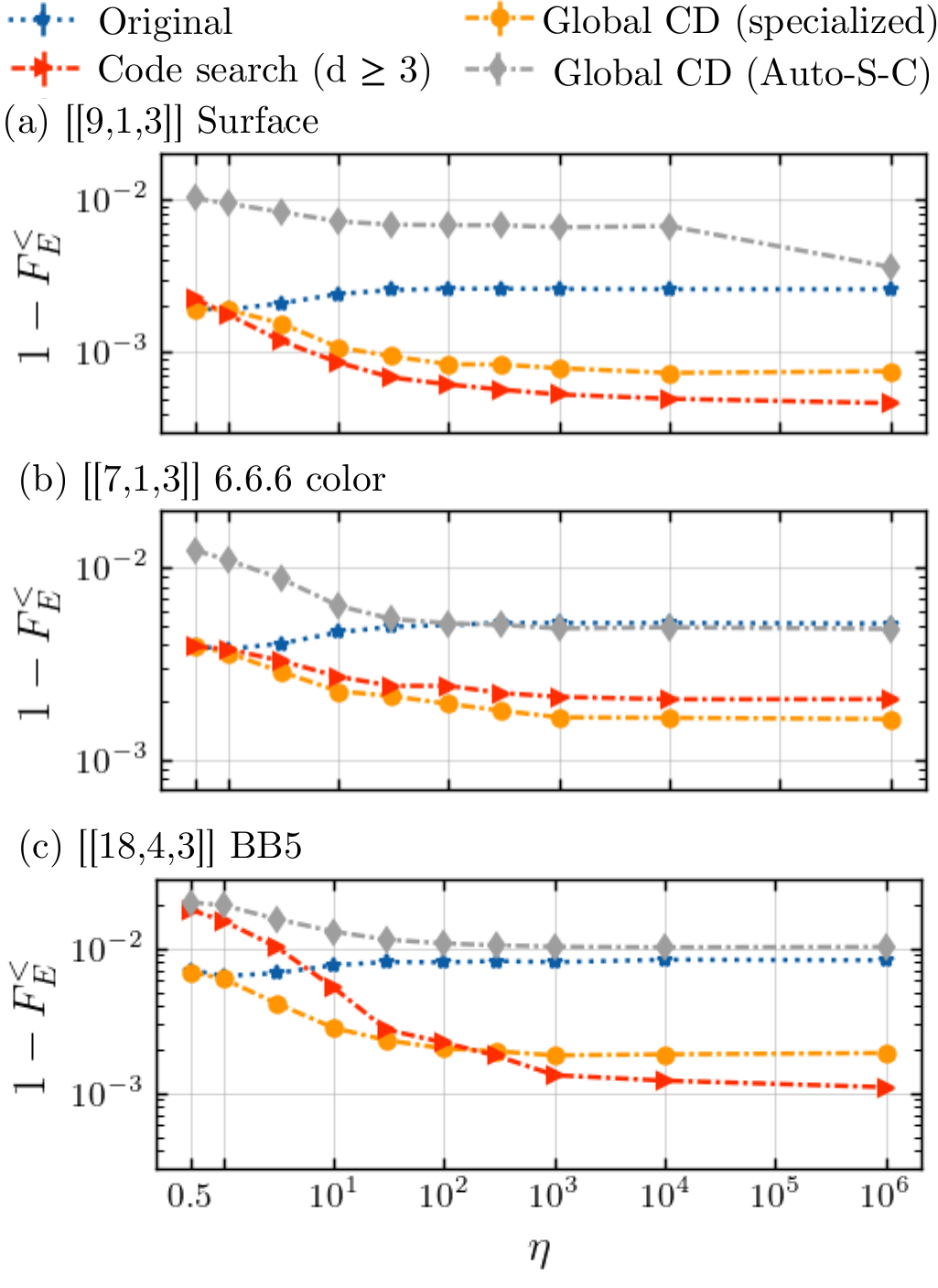}
  \caption{Effect of the syndrome-extraction circuit on circuit-level performance at $p_{\mathrm{err}} = 0.001$ with $d = 3$ rounds.
  (a) $[[9,1,3]]$ surface code. (b) $[[7,1,3]]$ color code. (c) $[[18,4,3]]$ BB5 code.  ``Specialized'' denotes the rotated-memory circuit from the \texttt{Stim} library~\cite{gidney_stim_2021} in (a), the superdense circuit~\cite{gidney_new_2023,lee2025color} in (b), and the \texttt{Macro-scheduler} circuit~\cite{tan_syndrome_2026} in (c). ``Auto-S-C'' denotes circuits built with the
  \texttt{Auto-Stabilizer-Check} library~\cite{zhang_optimal_2026}. Direct code search always uses Auto-S-C circuits.
  Error bars show one standard error.}
  \label{fig:circuit-control}
\end{figure}

In Sec.~\ref{sec:cl-result}, direct code search and the known codes use different syndrome extraction circuits. For the known codes, we use specialized circuits: the rotated-memory circuit for the surface code from the \texttt{Stim} library~\cite{gidney_stim_2021}, the superdense circuit for the color code~\cite{gidney_new_2023,lee2025color}, and the circuit from the \texttt{Macro-scheduler} library~\cite{tan_syndrome_2026} for the BB5 code. A searched code has no specialized circuit, so we build its circuit with the SMT method of the \texttt{Auto-Stabilizer-Check} (Auto-S-C) library~\cite{zhang_optimal_2026}. A gap between the two could therefore come from the code or from the circuit.

To separate these two effects, we build Auto-S-C circuits for the $[[9,1,3]]$ surface code, the $[[7,1,3]]$ color code, and the $[[18,4,3]]$ BB5 code. We then find the best global deformation for each, with the same optimizer and cost as in the main text. This control differs from direct code search only in the code. All other settings follow Sec.~\ref{sec:cl-result}, with $p_{\mathrm{err}} = 0.001$ and $d = 3$ rounds.

Figure~\ref{fig:circuit-control} shows that circuit construction has a large effect. For all three codes, the Auto-S-C circuit is worse than the specialized one. When both use Auto-S-C circuits, the searched code beats the deformed original code for all three codes. Whether it also beats the deformed code with its specialized circuit depends on how good that circuit is.

For the surface code, the searched code beats global deformation of the specialized circuit at moderate and large bias. So the gain of direct code search cannot be explained by the circuit alone. For the color code, the searched code does not beat global deformation of the superdense circuit. So the strong performance of the color code in the main text comes partly from its specialized circuit.

For the BB5 code, the Auto-S-C circuit is about $3\times$ worse than the \texttt{Macro-scheduler} circuit at $\eta = 0.5$ and about $6\times$ worse at high bias. When both codes use Auto-S-C circuits, the searched code is slightly better than the deformed BB5 code at $\eta = 0.5$ and about $8$--$10\times$ better at $\eta \geq 10^3$. So the loss of direct code search at low bias in Sec.~\ref{sec:cl-result} comes from the circuit, while its gain at high bias comes from the code: the searched code wins even though its circuit is worse. Circuit-level direct code search should therefore be read as a search over code--circuit pairs, not over codes alone.

\section{Patch deformation scalability in the code-capacity setting}
\label{app:cc-scalability}

\begin{figure}[!htb]
  \centering
  \includegraphics[width=\columnwidth]{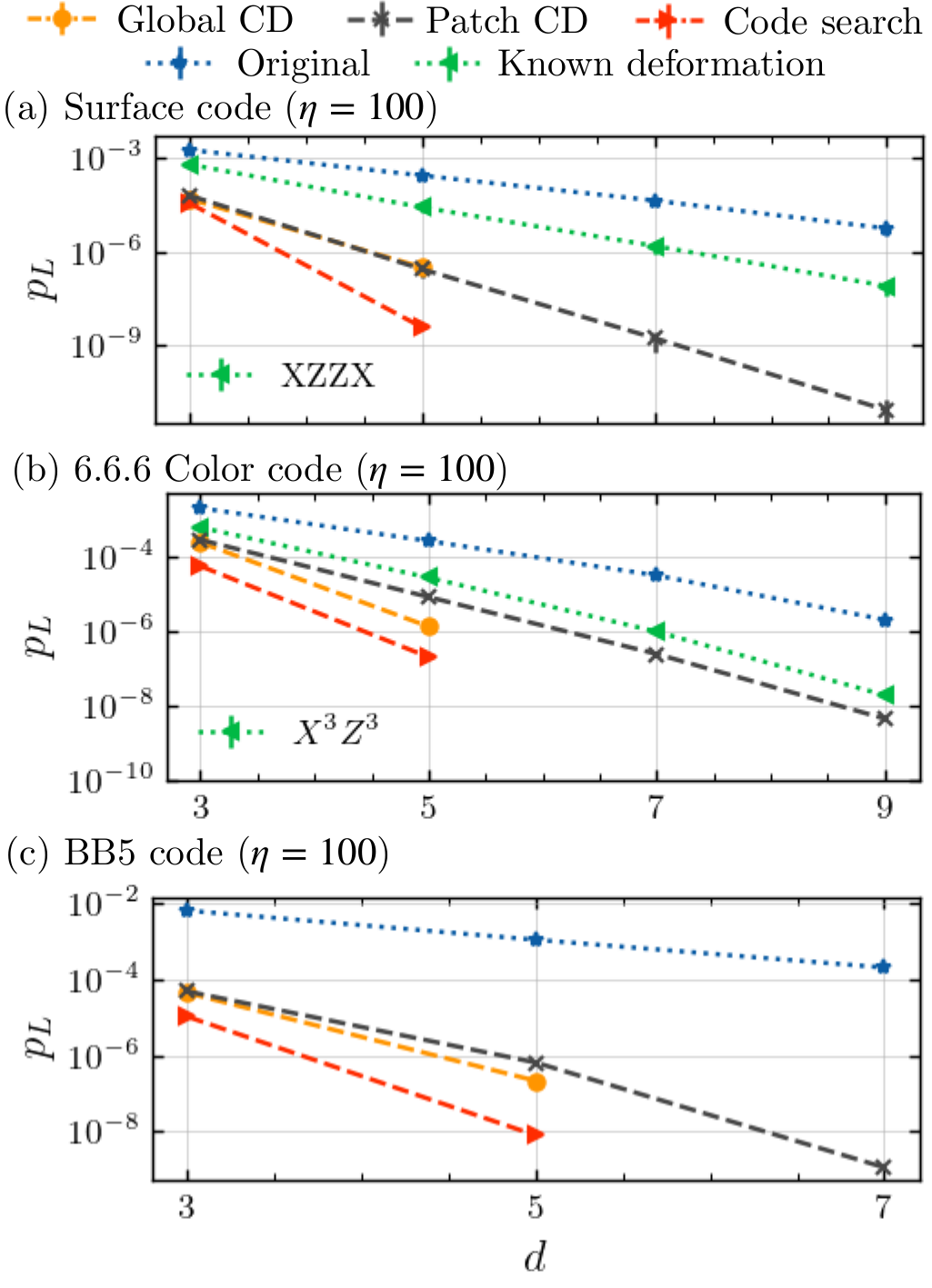}
  \caption{Code-capacity logical error rate as a function of code distance for the (a) surface, (b) 6.6.6 color, and (c) BB5 code families. We use IID biased Pauli noise with $p_{\mathrm{err}}=0.01$ and $\eta=100$. Each patch is re-optimized at every distance. Global deformation and direct code search are shown only up to $d=5$, where their search spaces remain tractable. We compute $p_L$ with the enumeration decoder of Sec.~\ref{sec:cc-result} at $d = 3$ and with a tensor-network maximum-likelihood decoder at larger $d$.}
  \label{fig:cc-scalability}
\end{figure}

Section~\ref{sec:cl-scalability} studies how patch deformation scales with distance under circuit-level noise. Here we do the same under code-capacity noise with $\eta = 100$ and $p_{\mathrm{err}} = 0.01$, which lets us reach larger codes. The surface and 6.6.6 color codes are studied up to distance $d=9$. For the BB5 family, we use the
$[[18,4,3]]$, $[[30,4,5]]$, and $[[48,4,7]]$ codes. The patch is optimized independently at each distance. 

Global deformation and direct code search become expensive as the number of physical qubits grows, and we therefore show them only up to $d=5$. In contrast, the number of variables in a fixed patch does not depend on the total code size. The cost of evaluating each candidate still grows with the code distance, but the optimization search space remains fixed.

To evaluate the larger codes, we use the tensor-network decoder~\cite{farrelly_tensor-network_2021}. The code is first converted into a sparse tensor network that represents its stabilizer group and logical cosets. The IID Pauli channel is represented by one local noise tensor per physical qubit. A local Clifford
deformation acts as a permutation of the $X$, $Y$, and $Z$ components and is included through a permutation tensor between the code and noise tensors. The same code tensor can therefore be used for different deformation assignments.

For each sampled physical error, we calculate its syndrome and select a corresponding pure error. Fixing the pure error indices leaves the logical indices open. Contracting the remaining network gives the posterior probability $P(\lambda\mid \mathbf{s})$ for every logical Pauli coset $\lambda\in\{I,X,Y,Z\}^{k}$ conditioned on the syndrome $\mathbf{s}$. The maximum-likelihood decoder selects the most probable coset. We estimate the logical error probability using
\begin{equation}
    \widehat{p}_{L}
    =
    1-\frac{1}{N}
    \sum_{i=1}^{N}
    \max_{\lambda}P(\lambda\mid\mathbf{s}_{i}),
    \label{eq:tn-ler-estimator}
\end{equation}
where $N$ is the number of sampled errors and $\mathbf{s}_i$ is the syndrome of the $i$th sample. This estimator averages the conditional failure probability rather than counting only observed logical failures. We use a sparse graph-state decomposition of the code tensor and optimize a contraction tree that is reused for all sampled syndromes. No bond-dimension truncation is applied, so the contractions give exact coset probabilities.

Figure~\ref{fig:cc-scalability} shows the resulting logical error rates. For the surface code, patch deformation closely follows global deformation at the distances where both can be evaluated. It then continues to suppress the logical error rate through $d=7$ and $d=9$, where it outperforms both the original surface code and the XZZX deformation. A similar trend appears for the 6.6.6 color code. The patch is less effective than global deformation at $d=5$, but it continues to improve with distance and outperforms the $X^{3}Z^{3}$ deformation at every distance.

For BB5, patch deformation again produces a clear reduction as the distance increases and reaches the $[[48,4,7]]$ code, whereas global deformation and direct code search are shown only through $d=5$. Direct code search gives the lowest $p_L$ at $d = 3$ and $5$ for all three codes, but its search space prevents the same study at larger sizes. These results show that a fixed patch can retain its optimization advantage as the code grows, while avoiding the increasing number of optimization variables required by global deformation.

\section{Patch deformation robustness in the code-capacity setting}
\label{app:cc-robustness}

\begin{figure}[!htb]
  \centering
  \includegraphics[width=\columnwidth]{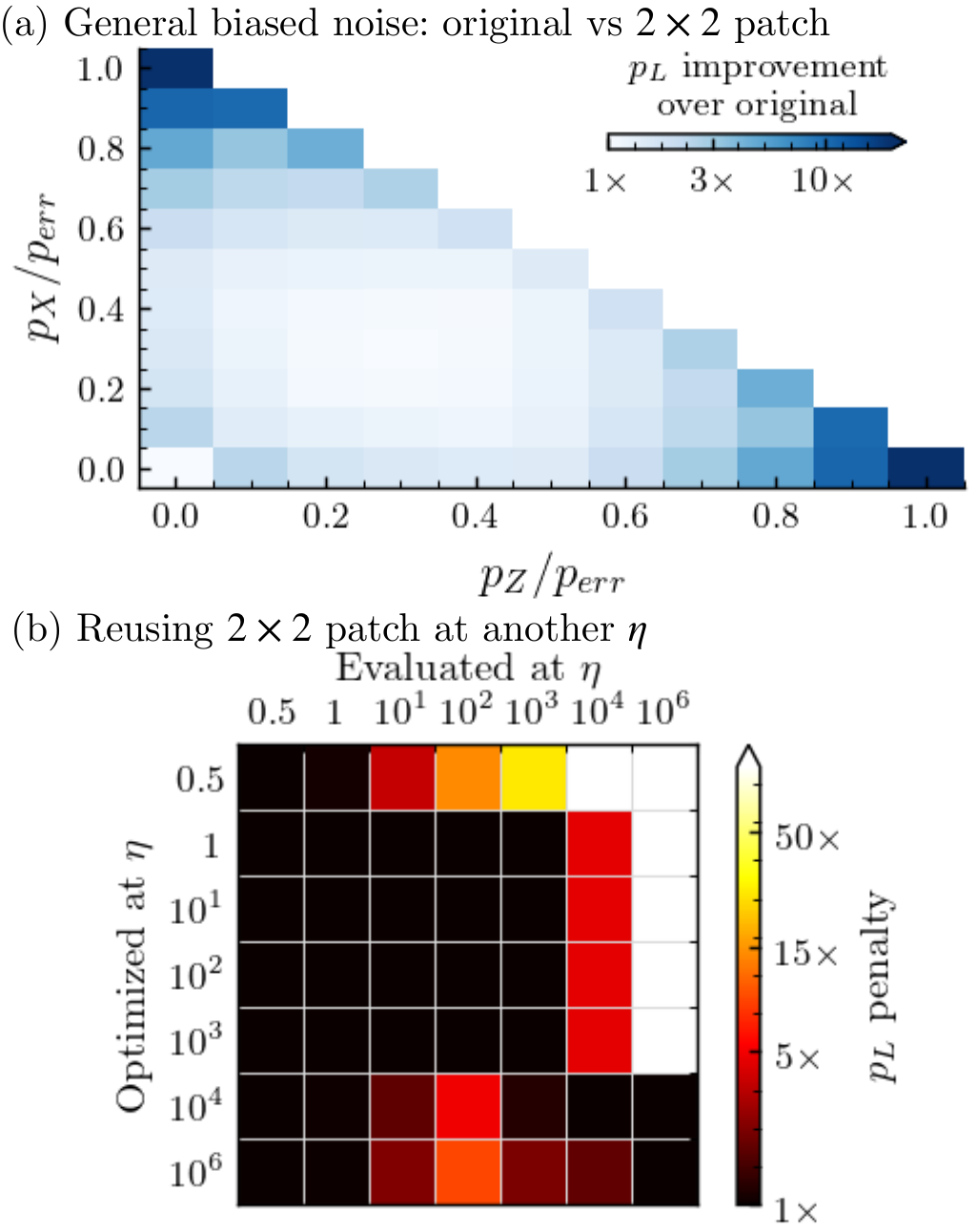}
  \caption{Robustness of the $2\times2$ patch for the $[[9,1,3]]$ surface code under code-capacity noise with $p_{\mathrm{err}} = 0.01$. (a) Improvement in $p_L$ of the optimized patch over the original code, for general bias $(p_X, p_Y, p_Z)$ with $p_Y = p_{\mathrm{err}} - p_X - p_Z$. The patch is optimized over all six single-qubit Cliffords at each point. (b) Penalty in $p_L$ when a patch optimized at $\eta_{\mathrm{opt}}$ (rows) is evaluated at $\eta_{\mathrm{eval}}$ (columns), relative to the patch optimized at $\eta_{\mathrm{eval}}$. A penalty of $1\times$ means no loss.}
  \label{fig:cc-robustness}
\end{figure}

Section~\ref{sec:cl-robustness} tests the robustness of the patch deformation under circuit-level noise. Here we repeat these tests under code-capacity noise for the $[[9,1,3]]$ surface code with the $2\times2$ patch and $p_{\mathrm{err}} = 0.01$.

We drop the assumption $p_X = p_Y$ and vary $(p_X, p_Y, p_Z)$ over the whole simplex with $p_X + p_Y + p_Z = p_{\mathrm{err}}$. Since $X$ and $Y$ are no longer symmetric, we search over all six single-qubit Cliffords. Figure~\ref{fig:cc-robustness}(a) shows the improvement in $p_L$ over the original code. The gain is largest near pure $X$ or pure $Z$ noise, where it exceeds $10\times$. It falls to about $1\times$ near
depolarizing noise, as expected, since then every deformation is equivalent. Near pure $Y$ noise there is also little gain. The CSS surface code already performs well under pure $Y$ noise~\cite{tuckett_ultrahigh_2018}, so there is little left to improve.

In practice, the bias of a device is not known exactly. We therefore take the patch optimized at one bias $\eta_{\mathrm{opt}}$ and evaluate it at another bias $\eta_{\mathrm{eval}}$. Figure~\ref{fig:cc-robustness}(b) shows the
penalty: the ratio of its $p_L$ to that of the patch optimized at $\eta_{\mathrm{eval}}$. Patches optimized at high bias ($\eta_{\mathrm{opt}} \geq 10^4$) lose at most about $10\times$ at any $\eta$, and close to $1\times$ at most values. Patches optimized at $1 \leq \eta_{\mathrm{opt}} \leq 10^3$ work well up to $\eta = 10^3$, but their penalty grows to about $5\times$ at $\eta = 10^4$ and above $50\times$ at $\eta = 10^6$. At $\eta_{\mathrm{opt}} = 0.5$, every patch gives the same $p_L$, so the patch returned there is an arbitrary choice, and it does not transfer to biased noise. So if the bias is uncertain, it is safer
to optimize at a high bias.

Under code-capacity noise, the optimized $2\times2$ patch is the same at every distance we tested, $d = 3$ to $9$. So a patch found at $d = 3$ can be used at larger distances with no penalty. This differs from the circuit-level case in Sec.~\ref{sec:cl-robustness}, where the best patch can change with distance.

\section{Willow-derived noise model and code placements}
\label{app:willow}

\begin{figure}[!htb]
  \centering
  \includegraphics[width=\columnwidth]{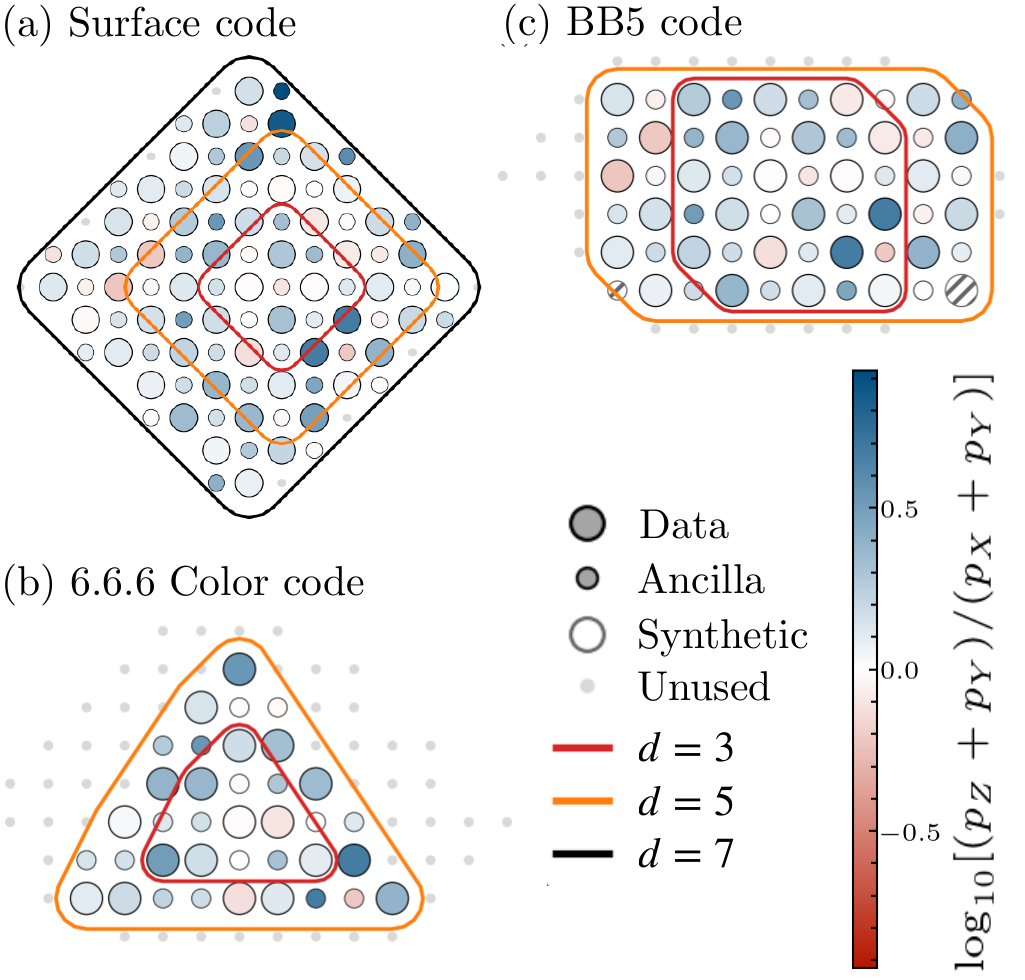}
  \caption{Placements of (a) the rotated surface code, (b) the 6.6.6 color code and (c) the BB5 code on the Willow processor. Large circles are data qubits and small circles are syndrome ancillas. The color of each qubit shows its bias, $\log_{10}[(p_Z+p_Y)/(p_X+p_Y)]$, from its calibrated $T_1$ and $T_2$: blue is phase-biased and red is bit-biased. Outlines enclose the data qubits at each distance. Code-capacity experiments use only the data qubits; the ancillas are used only at the circuit level. Hatched circles are synthetic sites that lie outside the chip and carry depolarizing noise. Small gray dots are unused Willow qubits.}
  \label{fig:willow-layout}
\end{figure}

In this appendix, we explain how we build the spatially non-uniform noise model from the Willow processor. We also explain how we place each code on the device.

We use the public calibration snapshot of Google's 105-qubit Willow processor~\cite{acharya_quantum_2024}. It was released with the \texttt{Chameleon} framework~\cite{yun_computationally_2026}. The snapshot was extracted from \texttt{cirq-google}~1.6.1 (processor \texttt{willow\_pink}) on 23 March 2026. It gives the grid coordinate (row, column) of each qubit and its relaxation time $T_1$ and dephasing time $T_2$. Across the device, $T_1$ ranges from $27$ to \SI{86}{\micro\second} (median \SI{70}{\micro\second}). $T_2$ ranges from $4.5$ to \SI{99}{\micro\second} (median \SI{49}{\micro\second}). The snapshot does not give gate or readout error rates for each qubit, so we only use it to set the noise bias of each qubit. This bias describes idling, and it may differ from the bias of the gates.

For each qubit, we apply the Pauli twirling approximation to amplitude damping and dephasing over an idle time $t$~\cite{ghosh_surface_2012}. This gives
\begin{align}
  p_X(t) = p_Y(t) &= \tfrac{1}{4}\bigl(1 - e^{-t/T_1}\bigr), \\
  p_Z(t) &= \tfrac{1}{2}\bigl(1 - e^{-t/T_2}\bigr) - p_X(t).
\end{align}
This is the same conversion as in the \texttt{Chameleon} framework~\cite{yun_computationally_2026}. We use $t = 25$~ns, which is about the duration of a single-qubit gate on Willow~\cite{acharya_quantum_2024}. The choice of $t$ barely matters. For $t \ll T_1, T_2$, a first-order expansion gives
\begin{equation}
  \eta = \frac{p_Z}{p_X + p_Y} \approx \frac{T_1}{T_2} - \frac{1}{2},
\end{equation}
which does not depend on $t$. Every qubit has $T_2 < 2T_1$, so $p_Z > 0$ throughout. We normalize each triple to the conditional bias $b_q = (p_X, p_Y, p_Z)/(p_X + p_Y + p_Z)$ of qubit $q$.

The Willow bias is mild and changes from qubit to qubit. Across the 105 qubits, $\eta$ ranges from $0.09$ to $7.9$, with median $0.88$. To summarize the bias, we use the ratio $(p_X+p_Y)/(p_Z+p_Y)$ of bit-flip to phase-flip errors, which is the inverse of the quantity plotted in Fig.~\ref{fig:willow-layout}. We call a qubit bit-biased when this ratio is above $1.2$, phase-biased when it is below $1/1.2$, and near-balanced otherwise. With this cutoff, 67 qubits are phase-biased, 26 are near-balanced and 12 are bit-biased.

We keep the total error rate as a free parameter. Every qubit has the same total error probability $p_{\mathrm{err}}$, split by its own bias,
\begin{equation}
  (p_{X,q}, p_{Y,q}, p_{Z,q}) = p_{\mathrm{err}}\, b_q .
\end{equation}
In the calibration, the total error rate at 25~ns varies by about a factor of 14 between qubits. We do not use this variation. Instead, we use the same $p_{\mathrm{err}}$ as in the other experiments, $0.01$ under code-capacity noise and $0.001$ at the circuit level. This isolates the effect of spatially varying bias.

In the code-capacity setting, only the data qubits are noisy, and each data qubit gets the channel above. In the circuit-level setting, we use the noise model of Sec.~\ref{sec:cc-to-cl}, but each qubit has its own bias. Every data and ancilla qubit $q$ gets the channel $p_{\mathrm{err}}\, b_q$ after reset, before measurement, after each single-qubit gate and at the start of each syndrome round (data qubits only). Each qubit of a two-qubit gate gets its own independent channel after the gate.

Figure~\ref{fig:willow-layout} shows the placement of each code. We fix one region of the chip per code by hand and choose it for a regular shape near the middle of the chip. We do not choose it from the bias values or the logical error rates.
\begin{itemize}[noitemsep]
  \item \emph{Surface code.} The data and check qubits follow the coordinates of \texttt{Stim}'s rotated surface code generator~\cite{gidney_stim_2021}. On Willow's grid, these coordinates form the usual rotated diamond, with check qubits between the data qubits. The $d=3$ and $d=5$ diamonds share the same center, so the $d=3$ qubits are a subset of the $d=5$ qubits. The $d=7$ diamond does not fit with the same orientation, because some sites would be uncalibrated. We therefore mirror it, which moves it to the other parity of the grid. Its region still contains the smaller patches. But some sites that hold data qubits at $d=5$ hold check qubits at $d=7$.
  \item \emph{6.6.6 color code.} The data and check qubits follow the superdense syndrome extraction circuits~\cite{gidney_new_2023}. We arrange them as the upright triangle used in Google's color code experiment~\cite{lacroix_scaling_2025}. Each check of the 6.6.6 color code is measured by one $X$ and one $Z$ ancilla. The $d=3$ triangle is a subset of the $d=5$ triangle, and each qubit keeps its role.
  \item \emph{BB5 code.} We place the weight-5 bivariate bicycle codes on a checkerboard. Left-block data qubits sit at sites (even row, even column) and right-block data qubits at (odd row, odd column), both relative to the corner of the region. The $X$ and $Z$ check qubits fill the remaining sites. The $[[18,4,3]]$ code uses a $6\times6$ region. The $[[30,4,5]]$ code needs a $6\times10$ region, which extends past the edge of Willow at two corners. We add these two missing sites as synthetic qubits, one data and one ancilla, with depolarizing bias $b = (1/3, 1/3, 1/3)$ and the same $p_{\mathrm{err}}$. The $d=3$ qubits are a subset of the $d=5$ qubits, but the code indices on the shared sites differ.
\end{itemize}
Table~\ref{tab:willow-counts} lists the data-qubit bias counts of each placement. All placements are dominated by phase-biased qubits. But every placement contains some bit-biased and near-balanced qubits, whose positions a repeating patch cannot follow.

We use only the positions and biases of the Willow qubits. We do not use its connectivity. Willow has nearest-neighbor couplers on a square grid. The surface code circuits fit this connectivity, but the color code and BB5 circuits need longer-range two-qubit gates. Our circuit-level results therefore use an all-to-all gate model with Willow's spatial bias. They are not runnable Willow circuits. The model also leaves out gate- and readout-specific error rates, leakage and crosstalk. Each placement is one fixed choice. Other placements on the same chip would give different numbers.

\begin{table}[t]
\caption{Data-qubit bias counts of each Willow placement in Fig.~\ref{fig:willow-layout}: bit-biased / near-balanced / phase-biased, with a cutoff of $1.2$ on $(p_X+p_Y)/(p_Z+p_Y)$. The BB5 $d=5$ count includes the synthetic data qubit as near-balanced.}
\label{tab:willow-counts}
\begin{ruledtabular}
\begin{tabular}{lccc}
Code & $d=3$ & $d=5$ & $d=7$ \\
\hline
Surface        & 1 / 2 / 6  & 3 / 9 / 13 & 5 / 11 / 33 \\
6.6.6 color    & 1 / 1 / 5  & 2 / 2 / 15 & -- \\
BB5            & 3 / 3 / 12 & 5 / 5 / 20 & -- \\
\end{tabular}
\end{ruledtabular}
\end{table}

\section{Non-identical noise in the code-capacity setting}
\label{app:cc-ni}

\begin{figure}[!htb]
  \centering
  \includegraphics[width=\columnwidth]{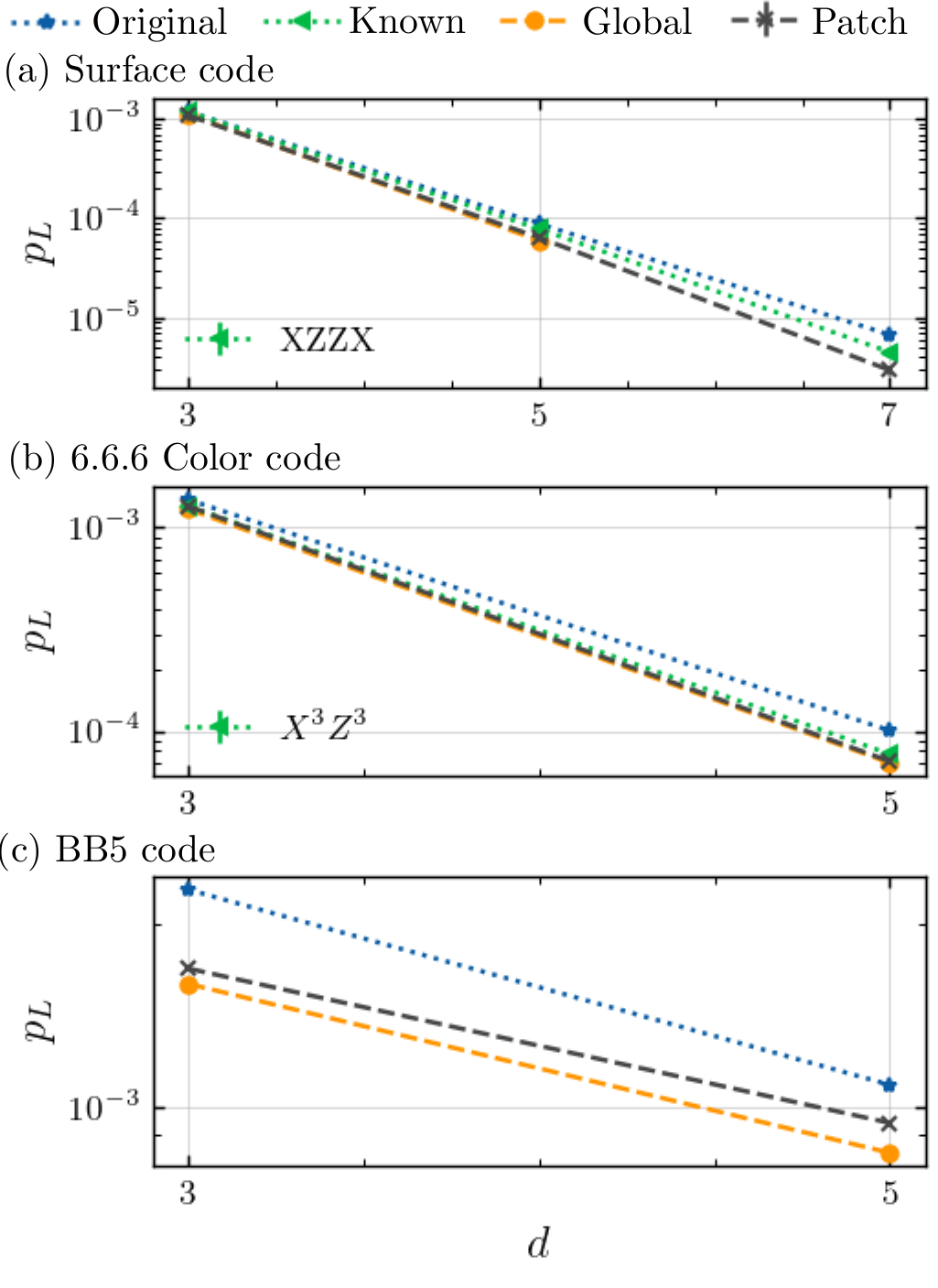}
  \caption{Logical error rate $p_L$ versus code distance $d$ under non-identical code-capacity noise from Willow calibration data, with $p_{\mathrm{err}} = 0.01$. (a) Surface code. (b) 6.6.6 color code. (c) BB5 code. Dotted lines show the original codes and known deformations (XZZX in (a), $X^3Z^3$ in (b)). Dashed lines show deformations optimized under the non-identical noise. Global deformation is shown up to $d = 5$.}
  \label{fig:cc-ni}
\end{figure}

Section~\ref{sec:non-identical-noise} tests the approaches under non-identical noise from Willow calibration data at the circuit level. Here we repeat the test under code-capacity noise with $p_{\mathrm{err}} = 0.01$. The noise model follows Sec.~\ref{sec:non-identical-noise}. Each data qubit has its own bias, computed from its $T_1$ and $T_2$, and the same total error rate. Only data qubits matter under code-capacity noise. We use the same device placements as in the main text. We use the enumeration decoder at $d = 3$ and the tensor-network decoder (Appendix~\ref{app:cc-scalability}) for $d > 3$. Global deformation is run up to $d = 5$.

Figure~\ref{fig:cc-ni} shows the results. As at the circuit level, the gains are smaller than under IID biased noise, because the Willow-derived bias is mild (median $\eta \approx 0.9$). For the surface code, the patch lowers $p_L$ by about $1.15\times$ at $d = 3$, $1.5\times$ at $d = 5$, and $2.3\times$ at $d = 7$, so the gain grows with distance. Global deformation gives about the same result as the patch at $d = 3$ and $5$. XZZX lies between the original code and the patch. For the color code, the patch and global deformation give about $1.15\times$ at $d = 3$ and $1.4\times$ at $d = 5$, close to the $X^3Z^3$ code. For BB5, the patch lowers $p_L$ by about $1.3\times$ at $d = 3$ but only about $1.15\times$ at $d = 5$, and global deformation does better, at about $1.4\times$ and $1.3\times$. A per-qubit choice in the global deformation can follow the non-identical noise, which a repeating patch cannot. For the surface and color codes, the code-capacity results agree with the circuit-level ones: the gains under Willow noise grow with distance, and the patch stays close to global deformation. For BB5, unlike at the circuit level, the gain does not grow from $d = 3$ to $d = 5$.

\section{Spatially correlated noise in the code-capacity setting}
\label{app:cc-correlated}

\begin{figure}[t]
  \centering
  \includegraphics[width=\columnwidth]{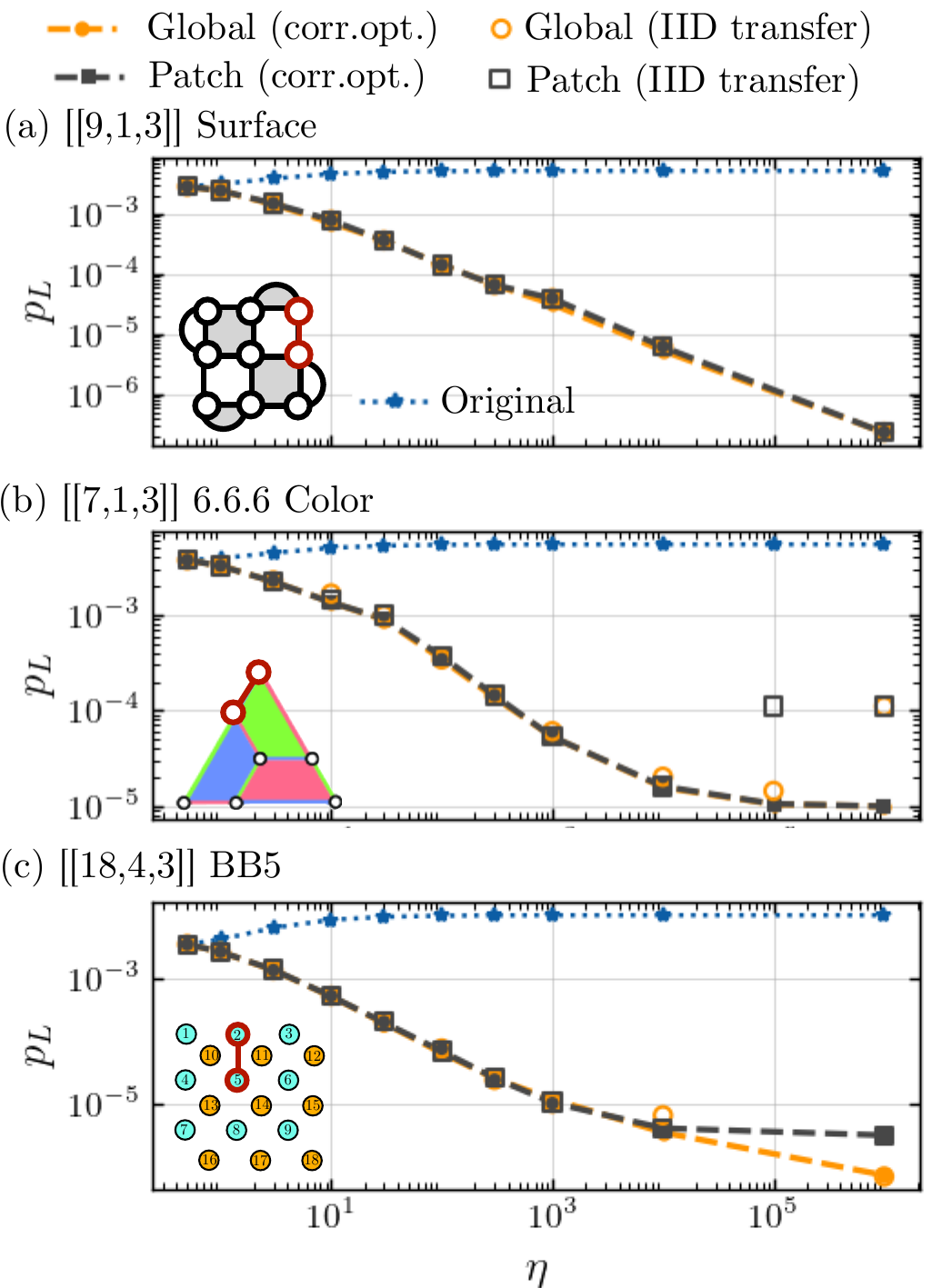}
  \caption{Logical error rate $p_L$ under code-capacity noise with a correlated two-qubit channel on one pair of data qubits (red in the insets), with $p_{\mathrm{err}} = p_{2\mathrm{q}} = 0.01$ and $\eta_{2\mathrm{q}} = \eta/2$. (a) $[[9,1,3]]$ surface code. (b) $[[7,1,3]]$ 6.6.6 color code. (c) $[[18,4,3]]$ BB5 code. Lines with filled markers show deformations optimized under the correlated noise. Hollow markers show deformations optimized under IID noise and evaluated under the correlated noise. The
  dotted line shows the original code.}
  \label{fig:cc-correlated}
\end{figure}

Section~\ref{sec:correlated-noise} studies correlated noise at the circuit level. Here we repeat the study under code-capacity noise with $p_{\mathrm{err}} = 0.01$. We add the two-qubit channel of Eqs.~\eqref{eq:noise-correlated} and~\eqref{eq:biased-2q} on one pair of neighboring data qubits, with $p_{2\mathrm{q}} = p_{\mathrm{err}}$ and $\eta_{2\mathrm{q}} = \eta/2$. The pair is shown in the inset of each panel of Fig.~\ref{fig:cc-correlated}. As in the main text, we compare deformations optimized under the correlated noise with those optimized under IID noise and then evaluated under the correlated noise (IID transfer).

Figure~\ref{fig:cc-correlated} shows the results. For the surface code, the IID solutions are as good as those optimized for the correlated noise at every $\eta$. The same holds for BB5 up to $\eta = 10^4$. At $\eta = 10^6$, global deformation optimized for the correlated noise is about $3\times$ better than the patch optimized for the correlated noise. Here the correlated errors dominate, and a per-qubit choice can treat the two qubits of the pair differently from the rest of the code, which a repeating patch cannot.

The color code behaves differently at very high bias. Up to $\eta = 10^4$, the IID solutions transfer well. At $\eta \geq 10^5$, however, the IID patch is about $10\times$ worse than the patch optimized for the correlated noise and stays near $p_L \approx 10^{-4}$. We attribute this to ties in the IID search. At high bias, several patches give the same $p_L$ under IID noise, and the search picks one of them. The correlated pair breaks this tie. For the patch found by the IID search, the smallest logical operator made only of $Z$ errors has weight $5$ and passes through the pair. The pair plus one more $Z$ error on this operator then has the same syndrome as the two remaining single $Z$ errors, which are more likely, so the decoder applies the wrong correction. Each of the three choices of the extra error gives $p_L \sim (p_{2\mathrm{q}}/3)\, p_{\mathrm{err}} \approx 3\times10^{-5}$, about $10^{-4}$ in total, matching the plateau. A patch optimized with the correlated noise avoids this alignment. So when the IID optimum is not unique, the choice among equivalent patches can matter once correlations are present. This agrees with the circuit-level results, where the IID patch for the color code also transfers worst.

\bibliography{main}

\end{document}